\documentclass[letter,11pt]{article}

\usepackage{setspace}
\usepackage{subcaption}
\usepackage{enumerate}
\usepackage{amsmath}
\usepackage{amsfonts}
\usepackage{graphicx}
\usepackage{tcolorbox}
\usepackage{xspace}
\usepackage{amssymb}
\usepackage{multirow}
\usepackage{geometry}
\usepackage{soul}
\usepackage{enumitem}
\usepackage{colortbl}
\usepackage{wrapfig}
\usepackage{algorithm}
\usepackage{algorithmicx}
\usepackage{algpseudocode}
\usepackage{amsthm}
\usepackage[disable]{todonotes}
\usepackage{mathtools}
\usepackage{mathrsfs}
\usepackage{thmtools} 
\usepackage{thm-restate}
\usepackage{wrapfig}
\usepackage{bm}
\usepackage{tikz}
\usetikzlibrary{shapes.geometric, arrows.meta, calc, decorations.pathreplacing}
\tikzset{
  holevx/.style={circle, fill=black, inner sep=0pt, minimum size=2.5pt},
  mvx/.style={rectangle, fill=red!75!black, inner sep=0pt, minimum size=5pt},
  avxone/.style={regular polygon, regular polygon sides=3, fill=orange!90!black,
                 inner sep=0pt, minimum size=6pt},
  avxtwo/.style={regular polygon, regular polygon sides=3, draw=orange!90!black,
                 fill=white, line width=0.8pt, inner sep=0pt, minimum size=6pt},
  sepvx/.style={diamond, fill=green!45!black, inner sep=0pt, minimum size=6pt},
  gmavx/.style={circle, fill=gray!60, inner sep=0pt, minimum size=2.8pt},
  holearc/.style={line width=1.6pt, blue!65!black},
  hprime/.style={line width=1pt, black!85},
  hprimefar/.style={line width=0.9pt, black!60, densely dashed},
  guide/.style={gray!80, line width=0.5pt, densely dashed},
  meshedge/.style={gray!55, line width=0.5pt},
  aedge/.style={densely dashed, orange!75!black!75, line width=0.55pt},
  fence/.style={densely dotted, green!45!black, line width=1.1pt},
  figlbl/.style={font=\small},
  figlblsm/.style={font=\footnotesize},
}
\colorlet{zband}{red!14}
\colorlet{donut}{green!55!black!14}
\colorlet{projband}{violet!22}

\usepackage[pdftex, plainpages = false, pdfpagelabels, 
             bookmarks=false,
             bookmarksopen = true,
             bookmarksnumbered = true,
             breaklinks = true,
             linktocpage,
             pagebackref,
             colorlinks = true,  
             linkcolor = blue,
             urlcolor  = blue,
             citecolor = red,
             anchorcolor = green,
             hyperindex = true,
             hyperfigures,
             hypertexnames=false
             ]{hyperref}
\usepackage{enumitem}
\usepackage{environ}
\usepackage{etoolbox}

\newif\ifhideproofs

\algtext*{EndWhile}         
\algtext*{EndIf}            
\algtext*{EndFor}           
\algtext*{EndProcedure}     
\algtext*{EndFunction}      

\newtheorem{theorem}{Theorem}[section]
\newtheorem{lemma}[theorem]{Lemma}
\newtheorem{claim}{Claim}[theorem]
\newtheorem{proposition}[theorem]{Proposition}

\newtheorem{observation}[theorem]{Observation}

\newcommand{\ctodo}[2][]{\todo[backgroundcolor=gray!20, bordercolor=gray!60, #1]{\parbox{\linewidth}{\centering #2}}}

\newcommand*{\claimproofs}{Proof of the Claim.\quad}
\newenvironment{claimproof}[1][\claimproofs]{\begin{proof}[#1]}{\end{proof}}

\ifhideproofs
  \AtBeginEnvironment{proof}{\color{gray!30}\small}
  \AtBeginEnvironment{claimproof}{\color{gray!30}\small}
  \AtBeginEnvironment{proofsketch}{\color{gray!30}\small}
  \AtBeginEnvironment{claim}{\color{black}\normalsize}
\fi

\newcommand{\red}[1]{{{#1}}}

\newcommand{\calh}{\mathcal{H}}
\newcommand{\cala}{\mathcal{A}}
\newcommand{\calb}{\mathcal{B}}
\newcommand{\calm}{\mathcal{M}}
\newcommand{\caly}{\mathcal{Y}}
\newcommand{\calz}{\mathcal{Z}}
\newcommand{\cbvd}{\textsc{CBVD}\xspace}
\newcommand{\cbvdc}{\textsc{CBVD-Compression}\xspace}

\newcommand{\mseg}{$Z_0$-\,arc\xspace}
\newcommand{\msegs}{$Z_0$-\,arcs\xspace}
\newcommand{\xseg}{$Z$-\,arc\xspace}
\newcommand{\xsegs}{$Z$-\,arcs\xspace}

\newcommand{\gma}{G^{{\sf \overline{ma}}}\xspace}

\title{Chordal Bipartite Vertex Deletion is Fixed Parameter Tractable}
\author{%
  Ajaykrishnan E S\thanks{%
    Department of Computer Science,
    University of California, Santa Barbara, USA.
    Email: \href{mailto:aj66@ucsb.edu}{\nolinkurl{aj66@ucsb.edu}}.
    Web: \url{https://ajaykrishnan-es.github.io}.
  }
  \and
  Anikait Mundhra\thanks{%
    Department of Computer Science,
    University of California, Santa Barbara, USA.
    Email: \href{mailto:anikait@mundhra.com}{\nolinkurl{anikait@mundhra.com}}.
  }
}
\date{}

\begin{document}

\pagenumbering{gobble}

\maketitle

\begin{abstract}

A bipartite graph is \emph{chordal bipartite} if every cycle of length at least six has a chord, or equivalently, if it contains no induced cycle of length at least six. 
Introduced by Golumbic and Goss as a bipartite analogue of \emph{chordal graphs}, the class admits polynomial-time algorithms for several classic problems that are NP-hard in general, such as \textsc{Feedback Vertex Set}, \textsc{Maximum Induced Matching}, and \textsc{Treewidth}. 
Furthermore, this graph class has close connections with notions of \emph{hypergraph acyclicity}.
A hypergraph is \emph{$\beta$-acyclic} exactly when its vertex-hyperedge incidence graph is chordal bipartite, and $\beta$-acyclicity is the most general form of hypergraph acyclicity under which problems such as \#SAT, negative conjunctive query evaluation, and binary polynomial optimization remain tractable. 

In many cases the tractability of a problem in a class also extends to graphs with a small \emph{modulator} to that class, that is, graphs from which the deletion of a few vertices yields one in the class.
%
Computing such a deletion set is an instance of the \textsc{$\Pi$-Vertex Deletion} problem: given a graph $G$ and an integer $k$, can the removal of $k$ vertices leave a graph in a fixed graph class $\Pi$? 
For a polynomial-time recognizable graph class $\Pi$, brute force solves \textsc{$\Pi$-Vertex Deletion} in time $n^{k+O(1)}$. 
The natural question then, is to ask for a \emph{fixed-parameter tractable} algorithm, that is, one that runs in $f(k)\cdot n^{O(1)}$ time for some computable function $f$. 
%
%
In 2006, Marx established the fixed-parameter tractability of the closely related \textsc{Chordal Vertex Deletion} problem~[WG 2006].
In contrast, the parameterized complexity of \textsc{Chordal Bipartite Vertex Deletion} has remained open for a while, explicitly raised in~[FSTTCS 2010] and~[SODA 2017].
We resolve this question by showing that the problem is fixed-parameter tractable, via an algorithm running in time $k^{O(k)}\, n^{O(1)}$. 

\end{abstract}

\newpage
\pagenumbering{arabic}


\section{Introduction}

A graph is defined to be \emph{Chordal}, if it contains no induced cycle of length at least four.
The class of chordal graphs are among the most studied classes in graph theory, and have plenty of strong structural characterizations.
For example, a graph is chordal if and only if each of its induced subgraphs has a \emph{simplicial} vertex, that is, a vertex whose neighborhood is a clique~\cite{simplicial1, chordalminsep}. 
Chordal graphs are precisely the intersection graphs of subtrees of a tree, or equivalently the graphs admitting \emph{tree decompositions} whose bags are maximal cliques~\cite{chordaltree1,chordaltree2,chordaltree3}; 
they are also exactly the graphs whose \emph{minimal separators} are all cliques~\cite{chordalminsep}.
In light of this, it is not surprising that many otherwise-intractable problems admit efficient algorithms when their input is restricted to chordal graphs. 
Some examples include \textsc{Maximum Independent Set}, \textsc{Coloring}, and \textsc{Minimum Clique Cover}, all of which are NP-hard in general, but solvable in polynomial time on chordal graphs~\cite{chordalalgo}.
%
Given their prevalence, Golumbic and Goss~\cite{minsep4} defined a bipartite analogue of chordal graphs, named \emph{chordal bipartite} graphs, and initiated their study. 

A bipartite graph is chordal bipartite if every cycle of length at least six has a chord, or equivalently if it contains no induced cycle of length at least six.
Following their more general cousin, chordal bipartite graphs display various structural properties. 
Indeed, $G$ is chordal bipartite if and only if all of its minimal separators induce complete bipartite subgraphs~\cite{minsep4,minseps2}; moreover, $G$ has only polynomially many such separators~\cite{treewidth}. 
Every induced subgraph of a chordal bipartite graph also contains a \emph{bisimplicial} edge, that is, an edge $uv$ whose endpoints' neighborhoods together induce a complete bipartite subgraph~\cite{minsep4}. 
As examples on the algorithmic side, \textsc{Maximum Induced Matching}~\cite{maxindmatching} and \textsc{Feedback Vertex Set}~\cite{minseps2} are NP-hard in general but polynomial-time solvable on chordal bipartite graphs, while \textsc{Minimal Dominating Set Enumeration} admits an output-polynomial algorithm on the class though the general case remains open~\cite{domset1,domset2}, and \textsc{Treewidth} is polynomial-time computable~\cite{treewidth}.

The relevance of chordal bipartite graphs extends beyond graph theory, through their connections to hypergraph acyclicity. 
The notions of hypergraph acyclicity were introduced by Fagin~\cite{acyclicity1} (see~\cite{acyclicity2} for an overview), forming a hierarchy of increasingly restrictive conditions, among which lies $\beta$-acyclicity. 
A hypergraph is \emph{$\beta$-acyclic} precisely when its vertex-hyperedge incidence graph is chordal bipartite~\cite{betaacyclic}.
This class of hypergraphs lie at a tractability threshold for various problems, giving it an important role across different areas such as databases and optimization.
Some notable examples include evaluating conjunctive queries with negation~\cite{databases4}, model counting or \#SAT~\cite{modelcounting1} (see also~\cite{modelcounting2,open2}), and binary polynomial optimization~\cite{optimization1,optimization2}; for each, $\beta$-acyclicity is the most general form of acyclicity under which the problem is tractable.
Given all this, it is natural to ask how hard it is to decide whether a graph is close to being chordal bipartite.

Vertex deletion to a fixed graph class is among the most fundamental problems in graph algorithms, and unsurprisingly most of them (including the above-mentioned one) are NP-complete~\cite{npc1,npc2}. 
This has led to the study of such problems from various algorithmic paradigms~\cite{fptapproxdeletion,fptdeletion,approxdeletion1,approxdeletion2}, which include considering restricted classes of input, approximation algorithms~\cite{approx}, parameterized algorithms~\cite{bluebook} and kernalization~\cite{greenbook}. 

The \emph{parameterized complexity} paradigm seeks algorithms whose running time is upper bounded by a fixed polynomial once a chosen parameter $k$ is fixed, that is, running in time $f(k)\cdot n^{O(1)}$; such an algorithm is called \emph{fixed-parameter tractable}.
Focusing on this paradigm, some well-studied problems in this line include \textsc{Vertex Cover}~\cite{vc}, \textsc{Cluster Vertex Deletion}~\cite{cvd}, \textsc{Feedback Vertex Set}~\cite{fvs1,fvs2}, and \textsc{Planar Vertex Deletion}~\cite{pvd}.
%
When the target class is characterized by a finite set of forbidden subgraphs or minors, as is the case in the above examples, the problem is known to be fixed-parameter tractable~\cite{finitefpt,gm13,gm20}. 
The problem becomes considerably more involved for classes defined by an \emph{infinite} set of forbidden induced \emph{subgraphs}; notable examples of such classes include bipartite graphs, proper interval graphs, interval graphs, chordal graphs, chordal bipartite graphs and permutation graphs.\ctodo{When small deletion set is known, then problems become tractable on original graph}

Among the classes just listed, the parameterized complexity of vertex deletion has been settled in every case except that of \textsc{Chordal Bipartite Vertex Deletion} (defined below) and \textsc{Permutation Vertex Deletion}. 
Given the structural and algorithmic richness described above, it is perhaps surprising that the deletion complexity of chordal bipartite graphs has remained elusive; indeed, it is among the few classes in the classic book of Golumbic~\cite{golumbic} for which this question is still unresolved, and it has been posed as open several times in subsequent work~\cite{open1,open2, hebertjohnson2025}.
Formally, the problem is the following:

\smallskip
\begin{tcolorbox}[colback=gray!5!white,colframe=gray!75!black]
\textsc{Chordal Bipartite Vertex Deletion (CBVD)} \hfill \textbf{Parameter:} $k \in \mathbb{N}$\\[5pt]
\textbf{Input:} A graph $G$.\\[5pt]
\textbf{Output:} A vertex subset $S \subseteq V(G)$ with $|S| \le k$ such that $G - S$ is chordal bipartite.
\end{tcolorbox}

\smallskip
We resolve this open problem by showing that \textsc{Chordal Bipartite Vertex Deletion} indeed has a fixed parameter tractable algorithm parameterized by the natural parameter, via the following theorem.

\begin{restatable}{theorem}{mainthm}
    There exists an algorithm that runs in time $k^{O(k)} n^{O(1)}$ and solves \textsc{Chordal Bipartite Vertex Deletion} on any input instance $(G, k)$.
\end{restatable}

We would like to remark that this theorem also has implications for vertex deletion to \emph{weakly chordal} graphs, which is the class of graphs that do not contain induced cycles of length at least five or their complements.
For more information about the graph theoretic and algorithmic applications of weakly chordal graphs, we refer the reader to~\cite{minsep3}.
In particular it implies that \textsc{Weakly Chordal Vertex Deletion} is fixed parameter tractable when the input is restricted to bipartite graphs, since chordal bipartite graphs are exactly those which are bipartite and weakly chordal. 
This sharply contrasts the fact that on general graphs the problem is W[2] hard~\cite{weaklychordal}.

%

\paragraph{Related Works:} 

For graph classes with infinite forbidden-subgraph characterizations, a number of positive results have been obtained for classes of the kind discussed above.
Marx showed that \textsc{Chordal Vertex Deletion} is fixed-parameter tractable~\cite{marxchordal}. 
Cao and Marx later extended this result to \textsc{Chordal Editing}~\cite{caomarxchordal} where edge deletion and addition is also required. 
They also gave a fixed-parameter tractable algorithm for \textsc{Interval Vertex Deletion}~\cite{caomarxinterval}, deletion to the intersection graphs of intervals on the real line, which Cao later extended to \textsc{Interval Editing}~\cite{caoediting}. 
Ke et al.~\cite{keunitinterval}, showed that \textsc{Proper Interval Vertex Deletion}, deletion to the intersection graphs of intervals in which no interval properly contains another, is fixed-parameter tractable, and Cao later improved it to \textsc{Proper Interval Editing}~\cite{caounitediting}.

Not all such problems are tractable, however. As mentioned above, Heggernes et al.~\cite{weaklychordal} proved that \textsc{Weakly Chordal Vertex Deletion} is $W[2]$-hard, as is \textsc{Perfect Vertex Deletion}, the latter being deletion to perfect graphs, those with no induced odd cycle of length at least five nor their complements.
Similarly, the still-open status of \textsc{Permutation Vertex Deletion} motivated Bożyk et al.~\cite{permutation} to study \textsc{Bipartite Permutation Vertex Deletion}, deletion to the subclass of permutation graphs that are also bipartite; they showed this problem to be fixed-parameter tractable.
Another open problem in this line of questions is that of vertex deletion to \emph{strongly chordal} graphs.
A chordal graph is \emph{strongly chordal} if every even cycle of length at least six has an \emph{odd chord}, that is, a chord whose endpoints are at odd distance along the cycle.
The parameterized complexity of \textsc{Strongly Chordal Vertex Deletion} was listed as open by H\'ebert-Johnson~\cite{hebertjohnson2025}.
A nice characterization of Farber~\cite{farber} states that a graph $G$ is strongly chordal if and only if the incidence graph of its closed-neighborhood hypergraph is chordal bipartite. 
In particular, \textsc{Strongly Chordal Vertex Deletion} \emph{almost} reduces to \textsc{Chordal Bipartite Vertex Deletion}: deleting a vertex $v$ from $G$ corresponds to deleting a pair of vertices from this incidence graph, one representing $v$ and the other representing $N_G[v]$.
%

On a parallel, kernelization-based line of work, positive results are also known; here one seeks a polynomial-time preprocessing procedure that reduces any instance to an equivalent one whose size is bounded by a function of the parameter alone, called a \emph{kernel}. 
Polynomial kernels have been obtained for deletion to chordal~\cite{kernalcvd,open1}, interval~\cite{kernalivd}, proper interval~\cite{kernalunit,keunitinterval}, and bipartite permutation~\cite{kernalbiperm} graphs.

Another recurring theme in the study of vertex-deletion problems is the \emph{Erd\H{o}s--P\'osa property}, which captures a duality between packing and covering. 
A family $\mathcal{F}$ of graphs has the Erd\H{o}s--P\'osa property if there is a function $f$ such that every graph $G$ either contains $k$ vertex-disjoint subgraphs from $\mathcal{F}$, or a set of at most $f(k)$ vertices that intersects all of them~\cite{erdos1,erdos2}. 
When $\mathcal{F}$ is the family of obstructions to a graph class, such a duality directly yields approximation and kernelization algorithms for the corresponding vertex-deletion problem. 
For several of the classes discussed above, the obstructions are known to admit this property: in particular, it holds for the obstructions to chordal graphs~\cite{erdhoschordal}, and for the obstructions to interval graphs~\cite{erdhosinterval}.


%

\paragraph{Technical Overview:}
Our approach is inspired by, and shares its high-level strategy with, the algorithm of Cao and Marx for \textsc{Chordal Editing}~\cite{caomarxchordal}, which we briefly recall here.
As is standard for such problems, they first apply the technique of \emph{iterative compression}, reducing the problem to a compression version in which a \emph{hole cover} $M$ of $G$ -- a set of at most $k+1$ vertices whose removal makes $G$ chordal -- is given as part of the input, and one is asked to find a hole cover of size at most $k$ which is disjoint from $M$.
They find a shortest hole $H$ in $G$; if $H$ is short (of length $O(k)$), a bounded-degree branching step suffices to guess how the solution interacts with $H$, so the main difficulty is to handle long holes.

The \emph{very} high-level outline is as follows.
Through a sequence of polynomial-time steps that ``mark'' specific vertices of $H$, they find a subset of $V(H)$ together with a few \emph{canonical} separators in $G$ such that any hole cover must contain a vertex or a separator from this list. 
This allows them to apply a natural bounded-degree branching step, which yields the algorithm.

To go into a bit more detail, they first argue that every vertex outside $V(H)$ is adjacent either to at most three vertices of $H$, which must be consecutive, or to all of $H$; they denote the latter set by $A$. 
Since $G - M$, and consequently $\gma := G-(M\cup A)$, is chordal, it admits a \emph{clique tree}: a tree decomposition whose bags are exactly the maximal cliques of $\gma$.
For a nonempty $Q\subseteq V(H)$, let $\cala(Q)$ denote the connected components of $H-Q$, which we call \emph{arcs}. Initially, they consider $Q_0:=M\cap V(H)$.
For each sufficiently long arc $\mu\in\cala(Q_0)$, they take a shortest path $P_\mu := (K_1,K_2,\dots,K_p)$ in the clique tree between a bag containing the left endpoint of $\mu$ and a bag containing its right endpoint.
Let $T_\mu$ be the component of the clique tree obtained after deleting $K_1$ and $K_p$ that contains $K_2,\dots,K_{p-1}$.
The set $V_1(\mu)$ consists of the endpoints of $\mu$ together with the union of the bags in $T_\mu$.
Furthermore, the vertices of $G[V_1(\mu)]$ that lie on induced paths between the endpoints of $\mu$ are called $V_2(\mu)$. 
 
For ease of exposition, we denote an inclusion minimal vertex subset of $V_1(\mu)$ that separates the endpoints of an arc $\mu$, as a \emph{$\mu$-separator}, and note that every minimal separator is contained in $V_2(\mu)$.
It can be shown that any hole cover must contain a $\mu$-separator corresponding to at least one $\mu\in \cala(Q_0)$.
The major effort now is to find a superset $Z$ of $Q_0$ such that $(\star)$ any hole $H'$ intersecting a $\zeta$-separator $Y$, for a fixed $\zeta\in\cala(Z)$, also intersects every other $\zeta$-separator.
In this case the separators are interchangeable: $(\dagger)$ if $S$ is a hole cover containing a $\zeta$-separator $Y$ for some $\zeta\in\cala(Z)$, then $(S\setminus Y) \cup Y'$ is also a hole cover, where $Y'$ is any other $\zeta$-separator.
They do this by going through a case analysis of how a hole that intersects $Y$ can ``escape'' out of $V_2(\zeta)$, without intersecting $Y'$, and showing that each case can be taken care of by adding a $k^{O(1)}$ many vertices to the current $Z$.

Extending this argument to chordal bipartite graphs runs into many technical difficulties. 
First, we are not aware of any ``nice'' tree decompositions that \emph{characterize} chordal bipartite graphs. 
For example, the natural sounding definition where we ask for a tree decomposition where bags are \emph{bicliques} is false since $C_6$ has one.
As such, it is not clear how to apply the arguments above which seem to rely heavily on the existence of such a decomposition.
We overcome this difficulty by extracting out the definitions and observing that the arguments can be made to work, as long as the minimal separators are ``nice'', which induce bicliques in chordal bipartite graphs.
The second is that even after a natural marking scheme is applied, an analogous statement of $(\star)$ is \emph{not} true. 
There could still be holes that intersect a $\zeta$-separator and still ``escape'' the equivalent of $V_2(\zeta)$.
This requires us to pin down the exact structure of such holes and argue that even though they exist, the separators still are interchangeable, that is, they have the property analogous to $(\dagger)$, which is all we need for the argument to work.

\paragraph{Organization:}
The rest of the paper is organized as follows.
We first collect the standard tools we build on, including the iterative compression framework.
Section~\ref{sec:our_def} introduces the definitions and basic structural results that our marking scheme relies on, and Section~\ref{sec:marking_scheme} presents the marking scheme itself.
Section~\ref{sec:structure} analyzes the structure of the graph after the marking, and Section~\ref{sec:main_thms} uses this analysis to obtain the algorithm and prove the main theorem. 

\section{Preliminaries}

All graphs in this paper are finite, simple, and undirected; throughout, $n := |V(G)|$ for the graph $G$ under consideration.
For $t \in \mathbb{N}$ we write $[t] := \{1, \ldots, t\}$ and $[i,j] := \{i, i+1, \ldots, j\}$; note that the latter includes both endpoints.
For $X \subseteq V(G)$, we denote by $G[X]$ the subgraph of $G$ induced by $X$, and write $G - X := G[V(G) \setminus X]$, abbreviating $G - \{v\}$ to $G - v$.
%
Two disjoint sets $X, Y \subseteq V(G)$ are \emph{anticomplete} if $G$ has no edge with one endpoint in each.
A set $X \subseteq V(G)$ induces a \emph{biclique} with sides $X_1, X_2$ if $X = X_1 \cup X_2$, both sides are independent sets, and every vertex of $X_1$ is adjacent to every vertex of $X_2$.
We write $C_t$ for the cycle on $t$ vertices and call $C_3$ a \emph{triangle}; a graph is \emph{$F$-free} (or $\{F_1, F_2\}$-free) if it has no induced subgraph isomorphic to $F$ (respectively, to any $F_i$).

\paragraph{Walks, paths, and cycles.}
A \emph{walk} in $G$ is a sequence $W = (w_1, \ldots, w_m)$ of vertices, $m \geq 1$, in which consecutive vertices are adjacent; it is \emph{closed} if $w_1 = w_m$.
A \emph{path} is a walk whose vertices are pairwise distinct, and its \emph{length} is its number of edges.
The \emph{internal} vertices of a walk are $w_2, \ldots, w_{m-1}$.
%
A closed walk whose internal vertices are distinct is called a \emph{cycle}.
%
A \emph{chord} of a cycle (or path) is an edge of $G$ joining two of its non-consecutive vertices; a path or cycle is \emph{induced} if it has no chord.
For vertex sets $A, B \subseteq V(G)$, an \emph{$A$--\,$B$ path} is a path whose first vertex lies in $A$, whose last vertex lies in $B$.
If $A = \{a\}$, $B=\{b\}$, we simply call them 
$a$--\,$b$ paths.
%
For a walk $W = (w_1, \ldots, w_m)$ we write $W^{-1} := (w_m, \ldots, w_1)$.
Given walks $W_1$ and $W_2$ such that the last vertex of $W_1$ and the first vertex of $W_2$ are adjacent or equal, their \emph{concatenation} $W_1 \circ W_2$ is the walk obtained by appending $W_2$ to $W_1$, where the shared vertex is not repeated.
%
Finally, for a path $P = (p_1, \ldots, p_c)$ and $i \leq j$, we use $[p_i, p_j]$ to denote the vertex set $\{p_i, \ldots, p_j\}$ and refer to $(p_i, \ldots, p_j)$ as a subpath of $P$.

\paragraph{Chordal bipartite graphs.}
For the purposes of this paper, we define a \emph{hole} to be an induced cycle of length at least five; in particular, an induced $C_4$ is \emph{not} a hole.
A graph is \emph{chordal bipartite} if it is bipartite and every cycle of length at least six has a chord, or equivalently, if it contains neither a triangle nor a hole.

    

\paragraph{Neighborhoods.}
Let $G$ be a graph, $d \geq 1$, and $Z, X \subseteq V(G)$.
We define
$$
N^{d,G}_Z(X) \ := \ \{\, u \in Z \setminus X \ \mid \ \mathsf{dist}_G(u, X) \leq d \,\}
\qquad \text{and} \qquad
N^{d,G}_Z[X] \ := \ N^{d,G}_Z(X) \cup (X \cap Z),
$$
where $\mathsf{dist}_G(u,v)$ is the minimum length of a $u$--\,$v$ path in $G$, taken to be $\infty$ if none exists, and $\mathsf{dist}_G(u, X) := \min_{x \in X} \mathsf{dist}_G(u, x)$.
We write $N^{d,G}_Z(v)$ and $N^{d,G}_Z[v]$ for $N^{d,G}_Z(\{v\})$ and $N^{d,G}_Z[\{v\}]$.
To reduce clutter we sometimes use $Z$ in the subscript to mean $Z \cap V(G)$.
We omit the superscript $d$ when $d = 1$, the superscript $G$ when the graph is clear from context, and the subscript $Z$ when $Z = V(G)$.

\paragraph{Holes: indexing, arcs, and windows.}
Let $H = (h_1, h_2, \ldots, h_\ell, h_{\ell+1})$ be a hole, where $h_{\ell+1} = h_1$.
Indices of hole vertices are taken modulo $\ell$.
%
An \emph{arc} of $H$ is a subpath $\alpha = (h_i, h_{i+1}, \ldots, h_j)$ of $H$; we write $l(\alpha) := i$ and $r(\alpha) := j$, and use $[h_i, h_j]$ to denote the vertex \emph{set} $\{h_i, h_{i+1}, \ldots, h_j\}$, with the half-open variants $[h_i, h_j) := [h_i, h_j] \setminus \{h_j\}$ and $(h_i, h_j] := [h_i, h_j] \setminus \{h_i\}$.
The \emph{complementary arc} of $\alpha$ is the arc $(h_j, h_{j+1}, \ldots, h_i)$.
For an arc $\alpha$ and an integer $c$, $H(\alpha, c)$ is the arc $(h_{l(\alpha)-c}, \ldots, h_{r(\alpha)+c})$.
We abbreviate $H((h_i), c)$ to $H(i, c)$.
%

\paragraph{Separators.}
Let $G$ be a graph and $a, b \in V(G)$.
A set $Y \subseteq V(G)$ is an \emph{$a$--\,$b$ separator} if every $a$--\,$b$ path in $G$ intersects $Y$, and it is \emph{minimal} if no proper subset of it is an $a$--\,$b$ separator.
Note that, throughout this paper, we allow $a$ and $b$ themselves to belong to a separator; observe that a minimal $a$--\,$b$ separator intersecting $\{a, b\}$ is exactly $\{a\}$ or $\{b\}$.

\section{Algorithmic and Structural Preliminaries}

In this section we collect the standard tools our algorithm builds on. The first subsection contains a handful of facts about holes, and chordal bipartite graphs that we need or invoke repeatedly later on; the second subsection recalls the iterative compression framework and shows, in the usual way, that it suffices to solve the compression version of our problem.


\subsection{Preliminary Graph Theory}

We need the following simple lemmas. 
Lemma~\ref{lem:cycle_with_hole} is used to certify that a hole exists once we have located a closed walk with the right local structure and Lemma~\ref{lem:find_hole} is needed to ensure that parts of our algorithm can be implemented efficiently.

\begin{lemma}\label{lem:cycle_with_hole}
    Let $G$ be a graph, let $C$ be a closed walk in $G$. Let $v_1, v_2, v_3, v_4\in V(C)$ be four distinct consecutive vertices on~$C$, with the property that $v_2$ and $v_3$ appear exactly once in $C$ and has degree~$2$ each in $G[V(C)]$, and $v_1 v_4 \notin E(G)$. Then $G[V(C)]$ contains a hole.
\end{lemma}
\begin{proof}
    Write $C = (u_0, u_1, \ldots, u_m)$ and, after relabeling, assume $v_j = u_j$ for $j \in [4]$. 
    Since $v_2$ and $v_3$ appear exactly once in $C$, 
    the sub-walk $W' := (u_4, u_5, \ldots, u_m = u_0, u_1)$ certifies the existence of a $v_4$--\,$v_1$ path in $G[V(C) \setminus \{v_2,v_3\}]$. 
    Fix a shortest such path $P$, which must be induced.
    We show $C' := (v_1, v_2, v_3, v_4) \circ P$ is a hole. 
    Since $P$ is induced, there are no chords within $P$, and since $v_2$ and $v_3$ each have degree~$2$ in $G[V(C)]$, they have no neighbors in $V(C')$ beyond $v_1,v_3$ and $v_2,v_4$ respectively, so no chord of $C'$ is incident to either. 
    Hence $C'$ is an induced cycle.
    Finally, as $v_1 v_4 \notin E(G)$, the path $P$ contributes at least one interior vertex.
    Therefore $|V(C')| \geq 5$ which concludes the proof of the lemma.
\end{proof}

\begin{lemma}\label{lem:find_hole}
    Let $G$ be a graph. There exists an algorithm that runs in $n^{O(1)}$ time and outputs the shortest hole in $G$ if it exists.
\end{lemma}
\begin{proof}
    For a triple $v_1,v_2,v_3\in V(G)$ with $v_1v_2,v_2v_3\in E(G)$ and $v_1v_3\notin E(G)$, let $D:=(N(v_1)\cap N(v_3))\cup(N(v_2)\setminus\{v_1,v_3\})$ and let $P$ be a shortest $v_1$--$v_3$ path in $G-D$. 
    We claim $H_{v_1,v_2,v_3} := P \circ (v_3, v_2, v_1)$ is a hole. 
    Since $P$ is a shortest induced path in $G - D$, there cannot be a chord with both endpoints in $V(P)$. 
    Moreover, $P$ has at least two internal vertices, since otherwise it would lie in $N(v_1) \cap N(v_3) \subseteq D$, contradicting $P \subseteq G - D$.
    Hence $|H_{v_1,v_2,v_3}| \geq 5$. 
    Finally, $v_2$ is not adjacent to any internal vertex of $P$ since $D$ excludes $N(v_2) \setminus \{v_1, v_3\}$, and $v_1 v_3 \notin E(G)$ by assumption. 
    Therefore $H_{v_1,v_2,v_3}$ is a hole.
    
    The algorithm iterates over all $O(n^3)$ such triples, computes $P$ by BFS in $G - D$, and outputs the shortest $H_{v_1,v_2,v_3}$ found. 
    To see that it finds a minimum-length hole, let $\tilde{H}$ be any hole of length $l$ and take three consecutive vertices $v_1, v_2, v_3$ on $\tilde{H}$. 
    The path along $\tilde{H}$ from $v_1$ to $v_3$ avoiding $v_2$ has length $l - 2$ and lies entirely in $G - D$, since any internal vertex in $D$ would form a chord of $\tilde{H}$. 
    Hence $|H_{v_1,v_2,v_3}| \leq l$, so the algorithm outputs a hole of minimum length. 
    Finally we note that the running time is clearly $n^{O(1)}$, which concludes the proof of the lemma.
\end{proof}

We need the following lemma that combines the $O(n+m)$\ctodo{change $m$ with $|E(G)|$} bound on the total number of minimal separators of a chordal bipartite graph due to Kloks, Liu, and Poon~\cite{minseps2} with the polynomial-delay algorithm of Kloks and Kratsch~\cite{minseps1} for listing all minimal separators of an arbitrary graph.
We remark that a weaker bound of $O(n + \binom{m}{2})$ on the number of minimal separators in a chordal bipartite graph is also given in the survey by  Brandstädt, Le, and Spinrad~\cite{minsep3}.

\begin{proposition}\label{prop:cb_find_min_sep}
    Let $G$ be a chordal bipartite graph and let $s,t \in V(G)$. There exists at most $O(n^2)$ many $s$--$t$ minimal separators in $G$ and furthermore, they can be enumerated in $n^{O(1)}$ time.
\end{proposition}

\ctodo{!}

We also need the following lemma which is a version of the fact that minimal separators in chordal bipartite graphs form bicliques, see for example the paper by Golumbic and Goss~\cite{minsep4}, or Kloks, Liu, and Poon~\cite{minseps2}.

\begin{lemma}\label{lem:chordal_bipartite_min_sep}
    Let $G$ be a chordal bipartite graph and let $a,b \in V(G)$. Let $Y \subseteq V(G)$ be a minimal $a$--\,$b$ separator in $G$, and let $u,v \in Y$. \ctodo{claude says to say $Y\cap \{a, b\} = \emptyset$}
    Let $C_a$ and $C_b$ denote the connected components of $G-Y$ that contain $a$ and $b$, respectively. Then $N_{Y\cup C_a}[u] \cap N_{Y\cup C_a}[v] \neq \emptyset$ and $N_{Y\cup C_b}[u] \cap N_{Y\cup C_b}[v] \neq \emptyset$.
\end{lemma}
\begin{proof}
    Assume $u$ and $v$ are distinct and non-adjacent, since otherwise the conclusion is immediate. Furthermore, both $u$ and $v$ must have a neighbor in each of $C_a$ and $C_b$. Indeed, without loss of generality, if $u$ had no neighbor in $C_a$, then $N(C_a) \subseteq Y \setminus \{u\}$ would be an $a$--\,$b$ separator which contradicts the minimality of $Y$.
    Now suppose for a contradiction that $N_{C_a}(u) \cap N_{C_a}(v) = \emptyset$ and let $P_a := (x_1, \ldots, x_k)$ be a shortest $N_{C_a}(u)$--\,$N_{C_a}(v)$ path in $G[C_a]$. This is well defined since $C_a$ is connected, and satisfies $k \geq 2$ since $N_{C_a}(u) \cap N_{C_a}(v) = \emptyset$. Let $P_b := (y_1, \ldots, y_m)$ be a shortest $N_{C_b}(v)$--\,$N_{C_b}(u)$ path in $G[C_b]$. The concatenation $C := (u)\circ P_a\circ (v)\circ P_b\circ (u)$ is a cycle in $G$. 
    
    Set $w := x_3$ if $k \geq 3$ and $w := v$ if $k = 2$. We apply Lemma~\ref{lem:cycle_with_hole} to the four consecutive vertices $u, x_1, x_2, w$ on $C$. The vertex $x_1$ has degree~$2$ in $G[V(C)]$: it cannot be adjacent to $v$ as $N_{C_a}(u) \cap N_{C_a}(v) = \emptyset$, to any $y_j$ as $C_a$ and $C_b$ are disjoint components of $G - Y$, or to $x_i$ for $i \geq 3$ by minimality of $P_a$. By a symmetric argument, the vertex $x_2$ also has degree~$2$ in $G[V(C)]$. Finally, $uw \notin E(G)$: if $k \geq 3$ then $ux_3 \in E(G)$ would contradict minimality of $P_a$, and if $k = 2$ then $w = v$ and $uv \notin E(G)$ by assumption. 
    Lemma~\ref{lem:cycle_with_hole} therefore yields a hole in $G[V(C)]$, contradicting the fact that $G$ is chordal bipartite. Hence $N_{C_a}(u) \cap N_{C_a}(v) \neq \emptyset$, giving $N_{Y \cup C_a}[u] \cap N_{Y \cup C_a}[v] \neq \emptyset$. By a symmetric argument we conclude $N_{Y \cup C_b}[u] \cap N_{Y \cup C_b}[v] \neq \emptyset$, which completes the proof of the lemma.
\end{proof}





\subsection{Algorithmic Preliminaries}

We introduce the compression version of \textsc{Chordal Bipartite Vertex Deletion} below.


\begin{tcolorbox}[colback=gray!5!white,colframe=gray!75!black]
    \textsc{Chordal Bipartite Vertex Deletion Compression} \hfill \textbf{Parameter:} $k,|M| \in \mathbb{N}$\\[5pt]
    \textbf{Input:} A graph $G$, a vertex subset $M \subseteq V(G)$ such that $G-M$ is chordal bipartite.\\[5pt]
    \textbf{Output:} A vertex subset $Z \subseteq V(G)$ with $|Z| \le k$ such that $G-Z$ is chordal bipartite.
\end{tcolorbox}

We call a set $Z \subseteq V(G)$ with $|Z| \leq k$ such that $G - Z$ is chordal bipartite a \emph{solution} for the instance $(G, M, k)$.
We next sketch how an algorithm for \cbvdc yields an algorithm with the same running time, up to constant factors in the exponent, for \cbvd.

\begin{theorem}\label{thm:iterative_compression}
    If there exists an algorithm $\hat{\mathcal{A}}$ that runs in time $|\hat{M}|^{O(|\hat{M}|)} n^{O(1)}$ and solves \cbvdc for any instance $(\hat{G}, \hat{M}, \hat{k})$, then there exists an algorithm running in time $k^{O(k)} n^{O(1)}$ that solves \cbvd on any instance $(G, k)$.
\end{theorem}
\begin{proof}
    The algorithm proceeds as follows. Fix an arbitrary ordering $(v_1, \dots, v_n)$ of the vertices of $G$, set $G_i := G[\{v_1, \dots, v_i\}]$ for each $i \in [n]$, and initialize $S_k := \{v_1, \dots, v_k\}$. 
    At each step $i \in [k, n-1]$, given $S_i$, define $M_{i+1} := S_i \cup \{v_{i+1}\}$ and run $\hat{\mathcal{A}}$ on the instance $(G_{i+1}, M_{i+1}, k)$. 
    If $\hat{\mathcal{A}}$ returns a set $Z$ with $|Z| \leq k$ and $G_{i+1} - Z$ chordal bipartite, set $S_{i+1} := Z$; otherwise, return that $G$ has no solution of size at most $k$.

    We verify correctness. 
    The base case holds since $G_k - S_k$ is the empty graph. 
    Since $G_{i+1} - M$ is an induced subgraph of $G_i - S_i$, and hence chordal bipartite, we conclude that $(G_{i+1}, M_{i+1}, k)$ is a valid compression instance. 
    If $\hat{\mathcal{A}}$ returns a vertex subset, then by correctness of $\hat{\mathcal{A}}$, the output is correct. 
    Otherwise, for contradiction, let $\tilde{Z}$ be a solution for $G$, then $\tilde{Z} \cap V(G_{i+1})$ would be a solution for $G_{i+1}$ of size at most $k$, as $G_{i+1} - (\tilde{Z} \cap V(G_{i+1}))$ is a subgraph of $G - \tilde{Z}$ and hence chordal bipartite. 
    This contradicts the output of $\hat{\mathcal{A}}$, thereby completing the proof of correctness. 
    For the running time, the algorithm makes at most $n$ calls to $\hat{\mathcal{A}}$, each on an instance of at most $n$ vertices with parameter $k$ and $|M| \leq k+1$, and hence the total running time is $n \cdot (k+1)^{O(k+1)} n^{O(1)}$ which is $k^{O(k)} n^{O(1)}$.
\end{proof}

\section{Setting up the Marking Scheme}\label{sec:our_def}

Throughout the next three sections, we fix a graph $G$ and a set $M\subseteq V(G)$ for which $G-M$ is chordal bipartite.
Define $\kappa := |M|$.
We further assume that $G$ contains neither a $C_3$ nor a hole of size at most $\red{48}$.
Let $H = (h_1,h_2,\dots,h_{\ell+1})$ denote the smallest hole in $G$. 
Observe that $V(H)\cap M$ is non-empty. 
Relabeling vertices if necessary, assume that $h_1 = h_{\ell+1} \in M$. 
We remark that we do this solely to ensure that the arcs of $H-M$ does not ``wrap around'' the hole.

We say that a vertex $v \in V(G)$ is \emph{alternating} if $N_H(v) \neq \emptyset$ and for every $i \in [\ell]$ we have $h_i \in N(v)$ if and only if $h_{i+2} \in N(v)$. 
Let $A$ denote the set of all alternating vertices of $G$, let $A_1 = A\cap N(h_1)$ and $A_2 = A\cap N(h_2)$. Observe that $A = A_1\cup A_2$ and $A_1\cap A_2 = \emptyset$. 
Also, $A = \emptyset$ whenever $|H|$ is odd, since otherwise an alternating vertex would be adjacent to every vertex of $H$, contradicting that $G$ is $C_3$-free. 
Also note that $A \cap V(H) = \emptyset$.
Let $M_o := M \setminus A$ and $M_a := M \cap A$. 
Throughout, we write $\gma := G - (M \cup A)$. 
Since $\gma$ is an induced subgraph of $G - M$, it is chordal bipartite.
Next we record two simple lemmas that follow from the minimality of $H$, and the fact that $G$ is $C_3$-free.

\begin{lemma}\label{obs:non_a_is_local}
    For every $v\in V(G)\setminus A$, we have $|N_H(v)|\leq 2$. 
    Moreover, if $|N_H(v)|=2$, then the two neighbors of $v$ on $H$ are at distance exactly two on $H$.
\end{lemma}
\begin{proof}
    Let $v\in V(G)\setminus A$ and suppose $|N_H(v)|\ge 3$. Since $v$ is not alternating, without loss of generality there exists $h_i\in N_H(v)$ such that $h_{i+2}\notin N_H(v)$. Relabel the cycle so $i=1$, and let $j\in[\ell]$ be the smallest index satisfying $j>1$ and $h_j\in N_H(v)$. As $|N_H(v)|\ge 3$, as $G$ is $C_3$-free, and by choice of $h_1$ we have $3<j<\ell-1$. Then the cycle $(v,h_1,h_2,\dots,h_j,v)$ is a hole strictly shorter than $H$, contradicting the minimality of $H$. Hence $|N_H(v)|\le 2$.
    
    Similarly, suppose $|N_H(v)|=2$ and, after relabeling if necessary, let $h_1,h_j\in N_H(v)$. Since $G$ is $C_3$-free, $j\notin\{2,\ell\}$. If $j\notin \{3,\ell-1\}$, then the cycle $(v,h_1,h_2,\dots,h_j,v)$ is a hole strictly shorter than $H$, contradicting the minimality of $H$. Hence $j\in \{3,\ell-1\}$, and the two neighbors of $v$ on $H$ are at distance exactly two on $H$.
\end{proof}

\begin{lemma}\label{obs:a_is_biclique}
    $A$ induces a biclique in $G$ with $A_1,A_2$ forming the sides of the bipartition.
\end{lemma}
\begin{proof}
    Since we have already observed that $A = A_1\cup A_2$ and $A_1\cap A_2 = \emptyset$, we only need to argue about the edges in $G[A]$.
    To this end, observe that if $a, a' \in A_1$ with $aa' \in E(G)$, then $(a, a', h_1)$ is a triangle, a contradiction. Hence $G[A_1]$, and by a symmetric argument $G[A_2]$, are independent sets.
    It remains to show that every $a \in A_1$ is adjacent to every $a' \in A_2$. Aiming for a contradiction, suppose $aa' \notin E(G)$. Then $(a, h_1, h_2, a', h_4, h_5, a)$ is a cycle of length~$6$. We verify this cycle is induced. Since $a \in A_1$ and $a' \in A_2$, we have $ah_2, ah_4, a'h_1, a'h_5 \notin E(G)$. The non-edge $aa'$ is our assumption. The pairs $h_1 h_4$, $h_2 h_5$ and $h_2 h_4$ are non-edges since otherwise we obtain a hole smaller than $H$. Hence the cycle is a $C_6$, contradicting that $G$ has no holes of length at most $48$.
\end{proof}

\begin{figure}[ht]
    \centering
\begin{tikzpicture}[line cap=round]
  \def\R{3}

  \foreach \sa/\ea in {60/120, 300/360, 180/240}{
    \fill[zband] (\sa:2.8) arc[start angle=\sa, end angle=\ea, radius=2.8]
      -- (\ea:3.2) arc[start angle=\ea, end angle=\sa, radius=3.2] -- cycle;
  }

  \fill[donut] (246:2.05) arc[start angle=246, end angle=294, radius=2.05]
      -- (294:3.14) arc[start angle=294, end angle=246, radius=3.14] -- cycle;

  \fill[projband] (15:2.86) arc[start angle=15, end angle=45, radius=2.86]
      -- (45:3.14) arc[start angle=45, end angle=15, radius=3.14] -- cycle;

  \draw[gray!70, line width=0.6pt] (0,0) circle (\R);
  \draw[holearc] (7.5:\R)   arc[start angle=7.5,   end angle=52.5,  radius=\R]; 
  \draw[holearc] (247.5:\R) arc[start angle=247.5, end angle=292.5, radius=\R]; 
  \draw[holearc] (127.5:\R) arc[start angle=127.5, end angle=172.5, radius=\R]; 

  \coordinate (g1) at (283:2.55);
  \coordinate (g2) at (277:2.28);
  \coordinate (g3) at (261:2.28);
  \coordinate (g4) at (254:2.55);
  \coordinate (y1) at (268.5:2.58);
  \coordinate (y2) at (271:2.18);
  \draw[meshedge] (285:\R) -- (g1);
  \draw[meshedge] (g1) -- (g2);
  \draw[meshedge] (277.5:\R) -- (g2);
  \draw[meshedge] (262.5:\R) -- (g3);
  \draw[meshedge] (g3) -- (g4);
  \draw[meshedge] (255:\R) -- (g4);
  \draw[meshedge] (g2) -- (y1);
  \draw[meshedge] (y1) -- (g3);
  \draw[meshedge] (g2) -- (y2);
  \draw[meshedge] (y2) -- (g4);
  \draw[fence] plot[smooth, tension=0.8]
    coordinates {(270:3.32) (270:\R) (268.5:2.58) (271:2.18) (270:1.9)};

  \coordinate (u) at (23:2.3);
  \coordinate (w) at (35:2.55);
  \draw[meshedge] (u) -- (30:\R);
  \draw[meshedge] (u) -- (w);
  \draw[meshedge] (w) -- (37.5:\R);

  \coordinate (a)  at (-0.35,0.9);
  \coordinate (ap) at (0.36,0.66);
  \foreach \ang in {120,105,90,75,60}     \draw[aedge] (a)  -- (\ang:\R);
  \foreach \ang in {112.5,97.5,82.5,67.5} \draw[aedge] (ap) -- (\ang:\R);
  \draw[orange!75!black, line width=0.7pt] (a) -- (ap);
  \node[gray!60!orange, font=\footnotesize, rotate=36]  at (126:2.68) {$\cdots$};
  \node[gray!60!orange, font=\footnotesize, rotate=-36] at (54:2.68)  {$\cdots$};

  \coordinate (m) at (150:4.1);
  \draw[red!75!black!50, line width=0.55pt] (m) -- (150:\R);
  \draw[red!75!black!50, line width=0.55pt] (m) -- (135:\R);

  \foreach \i in {2,3,...,16,18,19,...,24,26,27,...,32,34,35,...,48}
    \node[holevx] at ({90-(\i-1)*7.5}:\R) {};
  \node[mvx] at (90:\R)  {};
  \node[mvx] at (330:\R) {};
  \node[mvx] at (210:\R) {};
  \node[sepvx] at (270:\R) {};
  \node[sepvx] at (y1) {};
  \node[sepvx] at (y2) {};
  \foreach \p in {g1,g2,g3,g4} \node[gmavx] at (\p) {};
  \node[gmavx] at (u) {};
  \node[gmavx] at (w) {};
  \node[avxone] at (a)  {};
  \node[avxtwo] at (ap) {};
  \node[mvx]    at (m)  {};

  \node[figlbl, anchor=south east] at (88:3.3) {$h_1\in M$};
  \node[font=\scriptsize, gray!30!black, anchor=south] at (82.5:3.3) {$h_2$};
  \node[font=\scriptsize, gray!30!black, anchor=south] at (75:3.3)   {$h_3$};
  \node[figlbl, anchor=south east] at ($(m)+(0.25,0.14)$) {$m\in M_o$};
  \node[figlbl, anchor=east] at (-0.49,0.9) {$a\in A_1$};
  \node[figlbl, anchor=north] at ($(ap)+(0,-0.16)$) {$a'\in A_2$};
  \node[font=\scriptsize, gray!25!black, anchor=north] at ($(u)+(0,-0.09)$) {$u$};
  \node[font=\scriptsize, gray!25!black, anchor=east] at ($(w)+(-0.09,0)$) {$w$};
  \node[figlbl, violet!60!black] at (16:3.62) {$\pi(u)$};
  \node[figlbl, red!60!black] at (208:3.6) {$Z_0$};
  \draw[<->, gray!85, line width=0.5pt]
    (332:3.42) arc[start angle=332, end angle=358, radius=3.42];
  \node[figlblsm, gray!30!black] at (345:3.72) {$\red{50}$};
  \node[figlbl, blue!65!black] at (31:3.55)  {$\mu_1$};
  \node[figlbl, blue!65!black] at (251:3.5)  {$\mu_2$};
  \node[figlbl, blue!65!black] at (163:3.5)  {$\mu_3$};
  \node[figlblsm, anchor=south west] at (52.5:3.1) {$h_{l(\mu_1)}$};
  \node[figlblsm, anchor=west]       at (7.5:3.12) {$h_{r(\mu_1)}$};
  \node[figlbl, green!40!black, anchor=north] at (270:3.55) {$Y\in\caly_{\mu_2}$};
  \node[figlbl, green!40!black] at (265:1.52) {$\calh_{\mu_2}$};
  \draw[green!45!black!50, line width=0.4pt] (265:1.68) -- (267:2.08);
  \node[font=\large] at (202:2.4) {$H$};
\end{tikzpicture}
    \caption{The objects of Section~\ref{sec:our_def}; distances along $H$ are not to scale.
    Red squares are vertices of $M$: three lie on the smallest hole $H$ (and necessarily belong to $M_o$), and $m \in M_o$ lies off it, with its two $H$-neighbors at distance two on $H$ (Lemma~\ref{obs:non_a_is_local}).
    The shaded red bands form $Z_0$, and the blue arcs are the resulting \msegs $\mu_1, \mu_2, \mu_3 \in \calm$.
    Orange triangles are alternating vertices: $a \in A_1$ (filled) and $a' \in A_2$ (open) are adjacent to every second vertex of $H$, and $A$ induces a biclique (Lemma~\ref{obs:a_is_biclique}).
    The green diamonds form a minimal $h_{l(\mu_2)}$--\,$h_{r(\mu_2)}$ separator $Y \in \caly_{\mu_2}$ of $\gma$; note that $Y$ must intersect $V(\mu_2)$, and that the union $\calh_{\mu_2}$ of all such separators (shaded green) hugs $\mu_2$ (Observation~\ref{obs:calh_is_donut}).
    The shaded violet band on $\mu_1$ is the projection $\pi(u)$ of $u \in V(\gma)$; these are all the vertices of $H$ within distance three of $u$ in $\gma$. They are always contained in a short arc (Lemma~\ref{lem:vertex_projection_is_local}).}
    \label{fig:setup}
\end{figure}
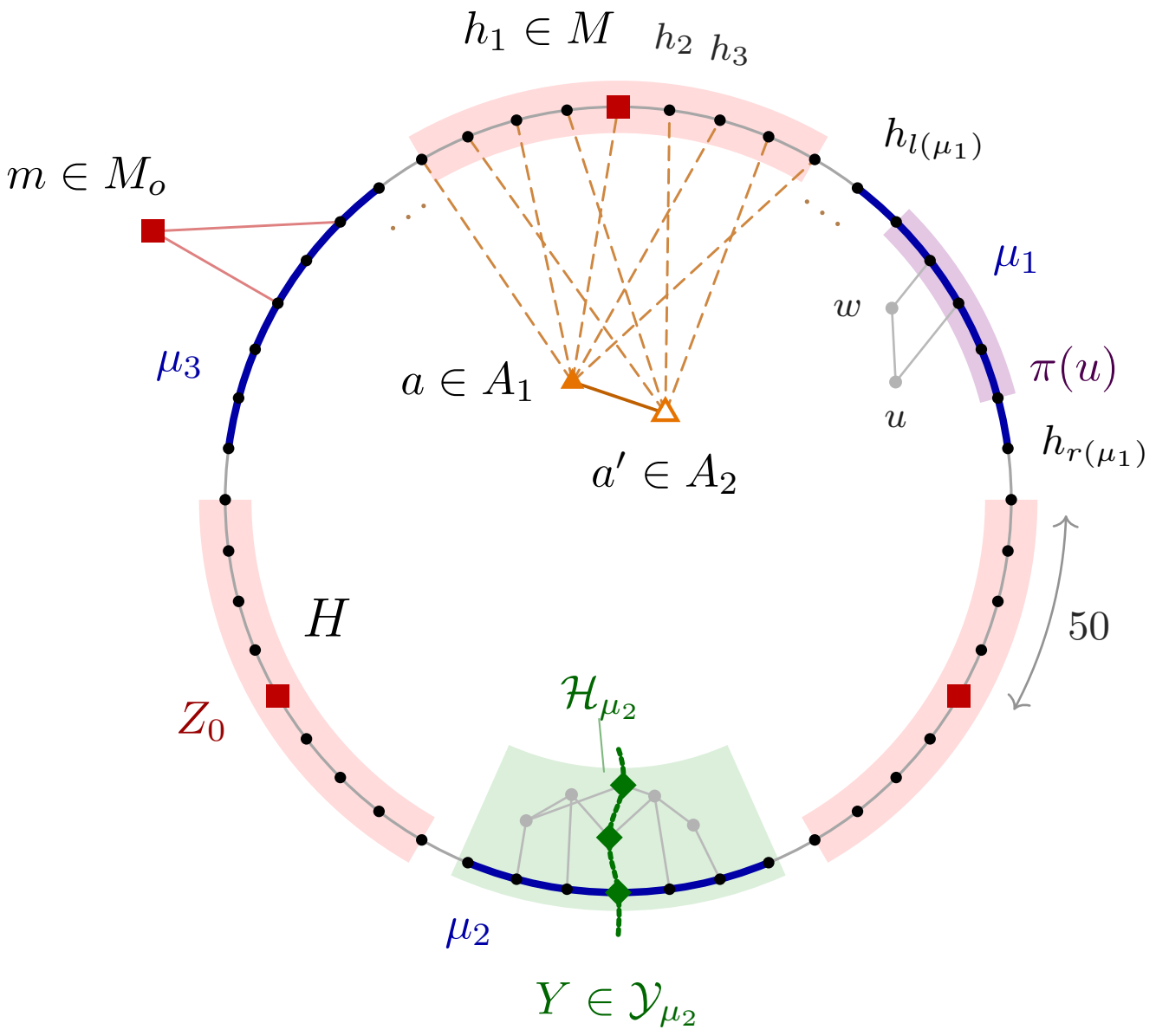

\noindent To describe the marking scheme, we need the following definitions, illustrated in Figure~\ref{fig:setup}:
\ctodo{split into two later}

\begin{itemize}[label = --, leftmargin = 2em, itemsep = 0pt]
  \item Define $Z_0 := \{h_i\in V(H) : H(i,\red{50})\cap M \neq \emptyset\}$; we will use $Z_0$ later on, to initialize the set of ``marked vertices''.\ctodo{!}

  \item An arc $\mu$ of $H$ is a \emph{\mseg} if it forms a connected component of $H-Z_0$. We denote the set of all \msegs by $\calm$. Notice, $\mu\in\calm$ if and only if $h_{l(\mu)-\red{51}}, h_{r(\mu)+\red{51}} \in M$ and $H(\mu,\red{50})\cap M = \emptyset$. 

  \item For $\mu\in \calm$, we define $\caly_\mu$ to be the set of all minimal $h_{l(\mu)}$--\,$h_{r(\mu)}$ separators in $\gma$, and use $\calh_\mu$ to denote $\bigcup_{Y \in \caly_\mu} Y$. We write $\caly := \bigcup_{\mu \in \calm} \caly_\mu$ and $\calh := \bigcup_{\mu \in \calm} \calh_\mu$. 
  
  \item For an arc $\alpha$ of $H$ satisfying $V(\alpha)\subseteq V(\mu)$ for some $\mu\in\calm$, we define $\caly(\alpha)$ to be the set of all $Y \in \caly$ such that $Y \cap V(\alpha) \neq \emptyset$ and $\calh(\alpha) = \bigcup_{Y \in \caly(\alpha)} Y$. \\[-13pt]

  \ctodo{added a bullet here}
  \item For an arc $\alpha$ as above and an integer $c$, we write $\caly(\alpha, c) := \caly(H(\alpha, c))$ and $\calh(\alpha, c) := \calh(H(\alpha, c))$, abbreviating $\caly((h_s),c)$ and $\calh((h_s),c)$ to $\caly(s,c)$ and $\calh(s,c)$; the same convention applies to $\calh^+$ once it is defined.

  \item For any vertex subset $U \subseteq V(\gma)$, we define its \emph{projection} to be $\pi(U) := N^{3,\gma}_{H}[U]$.\ctodo{!} Slightly abusing notation, we use $\pi(v)$ to denote $\pi(\{v\})$. \\[-13pt]
  
  \item For any vertex $m \in M_o$, we make a similar definition by setting $\pi(m) := N^{3,\hat{G}^{{\sf \overline{ma}}}}_{H}[m]$, where $\hat{G}^{{\sf \overline{ma}}} = G[V(\gma) \cup \{m\}]$.
\end{itemize}

Observe that $|\calm| \leq \kappa$, since $|M| = \kappa$.
Also, if $\mu$ is a \mseg, then corresponding to every vertex of $\mu$ there exists a minimal $h_{l(\mu)}$--\,$h_{r(\mu)}$ separator in $\gma$ that contains it. 
Hence $V(\mu)\subseteq \calh_{\mu}$, and consequently $\bigcup_{\mu\in \calm} V(\mu) \subseteq \calh$.
The following observation is an immediate consequence of Lemma~\ref{lem:chordal_bipartite_min_sep}.\ctodo{make change here if made earlier change}


\begin{observation}\label{obs:calh_is_donut}
    Let $\mu\in\calm$, $\alpha$ be an arc in $H$ satisfying $V(\alpha)\subseteq V(\mu)$. 
    For every $Y \in \caly(\alpha)$ and every $v \in Y$, we have $N_{\alpha}^{2,\gma}[v] \neq \emptyset$ and consequently $\pi(v) \cap V(\alpha) \neq \emptyset$.
\end{observation}

The main theorem of this section, Theorem~\ref{thm:need_minimal_separator} states that any set $S$ such that $G-S$ is chordal bipartite, either has a non-empty intersection with $Z_0$ or contains an element of $\caly$. In order to prove this theorem, we need the following lemma which shows that the projection of a single vertex, or a pair of adjacent vertices, is contained in an arc of constant length.

\begin{lemma}\label{lem:vertex_projection_is_local}
    Let $u,v \in V(\gma) \cup M_o$ satisfy $u\in N[v]$ and $|\{u,v\}\cap M|\leq 1$. Then there exists an index $i\in [\ell]$ such that $\pi(u) \cup \pi(v) \subseteq H(i,\red{5})$.
\end{lemma}
\begin{proof}
    If both $\pi(u)$ and $\pi(v)$ are empty the lemma is immediate, so assume without loss of generality that $\pi(u)$ is non-empty. 
    If $\pi(v) = \emptyset$, we may prove the lemma for the case obtained by redefining $v := u$. So assume that $\pi(v)$ is also non-empty. 
    We give the proof for $u, v \in V(\gma)$; the cases where $u \in M_o$ or $v \in M_o$ are identical, replacing $\gma$ by $G[V(\gma) \cup \{u\}]$ or $G[V(\gma) \cup \{v\}]$ appropriately. 

    Suppose for a contradiction that $\pi(u) \cup \pi(v)$ is not contained in any arc of $H$ of length~$\red{10}$.  
    Fix $h_i \in \pi(x)$ and $h_j \in \pi(y)$ for some $x, y \in \{u, v\}$ with $j \notin [i-\red{10}, i+\red{10}]$. 
    By definition of projection, the shortest $x$--\,$h_i$ and $y$--\,$h_j$ paths in $\gma$ have length at most~$\red{3}$ each. 
    Concatenating the $N(h_i)$--\,$x$ and $y$--\,$N(h_j)$ subpaths of these paths yields an $N(h_i)$--\,$N(h_j)$ path $P$ in $\gma$ of length at most~$5$.\ctodo{might yield a walk, but can say let $P$ be path between the endpoints}
    Since $V(P) \cap A = \emptyset$, Observation~\ref{obs:non_a_is_local} gives $|N_H(V(P))| \leq 2|V(P)| \leq 12$.
    Since $H - N(V(P))$ is a union of at most $12$ vertex disjoint arcs and since $|V(H)| > \red{48}$, by pigeonhole principle, there must exist an arc $\alpha$ of $H - N(V(P))$ with at least $\lceil(49-12)\,/\,12\rceil \geq 4$ vertices. 
    Set $\alpha' := (h_{l(\alpha)-1}, h_{l(\alpha)}, \dots, h_{r(\alpha)+1})$ and let $P'$ be a shortest $N(h_{l(\alpha)-1})$--\,$N(h_{r(\alpha)+1})$ subpath of $P$. 
    Observe that $H' := P' \circ \alpha'^{-1}$ forms a cycle, where $(\alpha')^{-1}$ denotes $\alpha'$ traversed in reverse order.
    Applying Lemma~\ref{lem:cycle_with_hole} to any four contiguous vertices of $\alpha'$ in $H'$ implies the existence of a hole $\hat{H}$ of length $|V(\alpha')| + |V(P')| \leq |V(\alpha')| + 6$ in $G[V(H')]$.

    Let $\overline{\alpha}'$ be the arc of $H$ complementary to $\alpha'$. 
    Since $h_i, h_j \in N(V(P))$ and no internal vertex of $\alpha'$ lies in $N(V(P))$, both $h_i$ and $h_j$ lie in $V(\overline{\alpha}')$. 
    The assumption $j \notin [i-\red{10}, i+\red{10}]$ gives $|V(\overline{\alpha}')| \geq \red{12}$, and since $|V(\alpha')| + |V(\overline{\alpha}')| = \ell + 2$, we get $|V(\alpha')| \leq \ell - \red{10}$. 
    Therefore $\hat{H}$ is a hole of length at most $\ell - \red{10} + 6 < \ell$, contradicting the minimality of $H$, and completing the proof of the lemma. 
\end{proof}
%

Now we are ready to prove the main theorem of this section.

\begin{theorem}\label{thm:need_minimal_separator}
    Let $S \subseteq V(G)$ be such that $G - S$ is chordal bipartite and $S \cap Z_0 = \emptyset$. 
    Then there exist some $Y\in\caly$ such that $Y \subseteq S$. 
\end{theorem}
\begin{proof}
    Suppose for contradiction that such a $Y$ does not exist. 
    That is, for every $\mu \in \calm$, no $Y\in\caly_{\mu}$ is completely contained in $S$. 
    For each $\mu \in \calm$, let $P_\mu$ be a shortest, consequently induced, $h_{l(\mu)}$--\,$h_{r(\mu)}$ path in $\gma - S$.
    Enumerate $\calm = \{\mu_1, \ldots, \mu_t\}$ in cyclic order along $H$, 
    and for each $s \in [t]$ let $\alpha_s$ be the arc of $H$ from $h_{r(\mu_s)+1}$ to $h_{l(\mu_{s+1})-1}$ which is disjoint from $\mu_s$ and $\mu_{s+1}$. 
    Since $V(\alpha_s) \cap \bigcup_{\mu\in\calm}V(\mu) = \emptyset$, we have $V(\alpha_s) \subseteq V(G) \setminus S$ for every $s\in [t]$, and hence the following is a closed walk in $G - S$; see Figure~\ref{fig:need_minsep}. 
    \[
        C \ := \ P_{\mu_1} \circ \alpha_1 \circ P_{\mu_2} \circ \alpha_2 \circ \cdots
        \circ P_{\mu_t} \circ \alpha_t
    \]

    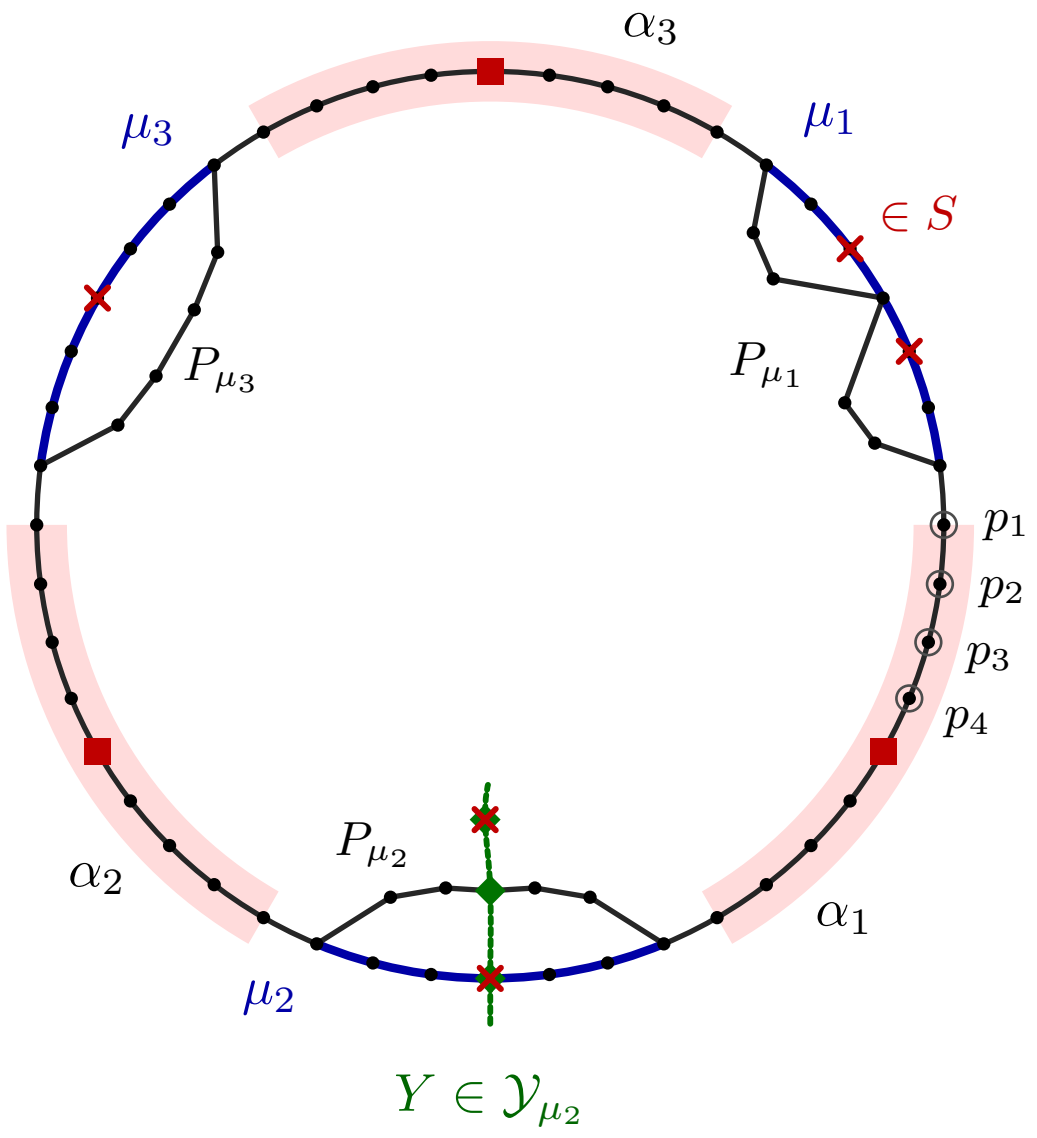
\begin{figure}[ht]
        \centering
\begin{tikzpicture}[line cap=round]
  \def\R{3}
  \def\scross#1{\draw[red!75!black, line width=1.1pt]
      ($(#1)+(135:0.1)$) -- ($(#1)+(315:0.1)$)
      ($(#1)+(45:0.1)$)  -- ($(#1)+(225:0.1)$);}

  \foreach \sa/\ea in {60/120, 300/360, 180/240}{
    \fill[zband] (\sa:2.8) arc[start angle=\sa, end angle=\ea, radius=2.8]
      -- (\ea:3.2) arc[start angle=\ea, end angle=\sa, radius=3.2] -- cycle;
  }

  \draw[gray!70, line width=0.6pt] (0,0) circle (\R);
  \draw[holearc] (7.5:\R)   arc[start angle=7.5,   end angle=52.5,  radius=\R];
  \draw[holearc] (247.5:\R) arc[start angle=247.5, end angle=292.5, radius=\R];
  \draw[holearc] (127.5:\R) arc[start angle=127.5, end angle=172.5, radius=\R];

  \draw[hprime] (292.5:\R) arc[start angle=292.5, end angle=367.5, radius=\R];
  \draw[hprime] (172.5:\R) arc[start angle=172.5, end angle=247.5, radius=\R];
  \draw[hprime] (52.5:\R)  arc[start angle=52.5,  end angle=127.5, radius=\R];
  \draw[hprime] (52.5:\R) -- (48:2.6) -- (41:2.48) -- (30:\R)
                -- (19:2.48) -- (12:2.6) -- (7.5:\R);
  \draw[hprime] (292.5:\R) -- (285:2.55) -- (277:2.42) -- (270:2.42)
                -- (263:2.42) -- (255:2.55) -- (247.5:\R);
  \draw[hprime] (172.5:\R) -- (165:2.55) -- (156:2.42) -- (144:2.42)
                -- (135:2.55) -- (127.5:\R);
  \foreach \p in {(48:2.6),(41:2.48),(19:2.48),(12:2.6),
                  (285:2.55),(277:2.42),(263:2.42),(255:2.55),
                  (165:2.55),(156:2.42),(144:2.42),(135:2.55)}
    \node[holevx] at \p {};

  \foreach \i in {1,2,...,48} \node[holevx] at ({90-(\i-1)*7.5}:\R) {};
  \node[mvx] at (90:\R)  {};
  \node[mvx] at (330:\R) {};
  \node[mvx] at (210:\R) {};
  \draw[fence] plot[smooth, tension=0.8] coordinates
    {(270:3.3) (270:3) (270:2.42) (269:1.95) (269.5:1.72)};
  \node[sepvx] at (270:3) {};
  \node[sepvx] at (270:2.42) {};
  \node[sepvx] at (269:1.95) {};
  \scross{37.5:3}
  \scross{22.5:3}
  \scross{270:3}
  \scross{269:1.95}
  \scross{150:3}
  \foreach \a in {0,352.5,345,337.5}
    \draw[black!70, line width=0.5pt] (\a:\R) circle [radius=0.085];

  \node[figlbl, blue!65!black] at (50:3.5)  {$\mu_1$};
  \node[figlbl, blue!65!black] at (245:3.45) {$\mu_2$};
  \node[figlbl, blue!65!black] at (131:3.45) {$\mu_3$};
  \node[figlblsm, red!75!black] at (36:3.5) {$\in S$};
  \node[figlblsm] at (30:2.12)  {$P_{\mu_1}$};
  \node[figlblsm] at (250:2.25) {$P_{\mu_2}$};
  \node[figlblsm] at (150:2.05) {$P_{\mu_3}$};
  \node[figlbl, green!40!black, anchor=north] at (270:3.5) {$Y\in\caly_{\mu_2}$};
  \node[figlbl] at (312:3.5) {$\alpha_1$};
  \node[figlbl] at (222:3.5) {$\alpha_2$};
  \node[figlbl] at (72:3.45) {$\alpha_3$};
  \node[figlblsm] at (0:3.42)     {$p_1$};
  \node[figlblsm] at (352.5:3.42) {$p_2$};
  \node[figlblsm] at (345:3.42)   {$p_3$};
  \node[figlblsm] at (337.5:3.42) {$p_4$};
\end{tikzpicture}
        \caption{
        The closed walk $C$ of Theorem~\ref{thm:need_minimal_separator}, in bold; distances along $H$ are not to scale, and red crosses mark vertices of $S$. One separator $Y \in \caly_{\mu_2}$ is shown, and $S$ hits $Y$ but does not contain it, so $P_{\mu_2}$ escapes through the surviving vertex. Lemma~\ref{lem:cycle_with_hole} applied at the circled vertices $p_1, \dots, p_4$ yields a hole in $G-S$.
        }
        \label{fig:need_minsep}
    \end{figure}
    
    \noindent Write $p_i := h_{r(\mu_1)+\red{15}+i}$ for $i \in [4]$, so that $p_1, p_2, p_3, p_4$ are four consecutive vertices of $\alpha_1$. 
    We wish to apply Lemma~\ref{lem:cycle_with_hole} to these four vertices. To this end we need the following claim.

    \begin{claim}\label{claim:need_minimal_separator_1}
        If $\mu\in \calm$, then $p_i\notin\pi(v)$ for any $i\in [4]$ and $v\in V(P_{\mu})$. 
    \end{claim}
    \begin{claimproof}
        First note that $V(P_{\mu})\subseteq \calh_{\mu}$. 
        Indeed, let $v\in V(P_{\mu})$ and observe that $Y := (V(\gma)\setminus V(P_{\mu}))\cup\{v\}$ is an $h_{l(\mu)}$--\,$h_{r(\mu)}$ separator in $\gma$ and any minimal separator contained within $Y$ must contain the vertex $v$.
        Now, for every vertex $v\in V(P_{\mu})$, since $v\in \calh_\mu$, we have $\pi(v)\cap V(\mu)\neq\emptyset$.
        Consequently $p_i\in\pi(v)$, for any $i\in[4]$, contradicts Lemma~\ref{lem:vertex_projection_is_local} applied to $v$.
    \end{claimproof}
    
    We now verify that the vertices $p_1, p_2, p_3 ,p_4$ satisfy the premises of Lemma~\ref{lem:cycle_with_hole}.
    For every $i\in[4]$, each $p_i$ appears exactly once in $C$: the arcs $\alpha_1, \ldots, \alpha_t$ are vertex-disjoint, and no $p_i$ belongs to any $V(P_\mu)$, since otherwise it contradicts Claim~\ref{claim:need_minimal_separator_1}.
    The vertices $p_2$ and $p_3$ each have degree~$2$ in $G[V(C)]$: 
    their only neighbors within $\bigcup_{s\in[t]} V(\alpha_s) \subseteq V(H)$ are $p_1, p_3$ and $p_2, p_4$ respectively 
    since any other edge contradicts the fact that $H$ has no chords as it is a hole,
    and adjacency to any $v \in V(P_\mu)$ would contradict Claim~\ref{claim:need_minimal_separator_1}.
    Finally, $p_1 p_4 \notin E(G)$ since $H$ is an induced hole. 
    Lemma~\ref{lem:cycle_with_hole} therefore yields a hole in $G[V(C)]$ and consequently in $G - S$, contradicting the definition of $S$.
\end{proof}



Now, to prepare for the next section, we make a few more definitions.
We partition the connected components of $\gma - \calh$ into two sets. 
A connected component $B$ is a \emph{bridge} if there exist two distinct \msegs $\mu_1, \mu_2 \in \calm$ such that $\pi(B) \cap V(\mu_1) \neq \emptyset$ and $\pi(B) \cap V(\mu_2) \neq \emptyset$; in this case, we say that $\mu_1$ and $\mu_2$ \emph{witness} that $B$ is a bridge. 
The set of all bridges is denoted $\calb^\star$. 
Each remaining component is called a \emph{branch}, and the set of all branches is denoted $\calb$. 
The following lemma is the counterpart of Lemma~\ref{lem:vertex_projection_is_local} stated for bridges and branches.

\begin{lemma}\label{lem:branch_projection_is_local}
    Let $\mu \in \calm$ and let $B \in \calb \cup \calb^\star$. 
    Then there exists an index $i\in[l(\mu),r(\mu)]$ such that $\pi(B) \cap V(\mu) \subseteq H(i,\red{5})$.
\end{lemma}
\begin{proof}
    Assume $\pi(B)\cap V(\mu)$ is non-empty, since otherwise the lemma is trivially true. 
    Let $l,r\in [l(\mu),r(\mu)]$ be the smallest and largest index respectively, satisfying $h_l,h_r\in \pi(B)\cap V(\mu)$. 
    Suppose for contradiction that $r-l > \red{10}$. 
    Fix $b_l \in B$ with $h_l \in \pi(b_l)$ and $b_r \in B$ with $h_r \in \pi(b_r)$, and let $P_l$, $P_r$ be shortest $h_l$--\,$b_l$ and $h_r$--\,$b_r$ paths in $\gma$ respectively.
    Since $B$ is a connected subgraph of $\gma$, there exists a $b_l$--\,$b_r$ path in $\gma[V(B)]$. 
    Let $P$ be a shortest such path. 
    Also, write $\alpha_l = (h_{l(\mu)},h_{l(\mu)+1},\dots,h_l)$ and $\alpha_r = (h_r,h_{r+1},\dots,h_{r(\mu)})$. 
    Observe that the following is an $h_{l(\mu)}$--\,$h_{r(\mu)}$ walk in $\gma$.
    $$
    P'\quad :=\quad \alpha_l\circ P_l\circ P\circ P_r^{-1}\circ \alpha_r 
    $$
    
    We claim that every $h_{l(\mu)}$--\,$h_{r(\mu)}$ path in $\gma[V(P')]$ contains a vertex of $B$. 
    Note that $\pi(v)\cap [h_{l(\mu)},h_l]$ is non-empty, for each $v\in V(\alpha_l)\cup V(P_l)$. 
    Similarly $\pi(v)\cap [h_r,h_{r(\mu)}]$ is non-empty, for each $v\in V(P_r)\cup V(\alpha_r)$.
    Therefore, if $v\in V(\alpha_l)\cup V(P_l)$ and $v'\in V(P_r)\cup V(\alpha_r)$ were adjacent, it contradicts Lemma~\ref{lem:vertex_projection_is_local} applied to $v,v'$.
    Thus, the sets $V(\alpha_l)\cup V(P_l)$ and $V(P_r)\cup V(\alpha_r)$ are disjoint and anticomplete in $\gma[V(P')]$. 
    It follows that any $h_{l(\mu)}$--\,$h_{r(\mu)}$ path in $\gma[V(P')]$ must include a vertex of $V(P')\setminus(V(\alpha_l)\cup V(P_l)\cup V(P_r)\cup V(\alpha_r))\subseteq B$. 
    Let $\hat{P}$ be a shortest such path and let $b \in V(\hat{P}) \cap B$.
    Set $Y' := (V(\gma) \setminus V(\hat{P})) \cup \{b\}$ and note that it is an $h_{l(\mu)}$--\,$h_{r(\mu)}$ separator in $\gma$.
    Let $Y \subseteq Y'$ be a minimal such separator and observe that $b\in Y$ since $Y'\cap V(\hat{P}) = \{b\}$.
    But this implies $b \in \calh_\mu$, which contradicts $b \in B \subseteq V(G) \setminus \calh$.
\end{proof}

For any $U$ for which $\pi(U)$ is defined and each $\mu\in\calm$: if $\pi(U)\cap V(\mu) = \emptyset$ set $\pi^+\mu(U) := \emptyset$; otherwise let $\alpha$ be the smallest arc of $H$ containing $\pi(U)\cap V(\mu)$ and set $\pi^+\mu(U) := H(\alpha,\red{20})$. 
We call $\pi_\mu^+(U)$ the \emph{extended projection} of $U$ on $\mu$.
In particular, note $h_{l(\alpha)}, h_{r(\alpha)} \in \pi(U) \cap V(\mu)$ and for each $h_s \in \pi(U) \cap V(\mu)$ we have $s \in [l(\mu), r(\mu)]$. 
For simplicity, let $\pi^+(U)$ denote the set $\bigcup_{\mu \in \calm} \ \pi_\mu^+(U)$. 
We remark that for a branch $B \in \calb$, there exists $\mu \in \calm$ such that $\pi^+(B) = \pi_\mu^+(B)$.
The following observations are an immediate consequence of Lemma~\ref{lem:vertex_projection_is_local} and Lemma~\ref{lem:branch_projection_is_local}.

\begin{observation}\label{obs:ext_of_vertex}
    Let $v \in V(\gma) \cup M_o$. Then $|\pi^+(v)| \leq \red{51}$.
\end{observation}

\begin{observation}\label{obs:ext_of_branches}
    Let $\mu \in \calm$ and let $B \in \calb \cup \calb^\star$. Then $|\pi^+_\mu(B)| \leq \red{51}$.
\end{observation}

We conclude this section with the following observation which we need, in order to argue that the marking scheme runs in $n^{O(1)}$ time.
\begin{observation}\label{obs:runtime}
    The sets $\calm,\,\pi(\cdot),\,\pi^+(\cdot),\,\calh_{\mu},\,\caly_{\mu},\,\calh,\,\caly,\,\calb,\,\calb^\star$ can all be computed in $n^{O(1)}$ time using naive algorithms. 
\end{observation}
\noindent The only non-trivial part of the above observation is that we need to invoke Proposition~\ref{prop:cb_find_min_sep} which guarantees that for every $\mu\in\calm$ the set $\caly_{\mu}$ has size $O(n^{2})$ and is computable in $n^{O(1)}$ time.

\section{The Marking Scheme}\label{sec:marking_scheme}

Let $Z$ denote the set of \emph{marked} vertices and initialize it by setting $Z = Z_0$. 
Our goal in this section is to ``grow'' $Z$ in $n^{O(1)}$ time so that the arcs that make up $H-Z$ have some clean structural properties.
We do this iteratively in four steps. 
At each step, either $|Z|$ grows by at most $\kappa^{O(1)}$, or we identify a small set of vertices that forms the core of a flower.

To define a flower, let $F \subseteq V(G)$. An \emph{$(F, t)$-flower} is a family $\{H_1, H_2, \dots, H_t\}$ such that each $H_i$ is a hole and $V(H_i) \cap V(H_j) \subseteq F$ for all distinct $i, j \in [t]$. 
The set $F$ is called the \emph{core} of the flower.
We make the following observation regarding flowers.
\begin{observation}\label{obs:flowers_are_essential}
    Let $F\subseteq V(G)$ be such that there exists an $(F, k+1)$-flower in $G$. Then every set $Z\subseteq V(G)$ such that $|Z|\leq k$ and $G-Z$ is chordal bipartite, must satisfy $Z\cap F\neq \emptyset$.
\end{observation}
We remark that $\kappa$ petals suffice for our purposes, as we apply the marking scheme only when $\kappa=|M|>k$.
\noindent Our marking scheme begins with the following step. 

\medskip
\noindent\hypertarget{step_1}{\textbf{Step 1:}} Mark every vertex in $M_o$. That is, for each $m \in M_o$ we add the extended projection $\pi^+(m)$ to $Z$. 
Combining $|M_o|\leq \kappa$ and Observation~\ref{obs:ext_of_vertex}, we conclude that this step increases the size of $Z$ by at most $\red{51}\kappa$.
Also from Observation~\ref{obs:runtime}, this can directly be implemented in $n^{O(1)}$ time.


\subsection{Marking projection of bridges}

We define an auxiliary bipartite graph $G_\pi$ as follows. 
The vertex set $V(G_\pi)$ is defined to be the bipartition $\{v_B \mid B \in \calb^\star\} \cup \{v_\mu \mid \mu \in \calm\}$, 
and a pair $v_\mu v_B$ belongs to $E(G_\pi)$ if and only if $\pi(B) \cap V(\mu) \neq \emptyset$.

\begin{lemma}\label{claim:bridges_distinct_segments}
    $G_\pi$ is acyclic.
\end{lemma}
\begin{proof}
    Suppose for contradiction that $G_\pi$ contains a cycle.
    Since $G_\pi$ is bipartite, its shortest induced cycle $C_\pi$ has length $2t \geq 4$.
    Let $C_\pi := (v_{B_1}, v_{\mu_1}, \ldots, v_{B_t}, v_{\mu_t}, v_{B_{t+1}})$, where for each $s\in[t]$, $v_{B_s}$ corresponds to a bridge $B_s \in \calb^\star$ and $v_{\mu_s}$ to an \mseg $\mu_s \in \calm$.

    For each $s \in [t]$, the edges $v_{B_s}v_{\mu_s}$ and $v_{\mu_s}v_{B_{s+1}}$ of $G_\pi$ yield vertices $h_{i_s} \in \pi(B_s) \cap V(\mu_s)$ and $h_{j_s} \in \pi(B_{s+1}) \cap V(\mu_s)$.
    Fix shortest paths $P_{i_s}$ and $P_{j_s}$ in $\gma$ of length at most~$3$ from $h_{i_s}$ to some vertex in $B_s$ and from $h_{j_s}$ to some vertex in $B_{s+1}$ respectively.
    Let $Q'_s$ be a shortest $B_s$--$B_{s+1}$ path within $P_{i_s}^{-1}\circ (h_{i_s}, \ldots, h_{j_s})\circ P_{j_s}$.
    Define $b_s, b'_{s+1}$ to be then endpoints of $Q'_s$ in $B_s$ and $B_{s+1}$ respectively and let $Q_s$ be the subpath of $Q'_s$ obtained by deleting these endpoints.
    Let $R_s$ be a shortest $b'_s$--\,$b_s$ path in $B_s$, and define the closed walk (see Figure~\ref{fig:gpi})
    $$
    C\ :=\ R_1\circ Q_1\circ R_2\circ Q_2\circ \cdots\circ R_t\circ Q_t.
    $$

    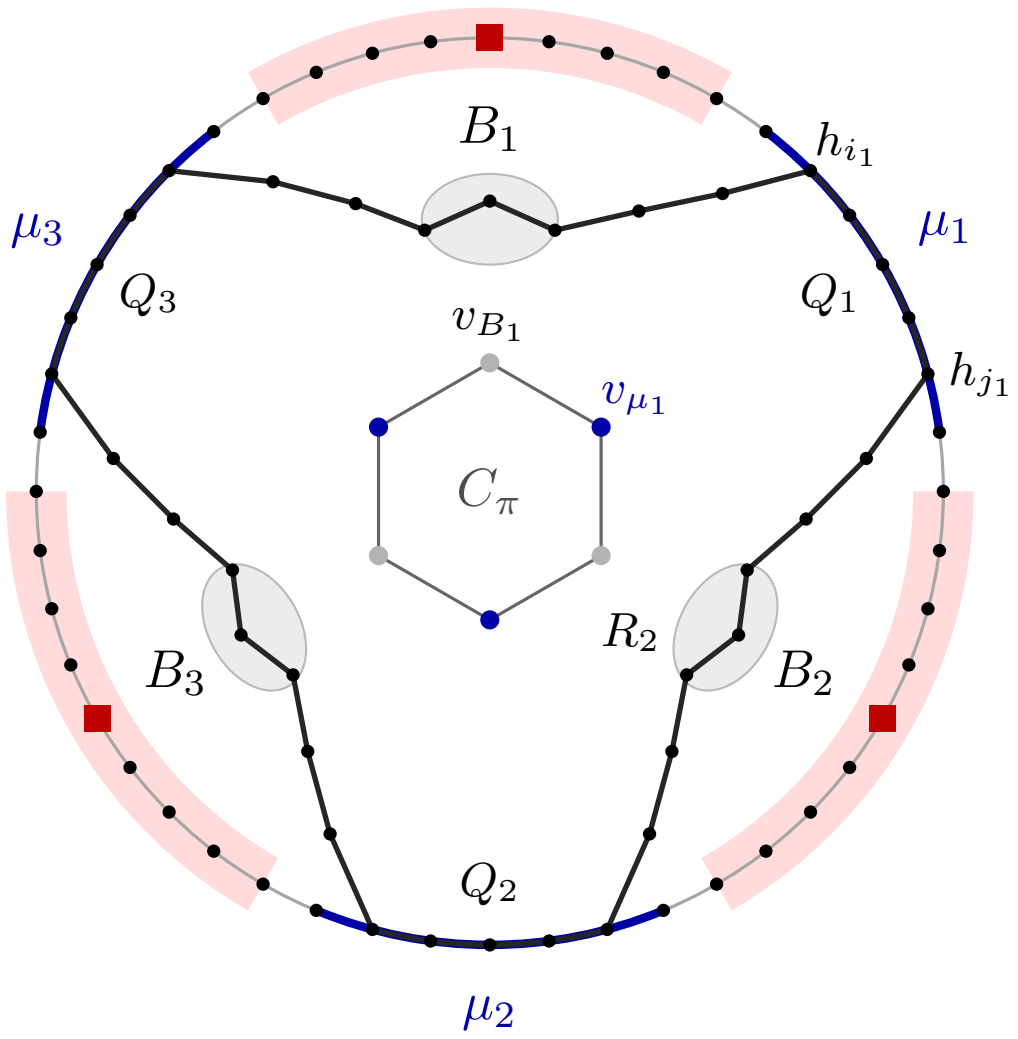
\begin{figure}[t]
        \centering
\begin{tikzpicture}[line cap=round]
  \def\R{3}

  \foreach \sa/\ea in {60/120, 300/360, 180/240}{
    \fill[zband] (\sa:2.8) arc[start angle=\sa, end angle=\ea, radius=2.8]
      -- (\ea:3.2) arc[start angle=\ea, end angle=\sa, radius=3.2] -- cycle;
  }
  \draw[gray!70, line width=0.6pt] (0,0) circle (\R);
  \draw[holearc] (7.5:\R)   arc[start angle=7.5,   end angle=52.5,  radius=\R];
  \draw[holearc] (247.5:\R) arc[start angle=247.5, end angle=292.5, radius=\R];
  \draw[holearc] (127.5:\R) arc[start angle=127.5, end angle=172.5, radius=\R];

  \foreach \a/\rot in {90/0, 330/60, 210/120}{
    \fill[gray!15] (\a:1.8) ellipse [x radius=0.45, y radius=0.3, rotate=\rot];
    \draw[gray!55, line width=0.4pt]
      (\a:1.8) ellipse [x radius=0.45, y radius=0.3, rotate=\rot];
  }

  \draw[black!60, line width=0.6pt] (90:0.85) -- (30:0.85) -- (330:0.85)
    -- (270:0.85) -- (210:0.85) -- (150:0.85) -- cycle;
  \foreach \a in {90,210,330}
    \node[circle, fill=gray!60, inner sep=0pt, minimum size=3.6pt] at (\a:0.85) {};
  \foreach \a in {30,150,270}
    \node[circle, fill=blue!65!black, inner sep=0pt, minimum size=3.6pt] at (\a:0.85) {};

  \draw[hprime] (45:\R)  arc[start angle=45,  end angle=15,  radius=\R];
  \draw[hprime] (285:\R) arc[start angle=285, end angle=255, radius=\R];
  \draw[hprime] (165:\R) arc[start angle=165, end angle=135, radius=\R];
  \draw[hprime] (104:1.78) -- (90:1.92) -- (76:1.78)
    -- (62:2.1) -- (52:2.5) -- (45:\R);
  \draw[hprime] (15:\R) -- (5:2.5) -- (355:2.1) -- (343:1.78)
    -- (330:1.9) -- (317:1.78) -- (305:2.1) -- (295:2.5) -- (285:\R);
  \draw[hprime] (255:\R) -- (245:2.5) -- (235:2.1) -- (223:1.78)
    -- (210:1.9) -- (197:1.78) -- (185:2.1) -- (175:2.5) -- (165:\R);
  \draw[hprime] (135:\R) -- (125:2.5) -- (115:2.1) -- (104:1.78);
  \foreach \p in {(104:1.78),(90:1.92),(76:1.78),(62:2.1),(52:2.5),
                  (5:2.5),(355:2.1),(343:1.78),(330:1.9),(317:1.78),
                  (305:2.1),(295:2.5),(245:2.5),(235:2.1),(223:1.78),
                  (210:1.9),(197:1.78),(185:2.1),(175:2.5),(125:2.5),(115:2.1)}
    \node[holevx] at \p {};

  \foreach \i in {1,2,...,48} \node[holevx] at ({90-(\i-1)*7.5}:\R) {};
  \node[mvx] at (90:\R)  {};
  \node[mvx] at (330:\R) {};
  \node[mvx] at (210:\R) {};

  \node[figlbl, blue!65!black] at (30:3.48)  {$\mu_1$};
  \node[figlbl, blue!65!black] at (270:3.45) {$\mu_2$};
  \node[figlbl, blue!65!black] at (150:3.45) {$\mu_3$};
  \node[figlbl] at (90:2.4)  {$B_1$};
  \node[figlbl] at (330:2.4) {$B_2$};
  \node[figlbl] at (210:2.4) {$B_3$};
  \node[figlblsm] at (30:2.6)  {$Q_1$};
  \node[figlblsm] at (270:2.6) {$Q_2$};
  \node[figlblsm] at (150:2.6) {$Q_3$};
  \node[figlblsm] at (315:1.32) {$R_2$};
  \node[figlblsm, anchor=south west] at (45:2.85) {$h_{i_1}$};
  \node[figlblsm, anchor=west]       at (15:3)   {$h_{j_1}$};
  \node[figlblsm, anchor=south] at (90:0.86) {$v_{B_1}$};
  \node[figlblsm, blue!65!black, anchor=south west] at (32:0.71) {$v_{\mu_1}$};
  \node[figlbl, black!70] at (0,0) {$C_\pi$};
\end{tikzpicture}
        \caption{
        The construction of Lemma~\ref{claim:bridges_distinct_segments} for $t=3$: a cycle $C_\pi$ in $G_\pi$ (center) alternates bridge-vertices (gray) and $Z_0$-arc-vertices (blue). The closed walk $C$ intersects the components of $G$ corresponding to vertices of $C_\pi$. An induced cycle of length at least $3t \geq 6$ is extracted from $C$.
        }
        \label{fig:gpi}
    \end{figure}

    We claim that $C$ is a cycle. To this end, we show that the following pairs of vertex sets are disjoint and anticomplete in $\gma[V(C)]$. \\[-16pt]
    \begin{itemize}
        \item $V(R_s)$ and $V(R_{s'})$: this follows from the fact that $V(R_s)\subseteq B_s$ and $V(R_{s'})\subseteq B_{s'}$, while $B_s,B_{s'}$ are distinct components of $\gma-\calh$. \\[-16pt]
        \item $V(Q_s)$ and $V(Q_{s'})$: by definition, $N^{2,\gma}_{\mu_s}[v]\subseteq \pi(v)$ and $N^{2,\gma}_{\mu_{s'}}[v']\subseteq \pi(v')$ are non-empty for every $v\in V(Q_s)$ and $v'\in V(Q_{s'})$. So any shared vertex or adjacent pair would contradict Lemma~\ref{lem:vertex_projection_is_local}, as vertices of distinct \msegs are more than $\red{10}$ apart on $H$. \\[-16pt]
        \item $V(Q_s)$ and $V(R_{s'})$, where $s'\notin\{s,s+1\}$: otherwise, as $N^{2,\gma}_{\mu_s}[v]$ is non-empty for every $v\in V(Q_s)$, we would have $\pi(V(R_{s'}))\cap V(\mu_s)\neq \emptyset$. But as $V(R_{s'})\subseteq B_{s'}$, this yields $v_{B_{s'}}v_{\mu_s}\in E(G_\pi)$ which contradicts that $C_\pi$ is an induced cycle. \\[-16pt]
    \end{itemize}
    This, combined with the fact that $V(Q_s)\cap (R_s\cup R_{s+1}) \subseteq V(Q_s)\cap (B_s\cup B_{s+1}) = \emptyset$ implies that $C$ is a cycle.

    Let $C'$ be a cycle in $\gma[V(C)]$ such that $V(C')$ has non-empty intersection with both $V(R_s)$ and $V(Q_s)$ for every $s\in[t]$, and such that the vertices of $C'$, written as an ordered sequence, form a subsequence of the vertices of $C$; among all such cycles, take $C'$ to have the minimum number of vertices.
    Note that $C'$ is well defined since $C$ itself is such a cycle. 
    Observe that since each $Q_s$ and $R_s$ are induced paths, the only chords that $C'$ can have must be between different paths which are concatenated in the definition of $C$.
    By the three properties observed above, the only such edges in $C$ must have one endpoint in $V(Q_s)$ and the other in $V(R_s)$ or $V(R_{s+1})$.
    If such a chord with endpoints in $V(Q_s)$ and $V(R_s)$ exists, then deleting the vertices in $V(C')\cap (V(Q_s)\cup V(R_s))$ that lie in the arc between the endpoints of this edge, contradicts minimality of $C'$.
    Therefore $C'$ is an induced cycle.
    Furthermore, $|V(C')\cap B_s|\geq 2$ for every $s\in[t]$: if $V(C')\cap B_s = \{b\}$ then $b$ must be adjacent to both $V(Q_{s-1})$ and $V(Q_s)$, but then $\pi(b)\cap V(\mu_{s-1})$ and $\pi(b)\cap V(\mu_s)$ must be non-empty, which contradicts Lemma~\ref{lem:vertex_projection_is_local} as vertices of distinct \msegs are more than $\red{10}$ apart on $H$. 
    Since the sets $V(C')\cap B_s$ and $V(C')\cap V(Q_s)$ are pairwise disjoint and non-empty for all $s\in[t]$ and since $|V(C')\cap B_s|\geq 2$, we have $|V(C')|\geq 3t\geq 6$, so $C'$ is a hole in $\gma[V(C)]$.
    This contradicts the fact that $\gma$ is chordal bipartite, completing the proof.
\end{proof}

\medskip
\noindent\hypertarget{step_2}{\textbf{Step 2:}} We mark every bridge. That is, for each bridge $B \in \calb^\star$ and every \mseg $\mu$ with $\pi(B)\cap V(\mu) \neq \emptyset$, we add the extended projection $\pi_\mu^+(B)$ to $Z$.
Since every vertex $v_B$ in $G_\pi$ has degree at least two as $B$ is a bridge and since $G_\pi$ is acyclic, it follows that $|V(G_\pi)| \leq 2\cdot |\calm| - 1 \leq 2\kappa - 1$. 
Thus, $|E(G_\pi)| \leq 2\kappa - 2$, and consequently by Observation~\ref{obs:ext_of_branches}, this step increases the size of $Z$ by at most $\red{51}\cdot 2(\kappa-1)$.
Finally, by Observation~\ref{obs:runtime} this takes $n^{O(1)}$ time.


\subsection{Marking branches adjacent to $M_o$}

Let $m \in M_o$ and let $\calb_m \subseteq \calb$ denote the set of branches $B$ satisfying $N(m) \cap B \neq \emptyset$. 

\medskip
\begin{lemma}\label{lem:m_o_sees_few_projections}
    Let $m \in M_o$. If $\left|\bigcup_{B \in \calb_m} \, \pi^+(B)\right| > \red{459}\kappa$, then there exists an $(\{m\}, \kappa)$-flower in $G$.
\end{lemma}

\begin{proof}
    Define two branches $B, B' \in \calb_m$ to be \emph{independent} if $\pi^+(B) \cap \pi^+(B') = \emptyset$. 
    Enumerate $\calm = \{\mu_1, \ldots, \mu_t\}$ in cyclic order along $H$ i.e., if $\mu,\mu'\in \calm$ with $l(\mu) \leq r(\mu) < l(\mu') \leq r(\mu')$, then $\mu < \mu'$ in the order. 
    We iteratively construct an ordered set $\calb'_m$ of pairwise independent branches contained in $\calb_m$ as follows: 
    While $\calb_m$ is non-empty, let $\mu_i$ be the first \mseg such that there exists some $B\in\calb_m$ with $\pi^+(B)\cap \mu \neq \emptyset$. 
    Let $j_o := \min\{j\in [l(\mu_i),r(\mu_i)]~|~h_j\in V(\mu_i)\cap \pi^+(B), B\in\calb_m\}$ and let $B\in \calb_m$ be a branch such that $h_{j_o}\in \mu_i\cap \pi^+(B)$. 
    Add $B$ to $\calb'_m$ and remove branches in $\{B'\in\calb_m~|~\pi^+(B')\cap \pi^+(B) \neq \emptyset\}$ from $\calb_m$. 
     
    By Observation~\ref{obs:ext_of_branches}, $|\pi^+(B)|$ is at most $\red{51}$ for each $B\in\calb$, 
    and consequently adding one branch to $\calb'_m$ reduces $\pi^+(\calb_m)$ by at most $\red{153}$. 
    Thus, if $\left|\bigcup_{B \in \calb_m} \, \pi^+(B)\right| > \red{459}\kappa$, then $|\calb'_m| \geq 3\kappa$.
    Discard at most one branch per \mseg such that for each \mseg $\mu$, the set $\{B\in\calb'_m~|~\pi^+(B)\cap \mu \neq\emptyset\}$ has even cardinality. 
    Observe that $\calb'_{m}$ still has cardinality at least $2\kappa$, since we discard at most $|\calm| \leq \kappa$ branches. 
    Pair up the first $2\kappa$ branches in $\calb'_{m}$, according to their order in $\calb'_m$.
    For every $j\in[\kappa]$, let the $j^{\text{th}}$ pairs be $(L_j, R_j)$ and let the common segment that $\pi^+(L_j)$ and $\pi^+(R_j)$ intersect be $\mu_j$.
    We remark that $\mu_j$ need not be distinct from $\mu_{j'}$ for distinct $j,j'\in [\kappa]$.
    Also, for every $j \in [\kappa]$, indices of vertices in $\pi(L_j)$ are smaller than that of ones in $\pi(R_j)$; and for every $j \in [\kappa-1]$, indices of vertices in $\pi(R_j)$ are smaller than that of the ones in $\pi(L_{j+1})$.

    For each $j\in [\kappa]$, we construct a hole that contains the vertex $m$.
    Pick $b_{j,L}' \in L_j \cap N(m)$, $b_{j,R}' \in R_j \cap N(m)$, and fix $h_{l_j} \in \pi(L_j) \cap V(\mu_j)$, $h_{r_j} \in \pi(R_j) \cap V(\mu_j)$.
    Since $\pi^+(L_j) \cap \pi^+(R_j) = \emptyset$, we have $|[h_{l_j}, h_{r_j}]| \geq \red{42}$.
    Let $P_{2,l_j}$ be a $L_j$--\,$h_{l_j}$ shortest path of length at most~$\red{3}$ with endpoint $b_{j,L}\in L_j$, and let $P_{1,l_j}$ be a $b_{j,L}'$--\,$b_{j,L}$ path in $\gma[L_j]$.
    Similarly, let $P_{2,r_j}$ be a $R_j$--\,$h_{r_j}$ shortest path of length at most~$\red{3}$ with endpoint $b_{j,R}\in R_j$, and let $P_{1,r_j}$ be a $b_{j,R}'$--\,$b_{j,R}$ path in $\gma[R_j]$.
    We define $C_j$ to be the following cycle, depicted in Figure~\ref{fig:flower}:
    $$
    C_j\quad :=\quad (m)\circ P_{1,l_j}\circ P_{2,l_j}\circ (h_{l_j},h_{l_j+1},\dots,h_{r_j})\circ P_{2,r_j}^{-1}\circ P_{1,r_j}^{-1}\circ (m).
    $$

    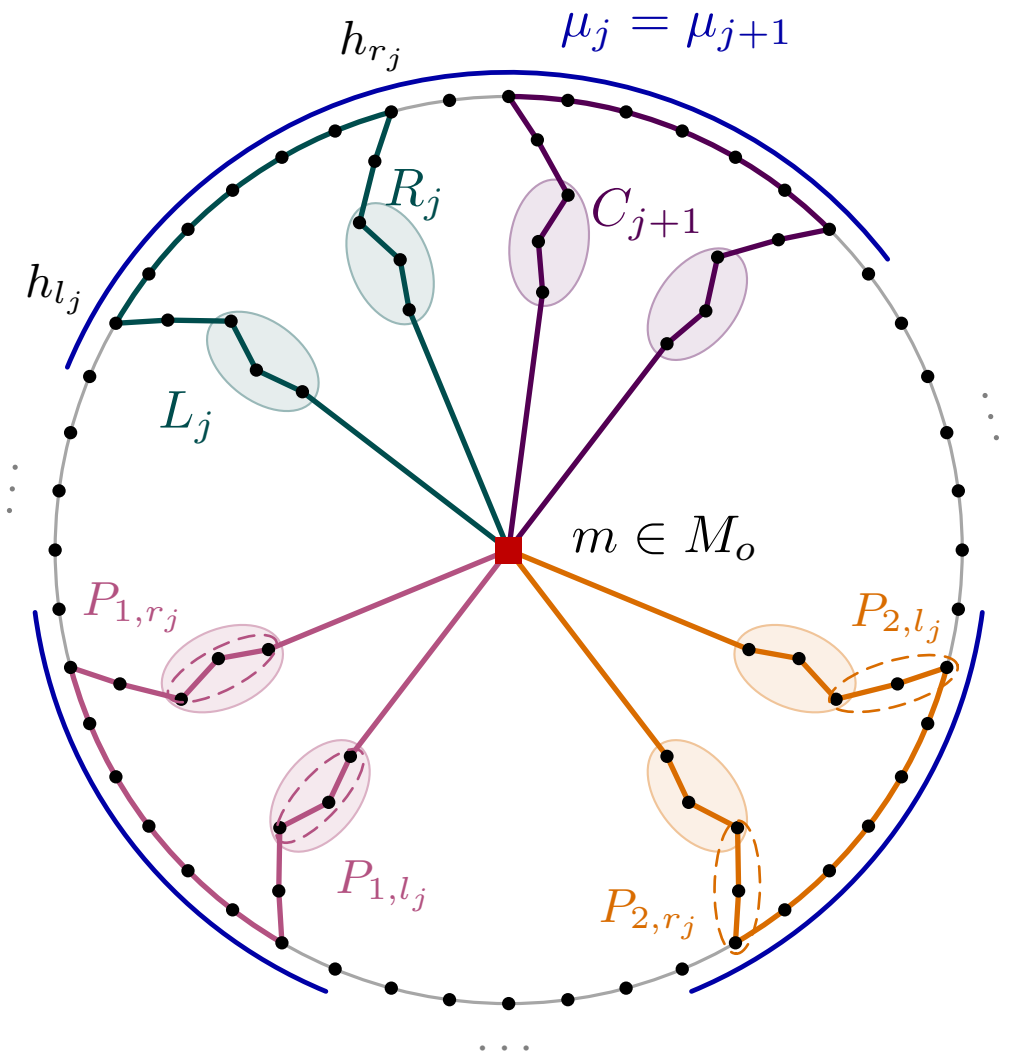
\begin{figure}[ht]
        \centering
\begin{tikzpicture}[line cap=round]
  \def\R{3}

  \def\petal#1{%
    \draw[line width=1pt, #1] (67.5:\R) arc[start angle=67.5, end angle=112.5, radius=\R];
    \fill[#1!10] (105:2.05) ellipse [x radius=0.42, y radius=0.26, rotate=105];
    \draw[#1!40, line width=0.4pt]
                 (105:2.05) ellipse [x radius=0.42, y radius=0.26, rotate=105];
    \fill[#1!10] (75:2.05)  ellipse [x radius=0.42, y radius=0.26, rotate=75];
    \draw[#1!40, line width=0.4pt]
                 (75:2.05)  ellipse [x radius=0.42, y radius=0.26, rotate=75];
    \draw[line width=1pt, #1] (0,0) -- (105:1.72) -- (107:2.05) -- (103:2.38)
                  -- (108.5:2.72) -- (112.5:\R);
    \draw[line width=1pt, #1] (0,0) -- (75:1.72) -- (73:2.05) -- (77:2.38)
                  -- (71.5:2.72) -- (67.5:\R);
    \foreach \p in {(105:1.72),(107:2.05),(103:2.38),(108.5:2.72),
                    (75:1.72),(73:2.05),(77:2.38),(71.5:2.72)}
      \node[holevx] at \p {};
  }

  \draw[gray!70, line width=0.6pt] (0,0) circle (\R);
  \draw[blue!65!black, line width=0.9pt]
    (37.5:3.16)  arc[start angle=37.5,  end angle=157.5, radius=3.16];
  \draw[blue!65!black, line width=0.9pt]
    (187.5:3.16) arc[start angle=187.5, end angle=247.5, radius=3.16];
  \draw[blue!65!black, line width=0.9pt]
    (292.5:3.16) arc[start angle=292.5, end angle=352.5, radius=3.16];

  \begin{scope}[rotate=37.5]   \petal{teal!60!black}    \end{scope}
  \begin{scope}[rotate=-22.5]  \petal{violet!65!black}  \end{scope}
  \begin{scope}[rotate=127.5]  \petal{magenta!70!black} \end{scope}
  \begin{scope}[rotate=-127.5] \petal{orange!85!black}  \end{scope}
  \foreach \i in {1,2,...,48} \node[holevx] at ({90-(\i-1)*7.5}:\R) {};
  \node[mvx] at (0,0) {};

  \node[gray, font=\footnotesize, rotate=82.5] at (172.5:3.3) {$\cdots$};
  \node[gray, font=\footnotesize]              at (270:3.3)   {$\cdots$};
  \node[gray, font=\footnotesize, rotate=-75]  at (15:3.3)    {$\cdots$};

  \node[figlbl, anchor=west] at (0.28,0.08) {$m\in M_o$};
  \node[figlblsm] at (150:3.45) {$h_{l_j}$};
  \node[figlblsm] at (105:3.45) {$h_{r_j}$};
  \node[figlbl, teal!60!black] at (157.5:2.3) {$L_j$};
  \node[figlbl, teal!60!black] at (-0.62,2.35) {$R_j$};
  \node[figlbl, blue!65!black] at (72:3.6) {$\mu_j = \mu_{j+1}$};
  \node[figlbl, violet!65!black] at (67.5:2.4) {$C_{j+1}$};

  \begin{scope}[rotate=127.5]   
    \draw[magenta!70!black, densely dashed, line width=0.5pt]
      (105:2.05) ellipse [x radius=0.40, y radius=0.14, rotate=100];
    \draw[magenta!70!black, densely dashed, line width=0.5pt]
      (75:2.05)  ellipse [x radius=0.40, y radius=0.14, rotate=80];
  \end{scope}
  \begin{scope}[rotate=-127.5]  
    \draw[orange!85!black, densely dashed, line width=0.5pt]
      (-0.849,2.557) ellipse [x radius=0.44, y radius=0.15, rotate=143.5];
    \draw[orange!85!black, densely dashed, line width=0.5pt]
      (0.849,2.557)  ellipse [x radius=0.44, y radius=0.15, rotate=36.5];
  \end{scope}
  \node[figlblsm, magenta!70!black, anchor=north west] at (-1.28,-1.92) {$P_{1,l_j}$};
  \node[figlblsm, magenta!70!black, anchor=east] at (-2.00,-0.38) {$P_{1,r_j}$};
  \node[figlblsm, orange!85!black, anchor=west]  at (348:2.17) {$P_{2,l_j}$};
  \node[figlblsm, orange!85!black, anchor=north] at (294:2.31) {$P_{2,r_j}$};
\end{tikzpicture}
        \caption{
        The cycles $C_j$ of Lemma~\ref{lem:m_o_sees_few_projections} forming a flower. As all petals share the same anatomy, the labels are spread out. The cycles may have chords, omitted to avoid clutter; by Claim~\ref{claim:pair_gives_hole} each $G[V(C_j)]$ contains a hole $H_j$ through $m$, and distinct $H_j$ share only $m$.
        }
        \label{fig:flower}
    \end{figure}
    
    \begin{claim}\label{claim:pair_gives_hole}
        $G[V(C_j)]$ contains a hole~$H_j$ with $m\in V(H_j)$ and $\pi(H_j\setminus\{m\})\subseteq [h_{l_j-\red{10}}, h_{r_j+\red{10}}]$.
    \end{claim}
    \begin{claimproof}
        First, observe that $\pi(P_{1,l_j})\subseteq \pi(L_j)$ and $\pi(P_{1,r_j})\subseteq \pi(R_j)$.
        Second, we have that $V(P_{2,l_j})\subseteq  N^{3,\gma}(h_{l_j})$ and $V(P_{2,r_j})\subseteq  N^{3,\gma}(h_{r_j})$, 
        which implies that $h_{l_j}\in \pi(v)$ for every $v\in V(P_{2,l_j})$ and $h_{r_j}\in \pi(v)$ for every $v\in V(P_{2,r_j})$. 
        Thus by Lemma~\ref{lem:vertex_projection_is_local} and~\ref{lem:branch_projection_is_local}, we conclude $\pi(P_{1,l_j}\circ P_{2,l_j}) \subseteq H(l_j,\red{10})$ and $\pi(P_{1,r_j}\circ P_{2,r_j}) \subseteq H(r_j,\red{10})$. 
        Consequently, every vertex $v$ in $V(P_{1,l_j}\circ P_{2,l_j})$ satisfies $N_H[v] \subseteq H(l_j,\red{10})$ and every vertex $v$ in $V(P_{1,r_j}\circ P_{2,r_j})$ satisfies $N_H[v] \subseteq H(r_j,\red{10})$.
        Furthermore, by Lemma~\ref{lem:vertex_projection_is_local}, $N_H(m) \subseteq H(c,\red{5})$ for some~$c\in [\ell]$. 
        Since $r_j - l_j \geq \red{41}$, 
        there exist some $s\in (l_j+\red{10},r_j-\red{10})$ such that both $h_s$ and $h_{s+1}$ are non-adjacent to every vertex in~$V(C_j) \setminus V(H)$.

        The above argument combined with the fact that $H$ has no chords, implies that $h_s$ and $h_{s+1}$ have degree~$2$ in $G[V(C_j)]$ and that $h_{s-1}h_{s+2} \notin E(G)$. 
        Thus, Lemma~\ref{lem:cycle_with_hole} implies that there exists a hole $H_j$ in $G[V(C_j)]$. 
        Also, since $V(C_j)\setminus\{m\} \subseteq V(\gma)$ where $\gma$ is chordal bipartite, we conclude that $m\in V(H_j)$. 
        Finally, we have, 
        $$
        \pi(V(H_j)\setminus \{m\}) \ \
        \subseteq \ \ \pi(P_{1,l_j}\circ P_{2,l_j})\, \cup\, \pi([h_{l_j},h_{r_j}])\, \cup\, \pi(P_{1,r_j}\circ P_{2,r_j}) \ \
        \subseteq \ \ [h_{l_j-\red{10}}, h_{r_j+\red{10}}].
        $$
    \end{claimproof}

    For each $j\in[\kappa]$, let $H_j$ be the hole whose existence is implied by applying Claim~\ref{claim:pair_gives_hole} to the cycle $C_j$ corresponding to the pair $(L_j, R_j)$.
    It remains to show that $V(H_j)\cap V(H_{j'}) = \{m\}$ for distinct $j,j'\in [\kappa]$. 
    Assume for contradiction that for some distinct $j,j'\in [\kappa]$ with $j' > j$, there exists $v\in V(H_j)\cap V(H_{j'})$ with $v \neq m$. 
    Since distinct branches are disjoint, we conclude that $v$ does not belong to $P_{1,l_j}, P_{1,r_j}, P_{1,l_{j'}}$ or $P_{1,r_{j'}}$.
    Furthermore, $\pi(v) \neq \emptyset$, since every vertex of $V(C_j)\cup V(C_{j'})$ that does not lie in any of the above paths has this property. 
    Thus $\pi(H_j\setminus\{m\})\cap \pi(H_{j'}\setminus\{m\})$ and consequently $[h_{l_j-\red{10}}, h_{r_j+\red{10}}]\cap [h_{l_{j'}-\red{10}}, h_{r_{j'}+\red{10}}]$ are both non-empty. 
    Since $j<j'$ implies $l_{j} < r_{j} < l_{j'} < r_{j'}$, we must have $[h_{r_j}, h_{r_j+\red{10}}]\cap [h_{l_{j'}-\red{10}}, h_{l_{j'}}] \neq \emptyset$. 
    But this contradicts the fact that $\pi^+(L_{j'})\cap \pi^+(R_j)$ are disjoint, and therefore $\{H_1, \ldots, H_{\kappa}\}$ forms an $(\{m\}, \kappa)$-flower.
\end{proof}

\medskip
\noindent\hypertarget{step_3}{\textbf{Step 3:}} For each $m\in M_o$, we consider the extended projection of each $B\in\calb_m$. 
If we have $\left|\bigcup_{B \in \calb_m} \, \pi^+(B)\right| > \red{459}\kappa$, then by Lemma~\ref{lem:m_o_sees_few_projections} there exists an $(\{m\}, \kappa)$-flower in $G$; so we return $m$.
Otherwise, for every $m \in M_o$, we mark every branch in $\calb_m$. 
That is, we add $\bigcup_{B \in \calb_m} \, \pi^+(B)$ to $Z$. Since $|M_o| \leq \kappa$, this increases the size of $Z$ by at most $\red{459}\kappa^2$. Finally by Observation~\ref{obs:runtime} this takes $n^{O(1)}$ time.


\subsection{Marking ``local'' holes}

For any arc $\alpha$ of $H$ with $l(\alpha),r(\alpha) \in [l(\mu), r(\mu)]$ for some $\mu \in \calm$, we define
$$
\calh^+(\alpha)\ \ :=\ \ \calh(\alpha) \cup \{\,v\in B ~\mid~ B\in \calb\cup\calb^\star \text{ and } N(B)\cap\calh(\alpha) \neq \emptyset\,\}.
$$

\medskip
\todo[inline]{Define the notational shorthands we use.}
\todo[inline]{Read below again, it has been edited to make notations cleaner!!}

\begin{observation}\label{obs:h+arcs_have_projection}
    Let $\alpha$ be an arc with $l(\alpha),r(\alpha) \in [l(\mu), r(\mu)]$ for some $\mu \in \calm$.
    Let $B\in\calb\cup\calb^\star$ satisfy $B\subseteq \calh^+(\alpha)$, then $\pi(B)\cap V(\alpha) \neq \emptyset$.
\end{observation}
This follows from the fact that $B$ has a neighbor in $\calh(\alpha)$ combined with $N^{2,\gma}_{\alpha}[v] \neq\emptyset$ for every $v\in \calh(\alpha)$.
Let $a, a' \in A$ and let $s\in [\ell]$ satisfy $H(s,\red{50}) \cap Z = \emptyset$.
We call a hole $H'$ in $G$ \emph{local} for $(a,a',s)$ if $V(H') \subseteq \calh^+(s,\red{50}) \cup \{a, a'\}$.
Furthermore, we use $\Lambda_{a,a'}$ to denote the set of all $s\in [\ell]$ for which there exists a hole $H'$ local to $(a,a',s)$.
Finally, for $a\in M_a$ we use $\Lambda_{a}$ to denote $\bigcup_{a'\in A}\Lambda_{a,a'}$.

\begin{lemma}\label{lem:few_local_holes}
    Let $a\in M_a$. If $\bigl|\bigcup_{s\in\Lambda_{a}} H(s,\red{60})\bigr| > \red{241}\kappa(\kappa-1)$, then there exists either an $(\{a\}, \kappa)$-flower or an $(\{a,a'\}, \kappa)$-flower in $G$, for some $a'\in A$.
\end{lemma}
\begin{proof}
    Since $|\bigcup_{s \in \Lambda_a} H(s,\red{60})| > \red{241}\kappa(\kappa-1)$, there exist $\kappa(\kappa-1)$ indices $\Lambda'_a \subseteq \Lambda_a$ with $H(s,\red{60}) \cap H(s',\red{60}) = \emptyset$ for every distinct $s, s' \in \Lambda'_a$.
    \begin{itemize}
        \item If some $a' \in A$ satisfies $|\Lambda'_a \cap \Lambda_{a,a'}| \geq \kappa$, fix $\{s_1, \ldots, s_{\kappa}\} \subseteq \Lambda'_a \cap \Lambda_{a,a'}$ and set $a'_i := a'$ for all $i \in [\kappa]$. 
        \item Otherwise, $|\Lambda'_a \cap \Lambda_{a,a'}| \leq \kappa-1$ for each $a' \in A$. 
            Since $|\Lambda'_a| = \kappa(\kappa-1)$, the sets $\Lambda'_a \cap \Lambda_{a,a'}$ are non-empty for at least $\kappa$ distinct $a' \in A$, so fix $\{a'_1, \ldots, a'_{\kappa}\} \in A$ and $\{s_1, \ldots, s_{\kappa}\} \in \Lambda'_a$ with $s_i \in \Lambda_{a, a'_i}$ for each $i \in [\kappa]$.
    \end{itemize}

   In either case, $H(s_i,\red{60}) \cap H(s_j,\red{60}) = \emptyset$ for all distinct $i, j \in [\kappa]$, and $s_i \in \Lambda_{a, a'_i}$ for all $i \in [\kappa]$.
   For each $i\in[\kappa]$, let $H_i$ be a hole local for $(a,a_i',s_i)$, so $V(H_i)\subseteq\calh^+(s_i,\red{50})\cup\{a,a_i'\}$.

    \begin{claim}\label{claim:few_local_holes_1}
        $\calh^+(s_i,\red{50})\cap\calh^+(s_j,\red{50})=\emptyset$ for all distinct $i,j\in[\kappa]$.
    \end{claim}
    \begin{claimproof}
        First note that since $H(s_i,\red{60})\cap H(s_j,\red{60})=\emptyset$, the arcs $H(s_i,\red{50})$ and $H(s_j,\red{50})$ are more than $\red{10}$ apart on $H$.
        Now, suppose for contradiction that $v$ belongs to both sets.
        If $v\in\calh$, then $v\in\calh(s_i,\red{50})\cap\calh(s_j,\red{50})$, and so $\pi(v)\cap H(s_i,\red{50})\neq\emptyset$ and $\pi(v)\cap H(s_j,\red{50})\neq\emptyset$, contradicting Lemma~\ref{lem:vertex_projection_is_local}.
        If $v\in B$ for some $B\in\calb^\star$, Observation~\ref{obs:h+arcs_have_projection} gives $\pi(B)\cap H(s_i,\red{50})\neq\emptyset$; letting $\mu$ be the \mseg containing $H(s_i,\red{50})$, Step~\hyperlink{step_2}{2} gives $\pi(B)\cap V(\mu)\subseteq\pi_\mu^+(B)\subseteq Z$, so $Z\cap H(s_i,\red{50})\neq\emptyset$, contradicting $s_i\in\Lambda_a$.
        Finally, if $v\in B$ for some $B\in\calb$, Observation~\ref{obs:h+arcs_have_projection} gives $\pi(B)\cap H(s_i,\red{50})\neq\emptyset$ and $\pi(B)\cap H(s_j,\red{50})\neq\emptyset$, contradicting Lemma~\ref{lem:branch_projection_is_local}.
    \end{claimproof}

    By Claim~\ref{claim:few_local_holes_1} and the definition of local holes, $V(H_i)\cap V(H_j)\subseteq\{a,a_i'\}\cap\{a,a_j'\}$ for all distinct $i,j\in[\kappa]$. In the first case $a_i' = a'$ for every $i\in[\kappa]$, for some fixed $a'$, so $\{H_1,\ldots,H_{\kappa}\}$ is an $(\{a,a'\},\kappa)$-flower. In the second case $a_i'\neq a_j'$, for all distinct $i,j\in[\kappa]$, so $\{H_1,\ldots,H_{\kappa}\}$ is an $(\{a\},\kappa)$-flower.
\end{proof}

\medskip
\noindent\hypertarget{step_4}{\textbf{Step $4$:}} For each $a\in M_a$, we consider $\bigcup_{s\in\Lambda_{a}} H(s,\red{60})$.
If it has cardinality more than $\red{241}\kappa(\kappa-1)$, then by Lemma~\ref{lem:few_local_holes} there exists either an $(\{a\}, \kappa)$-flower or an $(\{a,a'\}, \kappa)$-flower in $G$, for some $a'\in A$. 
So we accordingly return $\{a\}$ or $\{a,a'\}$.
Otherwise, for every $a \in M_a$, we mark vertices of $\Lambda_a$. 
That is, we add $\bigcup_{s\in\Lambda_{a}} H(s,\red{60})$ to $Z$. Since $|M_a| \leq \kappa$, this increases the size of $Z$ by at most $\red{241}\kappa^2(\kappa-1)$. 

Furthermore, it follows from Observation~\ref{obs:runtime} that computing the graph $\calh^+(s_i,\red{50})$ via brute force algorithms only takes $n^{O(1)}$ time, and checking whether the corresponding graph has a hole or not also takes $n^{O(1)}$ time by Lemma~\ref{lem:find_hole}. Hence this step can also be implemented in $n^{O(1)}$ time.





\section{Analyzing the Resulting Structure}\label{sec:structure}

Having completed the marking scheme, we now analyze the structure of the unmarked arcs of $H$.
An arc $\zeta$ of $H$ is a \emph{\xseg} if it forms a connected component of $H-Z$. We denote the set of all \xsegs by $\calz$. Notice, $\zeta\in\calz$ if and only if $h_{l(\zeta)-1}, h_{r(\zeta)+1} \in Z$ and $V(\zeta)\cap Z = \emptyset$.
The construction yields two observations. 
First, every $\zeta \in \calz$ lies in a unique $\mu \in \calm$ since we initialize $Z$ with $Z_0$. 
Second, if $h_i \in V(\zeta)$ and $h_{i'} \in V(\zeta')$ for distinct $\zeta, \zeta' \in \calz$, then $|i - i'| > \red{40}$, since every arc added to $Z$ during the marking scheme has length at least $\red{40}$. 

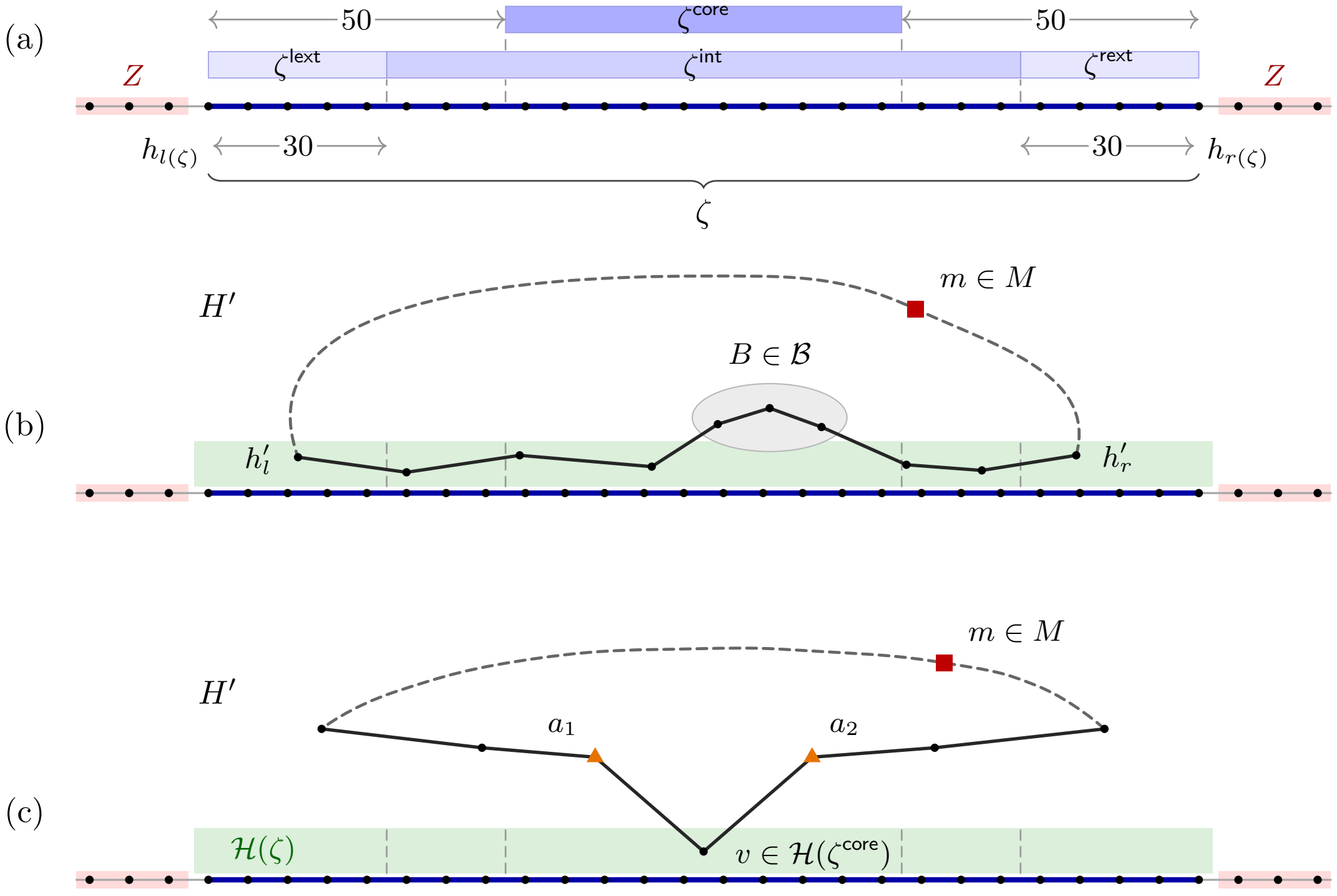
\begin{figure}[ht]
    \centering
\begin{tikzpicture}[line cap=round]
  \def\strip{%
    \fill[zband] (0.1,-0.09) rectangle (1.29,0.09);
    \fill[zband] (12.21,-0.09) rectangle (13.4,0.09);
    \draw[gray!70, line width=0.6pt] (0.1,0) -- (13.4,0);
    \draw[holearc] (1.5,0) -- (12.0,0);
    \foreach \x in {0.24,0.66,...,13.3} \node[holevx] at (\x,0) {};
  }

  \begin{scope}
    \strip
    \foreach \x in {3.39,10.11} \draw[guide] (\x,0.05) -- (\x,0.28);
    \foreach \x in {4.65,8.85}{
      \draw[guide] (\x,0.05) -- (\x,0.28);
      \draw[guide] (\x,0.60) -- (\x,0.76);
    }
    \fill[blue!10] (1.5,0.30)  rectangle (3.39,0.58);
    \fill[blue!18] (3.39,0.30) rectangle (10.11,0.58);
    \fill[blue!10] (10.11,0.30) rectangle (12.0,0.58);
    \draw[blue!60!gray!50, line width=0.3pt] (1.5,0.30) rectangle (3.39,0.58);
    \draw[blue!60!gray!50, line width=0.3pt] (3.39,0.30) rectangle (10.11,0.58);
    \draw[blue!60!gray!50, line width=0.3pt] (10.11,0.30) rectangle (12.0,0.58);
    \fill[blue!32] (4.65,0.78) rectangle (8.85,1.06);
    \draw[blue!60!gray!50, line width=0.3pt] (4.65,0.78) rectangle (8.85,1.06);
    \node[figlblsm] at (2.45,0.44)  {$\zeta^{\mathsf{lext}}$};
    \node[figlblsm] at (6.75,0.44)  {$\zeta^{\mathsf{int}}$};
    \node[figlblsm] at (11.05,0.44) {$\zeta^{\mathsf{rext}}$};
    \node[figlblsm] at (6.75,0.92)  {$\zeta^{\mathsf{core}}$};
    \draw[<->, gray!85, line width=0.5pt] (1.5,0.92) -- (4.65,0.92);
    \node[figlblsm, fill=white, inner sep=1pt] at (3.07,0.92) {$\red{50}$};
    \draw[<->, gray!85, line width=0.5pt] (8.85,0.92) -- (12.0,0.92);
    \node[figlblsm, fill=white, inner sep=1pt] at (10.43,0.92) {$\red{50}$};
    \draw[<->, gray!85, line width=0.5pt] (1.55,-0.42) -- (3.39,-0.42);
    \node[figlblsm, fill=white, inner sep=1pt] at (2.45,-0.42) {$\red{30}$};
    \draw[<->, gray!85, line width=0.5pt] (10.11,-0.42) -- (11.95,-0.42);
    \node[figlblsm, fill=white, inner sep=1pt] at (11.03,-0.42) {$\red{30}$};
    \node[figlblsm, anchor=north east] at (1.55,-0.2)  {$h_{l(\zeta)}$};
    \node[figlblsm, anchor=north west] at (11.95,-0.2) {$h_{r(\zeta)}$};
    \node[figlblsm, red!60!black] at (0.7,0.33)  {$Z$};
    \node[figlblsm, red!60!black] at (12.8,0.33) {$Z$};
    \draw[decorate, decoration={brace, mirror, amplitude=4pt}, gray!50!black,
          line width=0.5pt] (1.5,-0.72) -- (12.0,-0.72);
    \node[figlbl, anchor=north] at (6.75,-0.85) {$\zeta$};
    \node[figlbl] at (-0.45,0.7) {(a)};
  \end{scope}

  \begin{scope}[yshift=-4.1cm]
    \strip
    \fill[donut] (1.35,0.07) rectangle (12.15,0.55);
    \foreach \x in {3.39,4.65,8.85,10.11} \draw[guide] (\x,0.07) -- (\x,0.55);
    \fill[gray!15] (7.45,0.8) ellipse [x radius=0.82, y radius=0.36];
    \draw[gray!55, line width=0.4pt] (7.45,0.8) ellipse [x radius=0.82, y radius=0.36];
    \draw[hprimefar] (10.7,0.4) to[out=75,in=-25] (9.0,1.95)
      to[out=155,in=0] (6.7,2.3) to[out=180,in=110] (2.45,0.38);
    \draw[hprime] (2.45,0.38) -- (3.6,0.22) -- (4.8,0.4) -- (6.2,0.28)
      -- (6.9,0.73) -- (7.45,0.9) -- (8.0,0.7) -- (8.9,0.3) -- (9.7,0.24) -- (10.7,0.4);
    \foreach \p in {(2.45,0.38),(3.6,0.22),(4.8,0.4),(6.2,0.28),(6.9,0.73),
                    (7.45,0.9),(8.0,0.7),(8.9,0.3),(9.7,0.24),(10.7,0.4)}
      \node[holevx] at \p {};
    \node[mvx] at (9.0,1.95) {};
    \node[figlblsm, anchor=south west] at (9.12,2.03) {$m \in M$};
    \node[figlblsm, anchor=east] at (2.31,0.36)  {$h'_l$};
    \node[figlblsm, anchor=west] at (10.84,0.38) {$h'_r$};
    \node[figlblsm, anchor=south] at (7.45,1.22) {$B\in\calb$};
    \node[figlbl] at (1.6,2.0) {$H'$};
    \node[figlbl] at (-0.45,0.7) {(b)};
  \end{scope}

  \begin{scope}[yshift=-8.2cm]
    \strip
    \fill[donut] (1.35,0.07) rectangle (12.15,0.55);
    \foreach \x in {3.39,4.65,8.85,10.11} \draw[guide] (\x,0.07) -- (\x,0.55);
    \draw[hprimefar] plot[smooth, tension=0.8] coordinates
      {(11.0,1.6) (10.3,2.05) (9.3,2.3) (8.0,2.42) (6.7,2.45) (5.0,2.35) (3.5,2.0) (2.7,1.6)};
    \draw[hprime] (2.7,1.6) -- (4.4,1.4) -- (5.6,1.3) -- (6.75,0.3)
      -- (7.9,1.3) -- (9.2,1.4) -- (11.0,1.6);
    \foreach \p in {(2.7,1.6),(4.4,1.4),(9.2,1.4),(11.0,1.6),(6.75,0.3)}
      \node[holevx] at \p {};
    \node[avxone] at (5.6,1.3) {};
    \node[avxone] at (7.9,1.3) {};
    \node[mvx] at (9.3,2.3) {};
    \node[figlblsm, anchor=south west] at (9.42,2.38) {$m \in M$};
    \node[figlblsm, anchor=south east] at (5.55,1.4) {$a_1$};
    \node[figlblsm, anchor=south west] at (7.95,1.4) {$a_2$};
    \node[figlblsm, anchor=west] at (6.95,0.26) {$v\in\calh(\zeta^{\mathsf{core}})$};
    \node[figlblsm, green!40!black, anchor=west] at (1.6,0.31) {$\calh(\zeta)$};
    \node[figlbl] at (1.6,2.0) {$H'$};
    \node[figlbl] at (-0.45,0.7) {(c)};
  \end{scope}
\end{tikzpicture}
    \smallskip
    \caption{(a)~The anatomy of a \xseg $\zeta \in \calz$.
    (b)~A pass-through hole $H'$ with witnesses $h'_l \in \calh(\zeta^{\mathsf{lext}})$ and $h'_r \in \calh(\zeta^{\mathsf{rext}})$. 
    (c)~A dip-in hole $H'$, with a single vertex $v \in \calh(\zeta^{\mathsf{core}})$ whose two neighbors on $H'$ are alternating vertices.
    }
    \label{fig:pass_dip}
\end{figure}

We use the following notational shorthand: $\zeta^{\mathsf{int}} = H(\zeta,\red{-30})$, $\zeta^{\mathsf{lext}} = [h_{l(\zeta)}, h_{l(\zeta)+\red{30}})$, $\zeta^{\mathsf{rext}} = (h_{r(\zeta)-\red{30}}, h_{r(\zeta)}]$, and $\zeta^{\mathsf{core}} = H(\zeta,\red{-50})$; see Figure~\ref{fig:pass_dip}(a).
%
To state the main theorem of this section, Theorem~\ref{thm:hole}, we also need the following definition, illustrated in Figure~\ref{fig:pass_dip}(b,c):
Let $H' = (h'_1, \dots, h'_c, h'_{c+1})$ be a hole in $G$ and let $\zeta\in\calz$.
Since $V(H') \cap M \neq \emptyset$, assume without loss of generality that $h'_1 = h'_{c+1} \in M$. 
\begin{itemize}[label = --, leftmargin = 2em, itemsep = 0pt]
    \item $H'$ is a \emph{pass-through} hole with respect to $\zeta$ if there exist indices $l < r$ such that: 
        $[h'_{l+1}, h'_{r-1}] \subseteq \calh^+(\zeta^{\mathsf{int}})$, 
        $[h'_{l+1}, h'_{r-1}] \cap \calh(\zeta^{\mathsf{core}}) \neq \emptyset$, 
        and $|\{h'_l, h'_r\} \cap \calh(\zeta^{\mathsf{lext}})| = |\{h'_l, h'_r\} \cap \calh(\zeta^{\mathsf{rext}})| = 1$.
        We say that $l$ and $r$ \emph{witness} the fact that $H'$ is a pass-through hole.
    \item $H'$ is a \emph{dip-in} hole with respect to $\zeta$ if $|V(H') \cap \calh(\zeta^{\mathsf{core}})| = 1$ and $|V(H') \cap A| = 2$, with the two vertices of $V(H')\cap A$ both adjacent to the single vertex of $V(H')\cap\calh(\zeta^{\mathsf{core}})$.
\end{itemize}
%
\smallskip

The main theorem of this section is the following.

\begin{restatable}{theorem}{holetheorem}\label{thm:hole}
    Let $\zeta\in\calz$, and let $H'$ be a hole in $G$ with $V(H')\cap\calh(\zeta^{\mathsf{core}})\neq\emptyset$. 
    Then $H'$ is either a pass-through hole or a dip-in hole with respect to $\zeta$.
\end{restatable}

Before we prove the theorem, we prove the following two lemmas which indicate how we plan to use Theorem~\ref{thm:hole} in the final algorithm.

\begin{lemma}\label{lem:pass_through_touches_minsep}
    Let $\zeta\in\calz$ and let $H'$ be a pass-through hole in $G$ with respect to $\zeta$.
    If $Y\in \caly(\zeta^{\mathsf{core}})$, then $V(H')\cap Y \neq \emptyset$.
\end{lemma}
\begin{proof}
    Write $H' = (h'_1, \dots, h'_c, h'_{c+1})$ and let $c_l,c_r\in [c+1]$ be indices that witness that $H'$ is a pass-through hole.
    Without loss of generality assume $h'_{c_l}\in \calh(\zeta^{\mathsf{lext}})$ and $h'_{c_r}\in \calh(\zeta^{\mathsf{rext}})$.
    Fix $h_{l} \in \pi(h'_{c_l}) \cap V(\zeta^{\mathsf{lext}})$ and $h_{r} \in \pi(h'_{c_r}) \cap V(\zeta^{\mathsf{rext}})$, and let $P_l$ and $P_r$ be a shortest $h'_{c_l}$--\,$h_{l}$ and $h'_{c_r}$--\,$h_{r}$ path in $\gma$ respectively. 
    Observe that both have length at most~$3$ and are induced.
    Write $P' = (h'_{c_l}, h'_{c_l+1}, \dots, h'_{c_r})$.
    Let $\alpha_l$ and $\alpha_r$ be the arcs of $H$ from $h_{l(\mu)}$ to $h_{l}$ and $h_{r(\mu)}$ to $h_{r}$ respectively, within $\mu$, where $\mu\in\calm$ is the \mseg that contains $\zeta$. 
    Consider the $h_{l(\mu)}$--\,$h_{r(\mu)}$ walk
    \[
        P\ \ =\ \ \alpha_l \circ P_l^{-1} \circ P' \circ P_r \circ \alpha_r^{-1}.
    \]
    Consider $Y\in \caly(\zeta^{\mathsf{core}})$ and observe that $Y\cap V(P)\neq \emptyset$.
    Let $p\in Y\cap V(P)$ and observe that $\pi(p)\cap V(\zeta^{\mathsf{core}}) \neq \emptyset$. 
    But, every vertex of $V(P) \setminus V(P')$ satisfies $\pi(v)\cap (V(\mu) \setminus V(\zeta^{\mathsf{int}})) \neq \emptyset$.
    Hence $p \in V(P')$, as otherwise Lemma~\ref{lem:vertex_projection_is_local} applied to $p$ would give a contradiction.
    Therefore, $Y\cap V(P')\neq \emptyset$ which implies that $V(H')\cap Y \neq \emptyset$.
\end{proof}

\begin{lemma}\label{lem:dip_in_irrelevent}
    Let $\zeta\in\calz$ and let $H'$ be a dip-in hole in $G$ with respect to $\zeta$, with $v\in V(H')\cap \calh(\zeta^{\mathsf{core}})$.
    Then $G[\{x\}\cup V(H')\setminus\{v\}]$ contains a hole for some $x\in \{h_{l(\zeta)},h_{l(\zeta)+1},h_{r(\zeta)-1},h_{r(\zeta)}\}$.
\end{lemma}
\begin{proof}    
    Let $\{a_1,a_2\} = A\cap V(H')$ be the neighbors of $v$ in $H'$.
    Since $G$ does not contain a $C_3$ and $A$ induces a biclique in $G$, we have $a_1,a_2\in A_1$ or $a_1,a_2\in A_2$.
    Assume without loss of generality that $a_1,a_2\in A_1$.

    Let $l\in\{l(\zeta),l(\zeta)+1\}$ be such that $N(h_l)\cap A = A_1$. 
    Consider $H_1$, the closed walk obtained by replacing $v$ with $h_l$ in $H'$.
    $H_1$ is a cycle, since $h_l\in V(H')$ would imply $V(H') = \{h_l,a_1,a_2,v\}$ which contradicts that $H'$ is a hole.
    If two consecutive vertices of $H' - \{a_1, v, a_2\}$ are both non-adjacent to $h_l$, then Lemma~\ref{lem:cycle_with_hole} applied to their closed neighborhood in $H_1$ yields a hole in $H_1$.
    Otherwise, every two consecutive vertices in $H'-\{a_1,v,a_2\}$ contains one which is adjacent to $h_l$. 
    Furthermore, since $A\cap V(H') = \{a_1,a_2\}$ and since the projection of $M_o$ vertices are marked in Step~\hyperlink{step_1}{1} of the marking scheme, we have that $V(H')\setminus\{a_1,v,a_2\}\subseteq V(\gma)$, which implies that $V(H')\setminus\{a_1,v,a_2\}\subseteq N^{2,\gma}[h_l]$. 
     
    Then, let $r \in \{r(\zeta)-1, r(\zeta)\}$ be such that $N(h_r) \cap A = A_1$, and let $H_2$ be the closed walk obtained by replacing $v$ with $h_r$ in $H'$.
    Applying the same argument to $H_2$, we either prove the lemma or find $v' \in V(H') \setminus \{a_1, v, a_2\}$ adjacent to $h_r$. 
    But since $v'\in N^{2,\gma}[h_l]$ and $v'$ is adjacent to $h_r$, we have $h_l,h_r\in\pi(v')$, which contradicts Lemma~\ref{lem:vertex_projection_is_local} applied to $v'$, thereby completing the proof of the lemma.
\end{proof}

Lemma~\ref{lem:pass_through_touches_minsep} says that pass-through holes are oblivious to which separator hits them: if $S'\subseteq V(G)$ hits every pass-through hole of $\zeta\in\calz$ and contains $Y'\in \caly(\zeta^{\mathsf{core}})$, then $S := (S'\setminus Y')\cup Y$ also hits every pass-through hole of $\zeta$. 
Similarly Lemma~\ref{lem:dip_in_irrelevent} implies that, for each $\zeta\in\calz$, any set $S$ with $G-S$ chordal bipartite either contains a vertex of $\{h_{l(\zeta)},h_{l(\zeta)+1},h_{r(\zeta)-1},h_{r(\zeta)}\}$ or hits every dip-in hole of $\zeta$ through some vertex outside $\calh(\zeta^{\mathsf{core}})$, and is therefore oblivious to which separator of $\caly(\zeta^{\mathsf{core}})$, if any, it contains.
Both of them together allows the algorithm to greedily select a minimal separator from $\caly(\zeta^{\mathsf{core}})$.
 
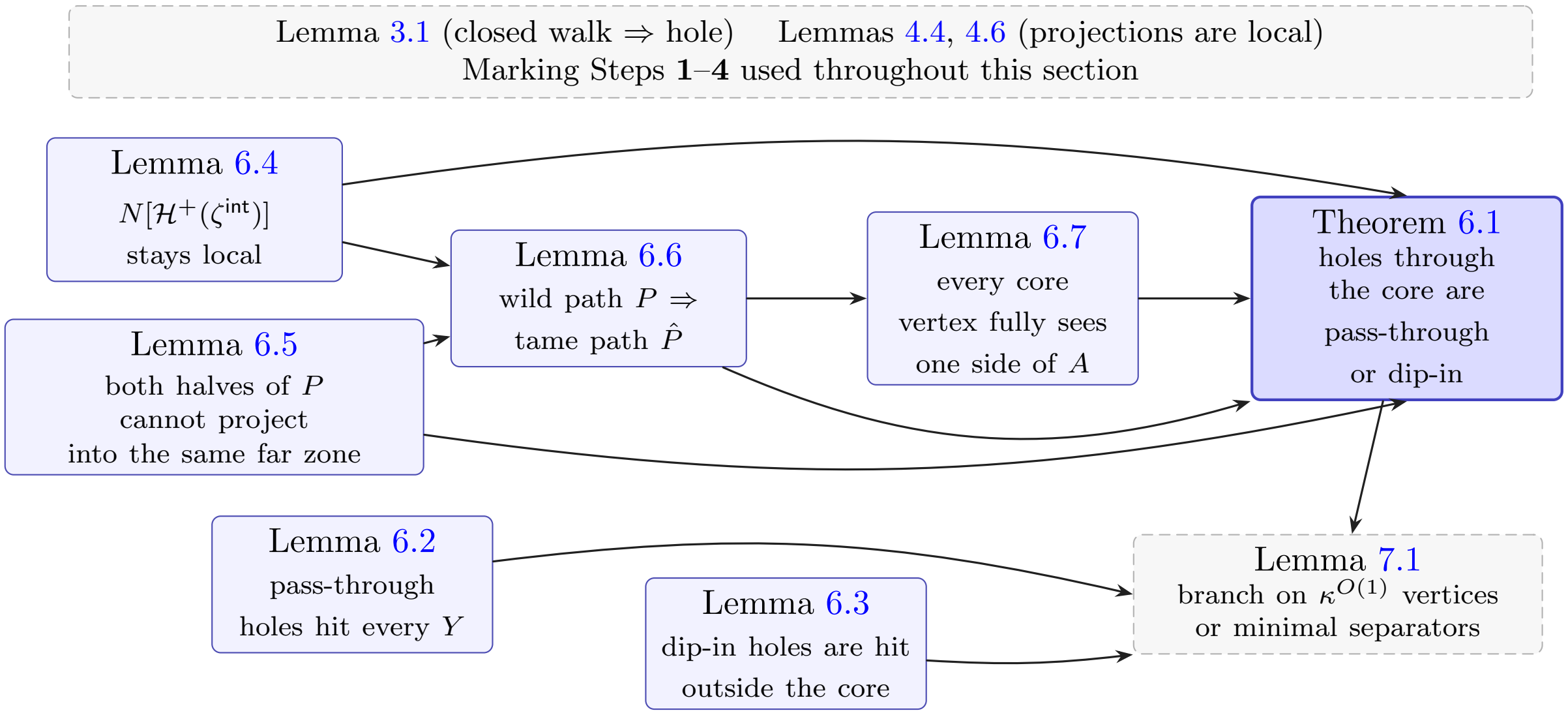
\begin{figure}[t]
    \centering
\begin{tikzpicture}[
  line cap=round,
  depnode/.style={draw=blue!40!gray, fill=blue!5, rounded corners=2.5pt,
                  inner sep=3.5pt, align=center, font=\small},
  keynode/.style={depnode, fill=blue!14, draw=blue!50!gray, line width=0.8pt},
  extnode/.style={draw=gray!60, densely dashed, fill=gray!6,
                  rounded corners=2.5pt, inner sep=3.5pt, align=center, font=\small},
  dep/.style={-{Stealth[length=5pt]}, gray!25!black, line width=0.6pt}
]
  \node[extnode, text width=14.6cm, font=\footnotesize] (tools) at (7.75,0)
    {\mbox{Lemma~\ref{lem:cycle_with_hole} (closed walk $\Rightarrow$ hole)}
     \quad \mbox{Lemmas~\ref{lem:vertex_projection_is_local},
     \ref{lem:branch_projection_is_local} (projections are local)}
     \quad \mbox{Marking Steps \textbf{1}--\textbf{4}}
     {used throughout this section}};

  \node[depnode, text width=2.75cm] (soi) at (1.6,-1.6)
    {Lemma~\ref{lem:structure_of_int}\\[2pt]
     \scriptsize $N[\calh^+(\zeta^{\mathsf{int}})]$ stays local};
  \node[depnode, text width=4.0cm] (wbp) at (1.8,-3.5)
    {Lemma~\ref{lem:well_behaved_path_1}\\[2pt]
     \scriptsize both halves of $P$\\
     \scriptsize cannot project\\[-2pt]
     \scriptsize into the same far zone};
  \node[depnode, text width=2.75cm] (tame) at (5.7,-2.5)
    {Lemma~\ref{lem:well_behaved_path_2}\\
     \scriptsize wild path $P$ $\Rightarrow$ tame path $\hat{P}$};
  \node[depnode, text width=2.5cm] (hca) at (9.8,-2.5)
    {Lemma~\ref{lem:hcore_and_A}\\
     \scriptsize every core vertex fully sees one side of $A$};
  \node[keynode, text width=2.9cm] (hole) at (13.9,-2.5)
    {Theorem~\ref{thm:hole}\\
     \scriptsize holes through the core are\\
     \scriptsize pass-through or dip-in};

  \node[depnode, text width=2.6cm] (ptm) at (3.2,-5.4)
    {Lemma~\ref{lem:pass_through_touches_minsep}\\
     \scriptsize pass-through holes hit every $Y$};
  \node[depnode, text width=2.6cm] (dii) at (7.6,-6.0)
    {Lemma~\ref{lem:dip_in_irrelevent}\\
     \scriptsize dip-in holes are hit outside the core};
  \node[extnode, text width=3.9cm] (main) at (13.2,-5.5)
    {Lemma~\ref{lem:main_lem_cb}\\
     \scriptsize branch on $\kappa^{O(1)}$ vertices\\
     \scriptsize or minimal separators\\
    };

  \draw[dep] (soi) -- (tame);
  \draw[dep] (wbp) -- (tame);
  \draw[dep] (tame) -- (hca);
  \draw[dep] (hca) -- (hole);
  \draw[dep] (soi) to[bend left=9] (hole.north);
  \draw[dep] (tame) to[bend right=20] (hole.south west);
  \draw[dep] (wbp) to[bend right=10] (hole.south);
  \draw[dep] (hole) -- (main);
  \draw[dep] (ptm) to[bend left=10] (main.west);
  \draw[dep] (dii) to[bend right=5] (main.south west);
\end{tikzpicture}
    \caption{The results of this section and their dependencies; dashed boxes are external to the section.
    Theorem~\ref{thm:hole} is proved through the chain shown, and together with Lemmas~\ref{lem:pass_through_touches_minsep}, \ref{lem:dip_in_irrelevent} and Theorem~\ref{thm:need_minimal_separator}, we get the branching step of Section~\ref{sec:main_thms}.}
    \label{fig:roadmap}
\end{figure}

Before we move on to the proof of the main theorem, we provide an overview of the proofs via Figure~\ref{fig:roadmap} which charts the dependencies among the results of this section. \todo{Add an overview!}

Now we start making progress towards the Theorem~\ref{thm:hole} with the following lemma;

\begin{lemma}\label{lem:structure_of_int}
    Let $\zeta \in \calz$ and $\alpha$ be an arc of $H$ satisfying $H(\alpha,\red{10})\subseteq V(\zeta)$. Then, $N[\calh^+(\alpha)] \subseteq \calh(\alpha,\red{10})\cup\calh^+(\alpha)\cup A$.
\end{lemma}
\begin{proof}
    Let $\mu$ be the \mseg containing $\zeta$. 
    We first claim that every bridge $B \in \calb^\star$ satisfies $B \cap \calh^+(\alpha) = \emptyset$. 
    Indeed by Observation~\ref{obs:h+arcs_have_projection}, $\pi(B) \cap V(\alpha) \neq \emptyset$, and if $B\in \calb^\star$ then Step~\hyperlink{step_2}{2} gives $\pi(B) \cap V(\mu) \subseteq \pi_\mu^+(B) \subseteq Z$, contradicting $V(\zeta) \cap Z = \emptyset$.

    \begin{claim}\label{claim:structure_of_int_2}
        If $m\in M_o$, then $m\notin N(\calh^+(\alpha))$.
    \end{claim}
    \begin{claimproof}
        Suppose $m \in M_o$ is adjacent to $v \in \calh^+(\alpha)$. 
        As no bridge belongs to $\calh^+(\alpha)$, we have two cases: $v \in \calh(\alpha)$, or $v \in B$ for some branch $B \in \calb$ with $B \subseteq \calh^+(\alpha)$.
        In the first case, let $h_s \in N^{2,\gma}_{\alpha}(v)$ which implies $h_s \in \pi(m)\cap V(\alpha)$, and Step~\hyperlink{step_1}{1} of the marking scheme gives $h_s\in \pi^+(m)\subseteq Z$.
        In the second case, by Observation~\ref{obs:h+arcs_have_projection} there exists some $h_s \in \pi(B) \cap V(\alpha)$, and Step~\hyperlink{step_3}{3} of the marking scheme gives $h_s \in \pi^+(B) \subseteq Z$.
        Thus either ways we contradict $V(\zeta) \cap Z = \emptyset$.
    \end{claimproof}
    
    \begin{claim}\label{claim:structure_of_int_3}
         If $u\in V(\gma) \setminus (\calh(\alpha,\red{10})\cup\calh^+(\alpha))$ then $u\notin N(\calh^+(\alpha))$.
    \end{claim}
    \begin{claimproof}
        Suppose for contradiction that there exists such a $u$ that is adjacent to $v \in \calh^+(\alpha)$. 
        Let us first consider the case $u \in B$ for some $B \in \calb\cup\calb^\star$.
        If $v\in\calh(\alpha)$ then $v\in N(B)\cap\calh(\alpha)$ implies $B\subseteq\calh^+(\alpha)$.
        Otherwise $v\in B'\subseteq\calh^+(\alpha)$ and anticompleteness of distinct components of $\gma-\calh$ forces $B=B'$, again giving $B\subseteq\calh^+(\alpha)$.
        In either case $u\in \calh^+(\alpha)$, which is a contradiction.
        Therefore $u\in\calh$. 
        
        Since $u \notin \calh(\alpha,\red{10})$, there exist some $\mu'\in\calm$ and $h_t\in V(\mu')\setminus H(\alpha,\red{10})$ such that $h_t \in N^{2,\gma}[u]$, and consequently $h_t \in \pi(v)$.
        If $v \in \calh(\alpha)$, then we have $N^{2,\gma}[v]\cap V(\alpha) \subseteq \pi(v)\cap V(\alpha) \neq \emptyset$, so $\pi(v)$ contains a vertex in $V(\alpha)$ and outside $H(\alpha,\red{10})$. 
        But Lemma~\ref{lem:vertex_projection_is_local} requires the projection of $v$ to be contained in an arc of length~$\red{10}$, giving a contradiction.
        Otherwise, as no bridge belongs to $\calh^+(\alpha)$, we have $v \in B$ for some branch $B \in \calb$ with $B \subseteq \calh^+(\alpha)$. 
        Observation~\ref{obs:h+arcs_have_projection} now yields $\pi(B) \cap V(\alpha) \neq \emptyset$ and consequently $\pi(B)$ contains a vertex in $V(\alpha)$ and outside $H(\alpha,\red{10})$.
        If $\mu \neq \mu'$, then it contradicts the assumption that $B$ was a branch.
        Else it contradicts Lemma~\ref{lem:branch_projection_is_local} which requires the projection of every branch onto any \mseg to be contained in an arc of length~$\red{10}$.
    \end{claimproof}
    
    Claim~\ref{claim:structure_of_int_3} restricts $N(\calh^+(\alpha))\cap V(\gma)$ to $\calh(\alpha,\red{10})\cup\calh^+(\alpha)$, and Claim~\ref{claim:structure_of_int_2} further excludes all vertices of $M_o$. Hence we conclude $N(\calh^+(\alpha))\subseteq\calh(\alpha,\red{10})\cup\calh^+(\alpha)\cup A$.
\end{proof}



%
We need two lemmas about induced paths in $\gma$ that intersect $\calh(\zeta^{\mathsf{core}})$ for some $\zeta\in\calz$. 

\begin{figure}[ht]
    \centering
\begin{tikzpicture}[line cap=round]
  \fill[projband] (1.5,-0.16) rectangle (5.6,0.06);
  \fill[donut] (1.35,0.07) rectangle (12.15,0.55);
  \fill[zband] (0.1,-0.09) rectangle (1.29,0.09);
  \fill[zband] (12.21,-0.09) rectangle (13.4,0.09);
  \draw[gray!70, line width=0.6pt] (0.1,0) -- (13.4,0);
  \draw[holearc] (1.5,0) -- (12.0,0);
  \draw[guide] (5.6,-0.45) -- (5.6,0.55);
  \foreach \x in {0.24,0.66,...,13.3} \node[holevx] at (\x,0) {};

  \draw[orange!85!black, line width=1.6pt] (2.76,0) -- (4.44,0);
  \draw[orange!85!black, line width=1.1pt, dotted]
    (3.3,1.7) -- (3.0,1.1) -- (2.8,0.5) -- (2.76,0);
  \draw[orange!85!black, line width=1.1pt, dotted]
    (5.6,0.9) -- (5.0,0.55) -- (4.6,0.25) -- (4.44,0);
  \draw[hprime] (1.8,1.95) -- (2.5,1.85) -- (3.3,1.7) -- (4.6,1.82)
    -- (6.0,1.78) -- (7.3,1.6) -- (8.4,1.3) -- (8.9,0.9) -- (8.6,0.5)
    -- (7.95,0.3) -- (7.3,0.5) -- (6.6,0.75) -- (5.6,0.9)
    -- (6.1,1.15) -- (6.8,1.25);
  \draw[meshedge] (7.95,0.3) -- (7.85,0.16) -- (7.8,0);

  \foreach \p in {(3.3,1.7),(4.6,1.82),(6.0,1.78),(7.3,1.6),(8.4,1.3),
                  (8.9,0.9),(8.6,0.5),(7.95,0.3),(7.3,0.5),(6.6,0.75),
                  (5.6,0.9),(3.0,1.1),(2.8,0.5),(5.0,0.55),(4.6,0.25),
                  (2.5,1.85),(1.8,1.95),(6.1,1.15),(6.8,1.25)}
    \node[holevx] at \p {};
  \node[gmavx] at (7.85,0.16) {};
  \foreach \p in {(8.9,0.9),(8.6,0.5),(7.95,0.3),(7.3,0.5)}
    \draw[black!70, line width=0.5pt] \p circle [radius=0.085];

  \node[figlblsm, anchor=east]  at (1.65,1.97) {$p_1$};
  \node[figlblsm, anchor=south] at (3.25,1.83) {$p_{c_l}$};
  \node[figlblsm, anchor=west]  at (8.08,0.22) {$p_{c_o}$};
  \node[figlblsm, anchor=east]  at (5.42,1.0)  {$p_{c_r}$};
  \node[figlblsm, anchor=west]  at (6.95,1.25) {$p_c$};
  \node[figlblsm, orange!85!black, anchor=east]  at (2.68,0.85) {$P_l$};
  \node[figlblsm, orange!85!black, anchor=east]  at (4.72,0.52) {$P_r$};
  \node[figlbl, anchor=south] at (5.3,1.92)  {$P$};
  \node[figlblsm, anchor=north] at (2.76,-0.05) {$h_l$};
  \node[figlblsm, anchor=north] at (4.48,-0.05) {$h_r$};
  \node[figlblsm, orange!85!black, anchor=south] at (3.6,-0.6)  {$\alpha'$};
  \node[figlblsm, anchor=north] at (7.85,-0.00)  {$h_s$};
  \node[figlbl, violet!60!black, anchor=south] at (1.9,-0.6) {$\alpha$};
  \node[figlblsm, green!40!black, anchor=west] at (10.6,0.31) {$\calh(\zeta)$};
  \draw[<->, gray!85, line width=0.5pt] (5.6,-0.5) -- (7.8,-0.5);
  \node[figlblsm, fill=white, inner sep=1pt] at (6.7,-0.47) {$\red{20}$};
\end{tikzpicture}
    \caption{
    An example of a configuration ruled out by Lemma~\ref{lem:well_behaved_path_1}: both halves of the path $P$ (black) project into the left side of $\alpha$ (violet), witnessed by $h_l \in \pi(p_{c_l})$ and $h_r \in \pi(p_{c_r})$. Closing the stretch between $p_{c_l}$ and $p_{c_r}$ through $P_l$, $\alpha'$ and $P_r$ (orange) gives the walk $C$, and Lemma~\ref{lem:cycle_with_hole} applied at the circled vertices yields a hole in $\gma$.
    }
    \label{fig:wbp}
\end{figure}
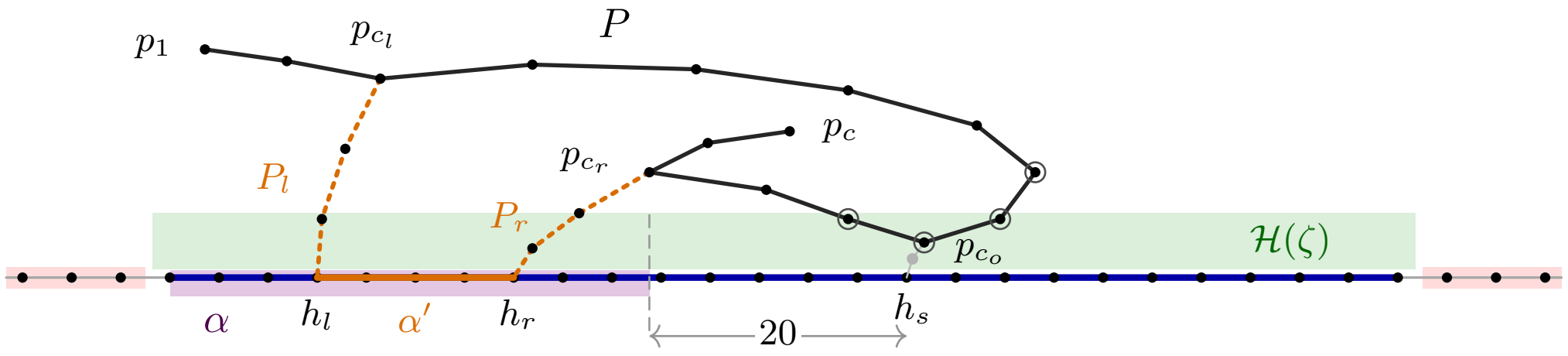

\begin{lemma}\label{lem:well_behaved_path_1}
    Let $P = (p_1, \dots, p_c)$ be an induced path in $\gma$ with $p_{c_o} \in \calh(\zeta^{\mathsf{core}})$, and let $h_s \in N^{2,\gma}_{\zeta^{\mathsf{core}}}[p_{c_o}]$. 
    For each $\alpha \in \{[h_{l(\zeta)}, h_{s-\red{20}}),\, (h_{s+\red{20}}, h_{r(\zeta)}]\}$, if $\pi([p_1, p_{c_o}]) \cap \alpha \neq \emptyset$ then $\pi([p_{c_o}, p_c]) \cap \alpha = \emptyset$, and vice versa.
\end{lemma}
\noindent We begin with Figure~\ref{fig:wbp} that summarizes the argument used in the proof of this lemma.
\vspace*{-12pt}
\begin{proof}
    By symmetry it suffices to prove the statement for $\alpha = [h_{l(\zeta)}, h_{s-\red{20}})$.
    Suppose for contradiction that there exist $c_l \in [1, c_o]$ and $c_r \in [c_o, c]$ with $\pi(p_{c_l}) \cap \alpha \neq \emptyset$ and $\pi(p_{c_r}) \cap \alpha \neq \emptyset$; choose $c_l$ largest and $c_r$ smallest with this property.
    Since $h_s \in N^{2,\gma}_{\zeta^{\mathsf{core}}}[p_{c_o}]\subseteq \pi(p_{c_o})$, applying Lemma~\ref{lem:vertex_projection_is_local} to $p_{c_o}$ and the adjacent pairs $(p_{c_o-1}, p_{c_o})$ and $(p_{c_o}, p_{c_o+1})$ then gives $\pi(p_{c_o-1}), \pi(p_{c_o}), \pi(p_{c_o+1}) \subseteq H(s,\red{10})$.
    Hence $\pi(p_{c_o-1}) \cap \alpha$, $\pi(p_{c_o}) \cap \alpha$ and $\pi(p_{c_o+1}) \cap \alpha$ are all empty, which implies $c_l \leq c_o - 2$ and $c_r \geq c_o + 2$.
    
    Fix $h_{l} \in \pi(p_{c_l}) \cap \alpha$ and $h_{r} \in \pi(p_{c_r}) \cap \alpha$, and let $P_l$ and $P_r$ be a shortest $p_{c_l}$--\,$h_{l}$ and $p_{c_r}$--\,$h_{r}$ path in $\gma$ respectively. 
    Observe that both have length at most~$\red{3}$ and are induced.
    Write $P' = (p_{c_l}, p_{c_{l}+1}, \dots, p_{c_r})$ and let $\alpha'$ be the arc of $H$ from $h_{l}$ to $h_{r}$ within $\alpha$, and consider the closed walk
    \[
        C \ := \  \alpha' \circ P_r^{-1}\circ P'^{-1} \circ P_l.
    \]
    
    We wish to apply Lemma~\ref{lem:cycle_with_hole} to $p_{c_o-2}, p_{c_o-1}, p_{c_o}, p_{c_o+1}$ on $C$.
    To see that they satisfy the premises of the Lemma, observe that every vertex $u \in V(P_l) \cup V(\alpha') \cup V(P_r)$ satisfies $\pi(u) \cap [h_{l(\zeta)}, h_{s-\red{20}}) \neq \emptyset$ while $\pi(p_{c_o-1}), \pi(p_{c_o}) \subseteq H(s,\red{10})$.
    Therefore the contrapositive of Lemma~\ref{lem:vertex_projection_is_local} gives that $p_{c_o-1}$ and $p_{c_o}$ are distinct from and anticomplete to $V(P_l) \cup V(\alpha') \cup V(P_r)$.
    Furthermore, as $P$ and consequently $P'$ is induced, both $p_{c_o-1}$ and $p_{c_o}$ appear exactly once in $C$ and have degree~$2$ in $\gma[V(C)]$, with neighbors $p_{c_o-2}, p_{c_o}$ and $p_{c_o-1}, p_{c_o+1}$ respectively.
    Finally since $p_{c_o-2}, p_{c_o+1} \in V(P)$ and as $P$ is an induced path, we have $p_{c_o-2} p_{c_o+1} \notin E(\gma)$.
    Lemma~\ref{lem:cycle_with_hole} therefore yields a hole in $\gma[V(C)]$.
    This contradicts the fact that $\gma$ is chordal bipartite, thereby completing the proof of the lemma. 
\end{proof}

The second lemma extracts out a step that in the proof of both Lemma~\ref{lem:hcore_and_A} and Theorem~\ref{thm:hole}. 
As such, we need the following definitions. 
Fix $\zeta \in \calz$, $v \in \calh(\zeta^{\mathsf{core}})$, $h_s \in N^{2,\gma}_{\zeta^{\mathsf{core}}}[v]$, and $a, a' \in A$.
Let $P = (p_1, \ldots, p_c)$ be an induced path in $\gma$ with $p_{c_o} = v$ for some $c_o \in [c]$.
\begin{itemize}[label = --, leftmargin = 2em, itemsep = 0pt]
    \item $P$ is \emph{wild} for $(a, a', v)$, if both the following hold:
    \[
        \pi([p_1, p_{c_o}]) \not\subseteq H(s,\red{20})
        \ \text{ or } \ a \in N(p_1),
        \qquad \text{and} \qquad
        \pi([p_{c_o}, p_c]) \not\subseteq H(s,\red{20})
        \ \text{ or } \ a' \in N(p_c).
    \]
    
    \item $P$ is \emph{tame} for $(a, a', v)$ if the following holds: 
    $a \in N(p_1)$, $a' \in N(p_c)$, and $V(P) \subseteq \calh^+(s,\red{40})$.
\end{itemize}
We remark that wild paths are the objects that arise naturally in the above-mentioned statements, and tame paths are the objects that we need to make progress in their proofs.
The following lemma helps us use a wild path in order to construct a tame one.

\begin{figure}[ht]
    \centering
\begin{tikzpicture}[line cap=round]
  \fill[projband] (3.24,-0.16) rectangle (4.34,0.06);
  \fill[projband] (8.74,-0.16) rectangle (9.84,0.06);
  \fill[donut] (2.14,0.07) rectangle (10.94,0.55);
  \fill[zband] (0.1,-0.09) rectangle (1.29,0.09);
  \fill[zband] (12.21,-0.09) rectangle (13.4,0.09);
  \draw[gray!70, line width=0.6pt] (0.1,0) -- (13.4,0);
  \draw[holearc] (1.5,0) -- (12.0,0);
  \draw[guide] (4.34,-0.6) -- (4.34,0.55);
  \draw[guide] (8.74,-0.6) -- (8.74,0.55);
  \foreach \x in {0.24,0.66,...,13.3} \node[holevx] at (\x,0) {};

  \draw[<->, gray!85, line width=0.5pt] (4.34,-0.45) -- (6.54,-0.45);
  \node[figlblsm, fill=white, inner sep=1pt] at (5.44,-0.45) {$\red{20}$};
  \draw[<->, gray!85, line width=0.5pt] (3.24,-0.78) -- (6.54,-0.78);
  \node[figlblsm, fill=white, inner sep=1pt] at (4.89,-0.78) {$\red{30}$};

  \draw[hprimefar] (4.1,1.1) -- (3.1,1.45) -- (2.2,1.75) -- (1.3,1.95);
  \draw[hprimefar] (9.3,1.1) -- (10.3,1.45) -- (11.2,1.75) -- (12.1,1.95);
  \draw[hprime] (4.1,1.1) -- (4.9,0.72) -- (5.7,0.48) -- (6.6,0.3)
    -- (7.4,0.48) -- (8.2,0.72) -- (9.3,1.1);
  \draw[magenta!75!black, line width=1.3pt] (3.18,0) -- (3.6,0)
    -- (3.62,0.25) -- (3.75,0.62) -- (4.1,1.1);
  \draw[magenta!75!black, line width=1.3pt] (9.3,1.1) -- (9.5,0.6)
    -- (9.49,0.25) -- (9.48,0) -- (9.9,0);
  \draw[meshedge] (6.6,0.3) -- (6.57,0.15) -- (6.54,0);
  \draw[aedge] (2.6,0.85) -- (3.18,0);
  \draw[aedge] (10.5,0.85) -- (9.9,0);

  \foreach \p in {(4.1,1.1),(4.9,0.72),(5.7,0.48),(6.6,0.3),(7.4,0.48),
                  (8.2,0.72),(9.3,1.1),(3.62,0.25),(3.75,0.62),
                  (9.5,0.6),(9.49,0.25),(3.1,1.45),(2.2,1.75),(1.3,1.95),
                  (10.3,1.45),(11.2,1.75),(12.1,1.95)}
    \node[holevx] at \p {};
  \node[gmavx] at (6.57,0.15) {};
  \node[avxone] at (2.6,0.85)  {};
  \node[avxone] at (10.5,0.85) {};

  \node[figlblsm, anchor=south] at (1.3,2.07)  {$p_1$};
  \node[figlblsm, anchor=south] at (12.1,2.07) {$p_c$};
  \node[figlbl, anchor=east]    at (0.95,1.7)  {$P$};
  \node[figlbl, magenta!75!black, anchor=east] at (3.68,0.62) {$\hat{P}$};
  \node[figlblsm, anchor=south west] at (4.2,1.18) {$p_{c_l}$};
  \node[figlblsm, anchor=south east] at (9.2,1.18) {$p_{c_r}$};
  \node[figlblsm, anchor=south] at (6.6,0.4) {$v$};
  \node[figlblsm, anchor=north] at (6.54,-0.2) {$h_s$};
  \node[figlblsm, anchor=north] at (3.1,-0.2)  {$h_{l-1}$};
  \node[figlblsm, anchor=north] at (3.66,-0.2) {$h_l$};
  \node[figlblsm, anchor=north] at (9.44,-0.2) {$h_r$};
  \node[figlblsm, anchor=north] at (10.0,-0.2) {$h_{r+1}$};
  \node[figlblsm, anchor=east] at (2.45,0.85)  {$a$};
  \node[figlblsm, anchor=west] at (10.65,0.85) {$a'$};
  \node[figlblsm, green!40!black, anchor=west] at (11.5,0.72) {$\calh(s,\red{40})$};
  \draw[green!45!black!50, line width=0.4pt] (11.47,0.68) -- (10.92,0.48);
\end{tikzpicture}
    \caption{
    The rerouting of Lemma~\ref{lem:well_behaved_path_2} in its main case: the projections of the wild path $P$ escape $H(s,\red{20})$ at $p_{c_l}$ and $p_{c_r}$, but never $H(s,\red{30})$ (Claim~\ref{claim:well_behaved_path_1}), so the witnesses $h_l$ and $h_r$ land in the violet zones.
    The tame path $\hat{P}$ keeps the stretch of $P$ between $p_{c_l}$ and $p_{c_r}$, discards the dashed ends, reroutes through $h_l$ and $h_r$ (magenta), and is extended to $h_{l-1}$ or $h_{r+1}$ where needed so that its endpoints are adjacent to $a$ and $a'$; it stays inside $\calh^+(s,\red{40})$ and preserves the second neighborhood of $v$.
    }
    \label{fig:tame}
\end{figure}
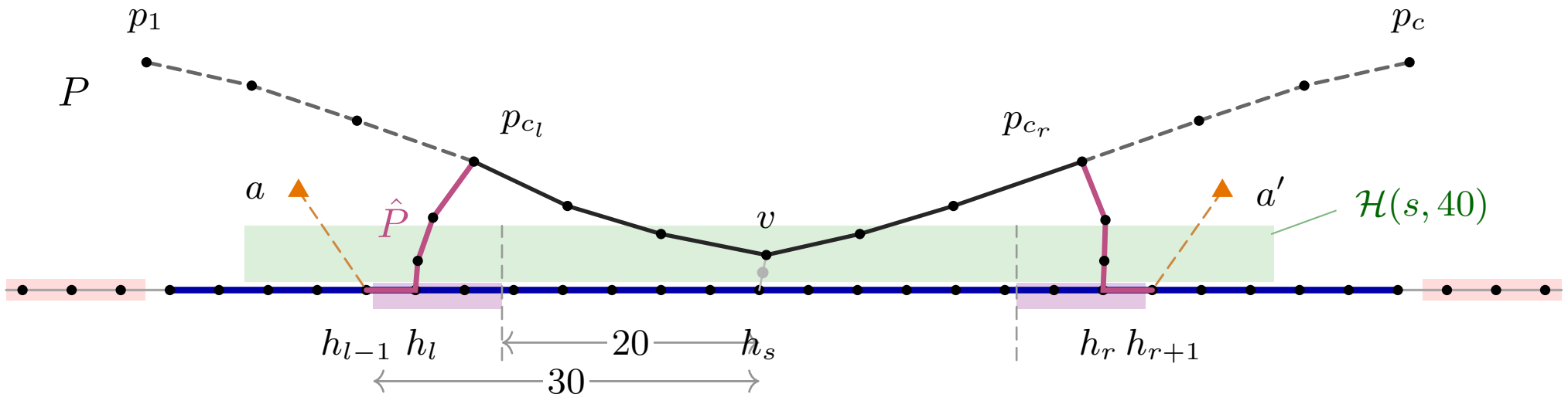

\begin{lemma}\label{lem:well_behaved_path_2}
    Let $\zeta \in \calz$, $v \in \calh(\zeta^{\mathsf{core}})$, $h_s \in N^{2,\gma}_{\zeta^{\mathsf{core}}}[v]$, and $a, a' \in A$.
    If $P$ is an induced path in $\gma$ that contains $v$ and is wild for $(a, a', v)$, then there exists an induced path $\hat{P}$ which contains $v$, is tame for $(a, a', v)$ and satisfies $N^{2,P}(v) = N^{2,\hat{P}}(v)$.
\end{lemma}
\noindent We begin with Figure~\ref{fig:tame} that summarizes the argument used in the proof of this lemma.
\vspace*{-12pt}
\begin{proof}
    Write $P = (p_1,p_2,\dots,p_c)$ and let $c_o\in[c]$ be such that $p_{c_o} = v$.
    Let $c_l \in [c_o]$ be the largest index with $\pi(p_{c_l}) \not\subseteq H(s,\red{20})$, and let $c_r \in [c_o, c]$ be the smallest such index. 
    We first handle the case where both exist, and defer the remaining case to the end of the proof.
    Since $h_s \in \pi(p_{c_o})$, applying Lemma~\ref{lem:vertex_projection_is_local} to the adjacent pair $p_{c_o-1}, p_{c_o}$ gives $\pi(p_{c_o}), \pi(p_{c_o-1}) \subseteq H(s,\red{10})$, and so $c_l \notin \{c_o-1, c_o\}$. 
    By a symmetric argument, we conclude that $c_r \notin \{c_o, c_o+1\}$.

    \begin{claim}\label{claim:well_behaved_path_1}
        $\pi(p_{c_l}) \subseteq H(s,\red{30})$ and $\pi(p_{c_r}) \subseteq H(s,\red{30})$. 
    \end{claim}
    \begin{claimproof}
        We prove the claim for $c_l$, the proof for $c_r$ follows by symmetry.
        First, we show by induction that $[p_{c_l+1}, p_{c_o}]\subseteq \calh^+(s,\red{20})$. 
        For the base case, note that $p_{c_o}\in \calh(\zeta^{\mathsf{core}})$ and $h_s \in \pi(p_{c_o})$. 
        Hence by the contrapositive of Lemma~\ref{lem:vertex_projection_is_local}, we conclude that $p_{c_o}\in \calh(s,\red{10})\subseteq \calh^+(s,\red{20})$.
        Now, for the inductive step, fix an arbitrary $\hat{c}\in [c_l+2, c_o]$.
        Observe that if $[p_{\hat{c}}, p_{c_o}]\subseteq \calh^+(s,\red{20})$, then Lemma~\ref{lem:structure_of_int} implies $p_{\hat{c}-1}\in \calh(s,\red{30})\cup\calh^+(s,\red{20})\cup A$.
        But as $[p_{c_l+1}, p_{c_o}]\subseteq V(\gma)$, and as maximality of $c_l$ implies $p_{\hat{c}-1}\notin \calh(s,\red{30})$, we have $p_{\hat{c}-1}\in \calh^+(s,\red{20})$.
        Thus by induction $[p_{c_l+1}, p_{c_o}]\subseteq \calh^+(s,\red{20})$. 

        Now, we have two cases. 
        If $\pi(p_{c_l+1})$ is non-empty, then as $\pi(p_{c_l+1})\subseteq H(s,\red{20})$ by maximality of $c_l$, Lemma~\ref{lem:vertex_projection_is_local} applied to the adjacent pair $p_{c_l}, p_{c_l+1}$ gives the claim directly. 
        Otherwise $\pi(p_{c_l+1})$ is empty, and consequently we have $p_{c_l}\notin \calh$ and $p_{c_l+1}\in B\in \calb\cup\calb^\star$ with $B\subseteq \calh^+(s,\red{20})$.
        But since $p_{c_l}p_{c_l+1}\in E(G)$, this implies that $p_{c_l}\in B$.
        Combining Observation~\ref{obs:h+arcs_have_projection} and Lemma~\ref{lem:branch_projection_is_local} we conclude that $\pi(p_{c_l})\subseteq \pi(B)\subseteq H(s,\red{30})$.
    \end{claimproof}    

    Since $\pi(p_{c_l})\cap [h_{s-\red{30}}, h_{s-\red{20}})$ and  $\pi(p_{c_l})\cap (h_{s+\red{20}}, h_{s+\red{30}}]$ can't both be non-empty by Lemma~\ref{lem:vertex_projection_is_local}, without loss of generality assume $\pi(p_{c_l})\cap [h_{s-\red{30}}, h_{s-\red{20}})\neq \emptyset$.
    Let $l\in[h_{s-\red{30}}, h_{s-\red{20}})$ be the smallest index such that $h_l\in \pi(p_{c_l})$. 
    By Lemma~\ref{lem:well_behaved_path_1} applied to $(P,p_{c_o},h_s)$, we have $\pi(p_{c_r})\cap [h_{s-\red{30}}, h_{s-\red{20}}) = \emptyset$. 
    Therefore, let $r\in (h_{s+\red{20}}, h_{s+\red{30}}]$ be the largest index such that $h_r\in \pi(p_{c_r})$. 
    Let $P_l$ be a shortest $p_{c_l}$--\,$h_l$ path in $\gma$ and $P_r$ a shortest $p_{c_r}$--\,$h_r$ path in $\gma$.
    Observe that both have length at most~$3$ and are induced.
    Define (see Figure~\ref{fig:tame})
    $$
    \hat{P} := (h_{l-1})\circ P_l^{-1}\circ (p_{c_l+1}, p_{c_l+2}, \dots, p_{c_r-1})\circ P_r\circ (h_{r+1}).
    $$ 

    \begin{claim}
        $\hat{P}$ is an induced path in $\gma$ that satisfies $\pi(\hat{P})\subseteq H(s,\red{40})$.
    \end{claim}
    \begin{claimproof}
        To see that $\hat{P}$ is an induced path, observe the following.
        The only vertex of $P_l^{-1}$ that is adjacent to $h_{l-1}$ is $h_l$. Otherwise, there exists a $p_{c_l}$--\,$h_{l-1}$ path of length at most~$3$ in $\gma$, implying $h_{l-1}\in \pi(p_{c_l})$ which contradicts the minimality of $l$.
        The only edge between $\{h_{l-1}\} \cup V(P_l)$ and $[p_{c_l+1}, p_{c_r}]$ is $p_{c_l}p_{c_l+1}$.
        Indeed, any other such edge would yield a $p$--\,$h_l$ path of length at most~$3$ in $\gma$ for some $p \in [p_{c_l+1}, p_{c_r}]$, giving $h_l \in \pi(p)$. 
        If $p \in [p_{c_l+1}, p_{c_o}]$ this contradicts the maximality of $c_l$. 
        Else, as $h_l \in \pi(p_{c_l})$ and $h_l \in [h_{l(\zeta)}, h_{s-\red{20}})$, Lemma~\ref{lem:well_behaved_path_1} applied to $(P,p_{c_o},h_s)$ gives $\pi([p_{c_o},p_{c_r}]) \cap [h_{l(\zeta)}, h_{s-\red{20}}) = \emptyset$, contradicting $h_l \in \pi(p)$.
        By a symmetric argument, $h_{r+1}$ is non-adjacent to every vertex of $P_r$ except $h_r$, and vertices of $P_r\circ(h_{r+1})$ are non-adjacent to vertices in $[p_{c_l}, p_{c_r-1}]$.
        Finally, if $p\in V(P_l)$ is adjacent to $p'\in V(P_r)$, then $h_l\in \pi(p)$ and $h_r\in\pi(p')$. 
        But $h_l\in[h_{s-\red{30}},h_{s-\red{20}})$ and $h_r\in(h_{s+\red{20}},h_{s+\red{30}}]$ which contradicts Lemma~\ref{lem:vertex_projection_is_local} applied to the adjacent pair $p,p'$.

        For the bound on projection, $\pi([p_{c_l}, p_{c_r}]) \subseteq H(s,\red{30})$ follows from Claim~\ref{claim:well_behaved_path_1} (for $p_{c_l}$ and $p_{c_r}$) together with maximality of $c_l$ and minimality of $c_r$ (for interior vertices).
        Furthermore, since $h_l\in \pi(\{h_{l-1}\} \cup V(P_l))$ and since $h_r\in \pi(\{h_{r+1}\} \cup V(P_r))$, applying Lemma~\ref{lem:vertex_projection_is_local} to each vertex of these sets yield $\pi(\{h_{l-1}\} \cup V(P_l))\subseteq H(l,\red{10})$ and $\pi(\{h_{r+1}\} \cup V(P_r))\subseteq H(r,\red{10})$ respectively. 
        Since $h_l\in[h_{s-\red{30}},h_{s-\red{20}})$ and $h_r\in(h_{s+\red{20}},h_{s+\red{30}}]$, we conclude that $\pi(V(\hat{P}))\subseteq H(s,\red{40})$.
    \end{claimproof}
    
    If $a \notin N(h_{l-1})$, remove $h_{l-1}$ from $\hat{P}$, so that $h_l$ becomes the first vertex and lies in $N(a)$. 
    Similarly, if $a' \notin N(h_{r+1})$, remove $h_{r+1}$ so that the last vertex lies in $N(a')$.
    Also, observe that $p_{c_o} \in V(\hat{P})\cap \calh^+(s,\red{40})$. 
    Thus, if $\hat{P}$ has a vertex outside $\calh^+(s,\red{40})$, then the set $V(\hat{P})\cap N(\calh^+(s,\red{40}))$ must be non-empty.
    But as $V(\hat{P})\subseteq V(\gma)$, we have $N(\calh^+(s,\red{40}))\subseteq \calh(s,\red{50})\setminus \calh(s,\red{40})$ which contradicts $\pi(\hat{P}) \subseteq H(s,\red{40})$.
    Finally $c_l \leq c_o - 2$ and $c_r \geq c_o + 2$, so $p_{c_o}\in V(\hat{P})$ and the second neighborhood of $p_{c_o}$ is the same in $P$ and $\hat{P}$.
    This completes the case where both $c_l$ and $c_r$ exist.
    The remaining cases follow by the analogous argument applied to the following choice of $\hat{P}$:
    \[
    \hat{P}\quad :=\quad \begin{cases}
        \ \ P
            & \ \ \text{if neither } c_l \text{ nor } c_r \text{ exists,}  \\[4pt]
        \ \ (h_{l-1}) \circ P_l^{-1} \circ (p_{c_l+1}, \dots, p_c)
            & \ \ \text{if } c_l \text{ exists but } c_r \text{ does not,} \\[4pt]
        \ \ (p_1, \dots, p_{c_r-1}) \circ P_r \circ (h_{r+1})
            & \ \ \text{if } c_r \text{ exists but } c_l \text{ does not.} 
    \end{cases}
    \]
\end{proof}

Now we are ready to prove Lemma~\ref{lem:hcore_and_A}, which is the last statement we need in order to prove our main theorem.

\begin{lemma}\label{lem:hcore_and_A}
    If $v\in \calh(\zeta^{\mathsf{core}})$, then $N(v)\cap A \in \{A_1,A_2\}$.
\end{lemma}
\begin{proof}
    Assume that $v\notin V(\zeta^{\mathsf{core}})$, since otherwise the lemma follows.
    Let $\mu\in\calm$ be the \mseg that contains $\zeta$ and let $Y\in\caly(\zeta^{\mathsf{core}})$ be a minimal $l(\mu)$--\,$r(\mu)$ separator in $\gma$ that contains $v$.
    Since $Y\setminus\{v\}$ is not an $l(\mu)$--\,$r(\mu)$ separator, there exists an $l(\mu)$--\,$r(\mu)$ path in $\gma - (Y\setminus\{v\})$.
    Let $P = (p_1,p_2,\dots, p_c)$ be such an $l(\mu)$--\,$r(\mu)$ induced path.
    Let $c_o\in [c]$ be such that $p_{c_o} = v$ and let $h_s\in N^{2,\gma}_{\zeta^{\mathsf{core}}}(v)$.
    Since $p_1 = l(\mu)$, we have $l(\mu) \in \pi([p_1, p_{c_o}]) \setminus \zeta^{\mathsf{int}} \subseteq \pi([p_1, p_{c_o}]) \setminus H(s,\red{20})$.
    Symmetrically $p_c = r(\mu)$ gives $r(\mu) \in \pi([p_{c_o}, p_c]) \setminus H(s,\red{20})$. 
    Hence $P$ is wild for $(a, a, v)$ for every $a\in A$.

    We now want to apply Lemma~\ref{lem:well_behaved_path_2} to obtain a tame path $(a, a, v)$ for a carefully chosen $a$. For this, assume without loss of generality that $N(h_s)\cap A = A_1$ and consider the following two cases:
    \begin{itemize}
        \item $h_s \in N(v)$.\quad Since $G$ is $C_3$-free, $N(v) \cap A \subseteq A_2$. 
        Suppose for contradiction that there exists $\hat{a} \in A_2 \setminus N(v)$. 
        We claim $\hat{a} \notin N(p_{c_o-1})$. 
        Indeed, otherwise $(\hat{a}, p_{c_o-1}, p_{c_o}, h_s, h_{s+1}, \hat{a})$ is a closed walk that is either an induced $C_5$ or contains the chord $p_{c_o}h_{s+1}$, giving a $C_3$; both contradict $G$ being $\{C_3, C_5\}$-free.
        
        \item $h_s \notin N(v)$.\quad Let $v' \in N(h_s) \cap N(v) \cap V(\gma)$ and observe that $N(v) \cap A \subseteq A_1$. 
        Indeed, otherwise an arbitrary $a \in N(v) \cap A_2$ and $a' \in A_1$ would form a $C_5$ with $(v, v', h_s, a', a)$, contradicting $\{C_3, C_5\}$-freeness. 
        Suppose for contradiction that there exists $\hat{a} \in A_1 \setminus N(v)$. 
        We claim $\hat{a} \notin N(p_{c_o-1})$. 
        If $\hat{a} \in N(p_{c_o-1})$, then $(\hat{a}, p_{c_o-1}, p_{c_o}, v', h_s, \hat{a})$ is a closed walk of length~$5$.
        If $p_{c_o-1} \neq v'$, it is a $C_5$ and hence contains an induced $C_5$ or $C_3$; if $p_{c_o-1} = v'$, then $(v', h_s, \hat{a})$ is a $C_3$. 
        Both contradict $G$ being $\{C_3, C_5\}$-free.
    \end{itemize}
    
    Let $\hat{P}$ be an induced path which contains $v$, is tame for $(\hat{a},\hat{a},v)$ and satisfies $N^{2,P}(v) = N^{2,\hat{P}}(v)$.
    Consider the cycle $C := (\hat{a})\circ\hat{P}\circ(\hat{a})$. 
    Since $\hat{P}$ is an induced path, and since $\hat{a}$ is not in the neighborhood of $p_{c_o-1}$ or $p_{c_o}$, we conclude that $p_{c_o-1}, p_{c_o}$ both have degree 2 in $G[V(C)]$ and that $p_{c_o-2}p_{c_o+1}\notin E(G)$. 
    Applying Lemma~\ref{lem:cycle_with_hole} to the four consecutive vertices $p_{c_o-2},p_{c_o-1},p_{c_o},p_{c_o+1}$, yields a hole $\hat{H}$ that satisfies $V(\hat{H})\cap A = \{\hat{a}\}$ and $V(\hat{H})\setminus A \subseteq V(\hat{P})\subseteq \calh^+(s,\red{40})$.
    But this is a contradiction if $\hat{a}\in M_a$ since $\zeta\cap Z = \emptyset$ and hence Step~\hyperlink{step_4}{4} of the marking scheme should have added $h_s$ to $Z$, and also when $\hat{a}\notin M_a$ since then $\hat{H}$ is a hole in $G-M$.
\end{proof}


With this we are ready to prove Theorem~\ref{thm:hole} which we restate below for convenience.

\holetheorem*
\begin{proof}
    Let $\mu\in\calm$ be the \mseg that contains $\zeta$. 
    Write $H' = (h'_1, \dots, h'_c, h'_{c+1})$ and assume without loss of generality that $h'_1 = h'_{c+1} \in M$.  

    First we show that if there exists a vertex in $V(H')\cap \calh(\zeta^{\mathsf{core}})$ at least one of whose neighbors on $H'$ lies outside $A$, then it is a pass-through hole.
    To this end, let us assume without loss of generality, that there exists $c_o \in [c+1]$ such that $h'_{c_o} \in \calh(\zeta^{\mathsf{core}})$ and $h'_{c_o - 1} \notin A$.
    Let $c_l\in [c_o]$ be the largest index and $c_r\in [c_o,c+1]$ be the smallest index such that $h'_{c_l},h'_{c_r}\notin \calh^+(\zeta^{\mathsf{int}})$.
    Also, let $h_s\in N^{2,\gma}_{\zeta^{\mathsf{core}}}[h'_{c_o}]$.

    \renewcommand{\theclaim}{\thesection.1.\arabic{claim}}
    \setcounter{claim}{0}
    
    \begin{claim}\label{claim:pass_through_or_dip_in_1}
        $|\{h'_{c_l}, h'_{c_r}\} \cap \calh(\zeta^{\mathsf{lext}})| \leq 1$ and $|\{h'_{c_l}, h'_{c_r}\} \cap \calh(\zeta^{\mathsf{rext}})| \leq 1$.
    \end{claim}
    \begin{claimproof}
       Write $P = (h'_{c_l}, h'_{c_l+1}, \dots, h'_{c_r})$. 
       Applying Lemma~\ref{lem:well_behaved_path_1} to $(P, h'_{c_o}, h_s)$, implies that the projections $\pi([h'_{c_l}, h'_{c_o}])$ and $\pi([h'_{c_o}, h'_{c_r}])$ cannot both intersect $[h_{l(\zeta)}, h_{s-\red{20}})$. 
       If either endpoint of $P$ lies in $A$, the claim follows immediately since $A\cap\calh=\emptyset$.
       Otherwise, Lemma~\ref{lem:structure_of_int} implies that $P$ is an induced path in $\gma$.
       Since $h_s \in \zeta^{\mathsf{core}} = H(\zeta,\red{-50})$, it follows that $|\{h'_{c_l}, h'_{c_r}\} \cap \calh(\zeta^{\mathsf{lext}})| \leq 1$. 
       By a symmetric argument, we have $|\{h'_{c_l}, h'_{c_r}\} \cap \calh(\zeta^{\mathsf{rext}})| \leq 1$.
    \end{claimproof}
     
    \begin{claim}\label{claim:pass_through_or_dip_in_2}
        $\{h'_{c_l}, h'_{c_r}\} \cap A  = \emptyset$.
    \end{claim} 
    \begin{claimproof}
        Suppose for contradiction, without loss of generality, that $h'_{c_r}\in A$. 
        We have two cases depending on whether $h'_{c_l}\in A$ or not. 
        In each case we construct a cycle $C$ that implies the existence of an unmarked local hole, which contradicts Step~\hyperlink{step_4}{4} of the marking scheme. 

        \begin{itemize}
            \item $h'_{c_l} \in A$.\quad The sub-path $Q := (h'_{c_l+1}, \dots, h'_{c_r-1})$ of $H'$ is wild for $(h'_{c_l}, h'_{c_r}, h'_{c_o})$: by assumption $h'_{c_r} \in N(h'_{c_r-1}) \cap A$ and $h'_{c_l} \in N(h'_{c_l+1}) \cap A$. 
            Lemma~\ref{lem:well_behaved_path_2} therefore yields a tame path $\hat{P}$ for $(h'_{c_l}, h'_{c_r}, h'_{c_o})$ with $N^{2,Q}(h'_{c_o}) = N^{2,\hat{P}}(h'_{c_o})$.

            -- If $h'_{c_l} \in N[h'_{c_r}]$, set $C := (h'_{c_l})\circ\hat{P}\circ(h'_{c_r})$.

            \smallskip
            -- Else, since $G[A]$ is a biclique, $h'_{c_l},h'_{c_r}\in A_1$ or $h'_{c_l},h'_{c_r}\in A_2$. 
            Assume $h'_{c_l}, h'_{c_r} \in A_1$ without loss of generality, and pick $h_t \in N(A_1) \cap (H(s,\red{50})\setminus H(s,\red{40}))$. 
            Observe that such a vertex exists as the arc contains two consecutive vertices.
            Set $C := (h_t, h'_{c_l})\circ\hat{P}\circ(h'_{c_r}, h_t)$.
        
            \item $h'_{c_l} \notin A$.\quad Irrespective of whether $h'_{c_l}\in\calh(\zeta^{\mathsf{lext}})$ or $h'_{c_l}\in\calh(\zeta^{\mathsf{rext}})$, the sub-path $Q = (h'_{c_l}, \dots, h'_{c_r-1})$ of $H'$ is wild for $(h'_{c_r}, h'_{c_r}, h'_{c_o})$. 
            Indeed, $h'_{c_l}\in\calh(\zeta^{\mathsf{lext}})\cup\calh(\zeta^{\mathsf{rext}})$ gives $\pi(h'_{c_l})\cap (V(\zeta^{\mathsf{lext}})\cup V(\zeta^{\mathsf{rext}}))\neq \emptyset$ and consequently $\pi([h'_{c_l},h'_{c_o}))\not\subseteq H(s,\red{20})$, while $h'_{c_r} \in N(h'_{c_r-1}) \cap A$ by assumption.
            Thus Lemma~\ref{lem:well_behaved_path_2} yields a tame path $\hat{P}$ for $(h'_{c_r}, h'_{c_r}, h'_{c_o})$ with $N^{2,Q}(h'_{c_o}) = N^{2,\hat{P}}(h'_{c_o})$. We set $C := (h'_{c_r})\circ\hat{P}\circ(h'_{c_r})$.
        \end{itemize}
        
        Let $u=h'_{c_o-1}$ and $v=h'_{c_o}$.
        By Lemma~\ref{lem:well_behaved_path_2}, the second neighborhood of $v$ in $Q$ is preserved in $\hat{P}$.
        Since $\hat{P}$ is induced and the vertices of $A$ used to construct $C$ already belong to $H'$, none of these vertices contributes any additional neighbor of $u$ or $v$.
        Furthermore, whenever $h_t$ is used, it is adjacent to neither $u$ nor $v$, since $\pi(u)\cup\pi(v)\subseteq H(s,\red{10})$ by Lemma~\ref{lem:vertex_projection_is_local}, whereas $h_t\notin H(s,\red{40})$.
        Thus $u$ and $v$ both have degree two in $G[V(C)]$.
        Since $h'_{c_o-2}h'_{c_o+1}\notin E(G)$, applying Lemma~\ref{lem:cycle_with_hole} to the four consecutive vertices $h'_{c_o-2},u,v,h'_{c_o+1}$ yields a hole $\hat{H}$.
        Since $\hat{P}$ is tame, $V(\hat{H}) \setminus A \subseteq V(\hat{P}) \cup H(s,\red{50}) \subseteq \calh^+(s,\red{50})$, and by definition $V(\hat{H}) \cap A \subseteq \{h'_{c_l}, h'_{c_r}\} \cap A$.
        So if $V(\hat{H})\cap M_a \neq \emptyset$ then Step~\hyperlink{step_4}{4} would have added $h_s\in \zeta^{\mathsf{core}}$ to $Z$ contradicting $\zeta \cap Z = \emptyset$, and if $V(\hat{H})\cap M_a = \emptyset$ then $\hat{H}$ is a hole in $G-M$.
    \end{claimproof}
    
    By Lemma~\ref{lem:structure_of_int}, $N(\calh^+(\zeta^{\mathsf{int}})) \subseteq \calh(\zeta^{\mathsf{lext}}) \cup \calh(\zeta^{\mathsf{rext}}) \cup A$; combined with Claims~\ref{claim:pass_through_or_dip_in_1} and~\ref{claim:pass_through_or_dip_in_2}, this gives $|\{h'_{c_l}, h'_{c_r}\} \cap \calh(\zeta^{\mathsf{lext}})| = 1$ and $|\{h'_{c_l}, h'_{c_r}\} \cap \calh(\zeta^{\mathsf{rext}})| = 1$.
    Furthermore, by maximality of $c_l$ and minimality of $c_r$, it follows that $[h'_{c_l+1},h'_{c_r-1}]\subseteq \calh^+(\zeta^{\mathsf{int}})$. 
    Since $h'_{c_o}\in [h'_{c_l},h'_{c_r}]\cap \calh(\zeta^{\mathsf{core}})$ we conclude that $c_l,c_r$ are witnesses to the fact that $H'$ is a pass-through hole. 
    
    Therefore, either $H'$ is a pass-through hole, or both the neighbors of every vertex in $V(H')\cap \calh(\zeta^{\mathsf{core}})$ lie in $A$. We claim that in the latter case the hole is a dip-in hole. 
    To this end, let $v\in V(H')\cap \calh(\zeta^{\mathsf{core}})$ and let $N_{H'}(v) = \{a_1,a_2\}\subseteq A$. 
    Since $A$ is a biclique and $G$ is $C_3$-free, $a_1,a_2\in A_1$ or $a_1,a_2\in A_2$, so without loss of generality assume the former.
    First, observe that $A\cap V(H') = \{a_1,a_2\}$, since any $a\in A_2\cap V(H')$ implies that $V(H') = \{v,a,a_1,a_2\}$ since $A$ is a biclique, and any $a\in A_1\cap V(H')\setminus\{a_1,a_2\}$ must lie in $N(v)$ by Lemma~\ref{lem:hcore_and_A}, which is a contradiction.
    But then, this implies $V(H') \cap \calh(\zeta^{\mathsf{core}}) = \{v\}$: by definition any other $v' \in V(H') \cap \calh(\zeta^{\mathsf{core}})$ should have its neighbors on $H'$ in $A$, forcing $V(H') = \{v, a_1, a_2, v'\}$ which contradicts that $H'$ is a hole.
\end{proof}

\section{Proof of the Main Theorem}\label{sec:main_thms}

In this section we provide the proof of the main theorem of the paper.
We begin with the following lemma where the marking scheme of Section~\ref{sec:marking_scheme} and the structural analysis of Section~\ref{sec:structure} are put to use: it shows that from any instance of \cbvdc we can efficiently compute a small set of vertices and minimal separators, at least one of which must be hit by every solution, which we later use in Theorem~\ref{lem:main_lem_cbn} to design a ``branching'' algorithm for \cbvdc.

\begin{lemma}\label{lem:main_lem_cb}
    Let $(G, M, k)$ be an instance of \cbvdc, with $\kappa := |M| > k$ and $G$ not chordal bipartite.
    Then there exists an algorithm that runs in polynomial time and outputs a pair $(\hat{Z}, \hat{\caly})$ with $\hat{Z} \subseteq V(G)$, $|\hat{Z}| \leq \red{101000\kappa^3}$, and $\hat{\caly} \subseteq 2^{V(G)}$, $|\hat{\caly}| \leq \red{100000\kappa^3}$, such that if $(G, M, k)$ has a solution, then there exists a solution $S$ that satisfies: $S \cap \hat{Z} \neq \emptyset$ or $Y \subseteq S$ for some $Y \in \hat{\caly}$.
\end{lemma}
\begin{proof} 
    If $G$ contains a triangle $T$, return $(V(T),\emptyset)$, since every solution must intersect $V(T)$.
    Find the smallest hole $H$ in $G$ using the algorithm of Lemma~\ref{lem:find_hole}.
    If $|V(H)|\leq \red{48}$, then set $\hat{Z } := V(H)$ and $\hat{\caly} := \emptyset$.
    Otherwise, execute the marking scheme of Section~\ref{sec:marking_scheme} with respect to $H$.
    If the marking scheme returns a set $F \subseteq V(G)$ at any step, corresponding to which there exists an $(F, \kappa)$-flower in $G$, then set $\hat{Z} := F$ and $\hat{\caly} := \emptyset$.
    Otherwise, the marking scheme terminates with a set $Z$ satisfying
    $$ 
    |Z|\quad 
    \leq\quad 101\kappa\, +\, 51\kappa\, +\, 51\kappa\, +\, 51\cdot 2(\kappa-1)\, +\, 459\kappa^2\, +\, 241\kappa^2(\kappa-1)\quad
    \leq\quad \red{1000\kappa^3}.
    $$ 
    Set $\hat{Z} := Z \cup \bigcup_{\zeta\in\calz}(V(\zeta)\setminus V(\zeta^{\mathsf{core}}))$, and for each $\zeta\in\calz$ fix an arbitrary minimum-size element $Y_\zeta\in\caly(\zeta^{\mathsf{core}})$ and set $\hat{\caly}:=\{Y_\zeta\mid\zeta\in\calz\}$.
    Observe that in all of the above cases $|\hat{Z}| \leq \red{101000\kappa^3}$ and $|\hat{\caly}| \leq \red{100000\kappa^3}$, where in the last case we use the fact that $|\calz|\leq |Z|\leq 1000\kappa^3$.

    \begin{claim}
        There exists a solution $S$ to $(G, M, k)$ with: $S \cap \hat{Z} \neq \emptyset$ or $Y \subseteq S$ for some $Y \in \hat{\caly}$.
    \end{claim}
    \begin{claimproof}
        In the first case, the conclusion follows immediately.
        In the second case, the conclusion follows from Observation~\ref{obs:flowers_are_essential}: every solution $S$ to $(G,M,k)$ has the property that $G-S$ is chordal bipartite and $|S|\leq k$, since $\kappa > k$, we have $S\cap F\neq\emptyset$.
        Therefore $S\cap\hat{Z}\neq\emptyset$ as $\hat{Z}=F$.
        Finally, for the third case, let $S'$ be any solution to $(G,M,k)$. 
        If $S'\cap\hat{Z}\neq\emptyset$ then $S:=S'$ witnesses the conclusion, so assume $S'\cap\hat{Z}=\emptyset$. 
        Since we initialize $Z$ to contain $Z_0$, we know that $Z_0\subseteq \hat{Z}$.
        Therefore applying Theorem~\ref{thm:need_minimal_separator} to $S'$ yields $\mu\in\calm$ and $Y'\in\caly_{\mu}$ with $Y'\subseteq S'$. 
        Since $Y'\subseteq S'\subseteq V(G)\setminus\hat{Z}$ and $V(\zeta)\setminus V(\zeta^{\mathsf{core}})\subseteq\hat{Z}$ for every $\zeta\in\calz$, it follows that 
        $Y'\in\caly(\zeta^{\mathsf{core}})$ for some $\zeta\in\calz$. 
        Let $Y:=Y_\zeta$ be the corresponding element of $\hat{\caly}$, and set $S:=(S'\setminus Y')\cup Y$.

        We show $G-S$ is chordal bipartite. 
        Suppose for contradiction that $H'$ is a hole in $G-S$. 
        Since $G - S'$ is chordal bipartite, $V(H') \cap S' \neq \emptyset$, and since $S' \setminus S \subseteq Y'$, we have $V(H') \cap Y' \neq \emptyset$.
        As $Y' \subseteq \calh(\zeta^{\mathsf{core}})$, it follows that $V(H') \cap \calh(\zeta^{\mathsf{core}}) \neq \emptyset$.
        So by Theorem~\ref{thm:hole}, $H'$ is either a pass-through or a dip-in hole with respect to $\zeta$.
        \begin{itemize}
            \item If $H'$ is pass-through: Lemma~\ref{lem:pass_through_touches_minsep} gives $V(H')\cap Y\neq\emptyset$, contradicting $V(H')\cap Y=\emptyset$.
            \item If $H'$ is dip-in: Lemma~\ref{lem:dip_in_irrelevent} yields a vertex $x\in \{h_{l(\zeta)},h_{l(\zeta)+1},h_{r(\zeta)-1},h_{r(\zeta)}\}$, such that $G[\{x\}\cup V(H')\setminus\{v\}]$ contains a hole.
            Since $G-S'$ is chordal bipartite, since $S'\cap\hat{Z}=\emptyset$ and $x\in V(\zeta^{\mathsf{lext}})\cup V(\zeta^{\mathsf{rext}})\subseteq\hat{Z}$, we conclude that $(V(H')\setminus\{v\})\cap S' = (V(H')\setminus\calh(\zeta^{\mathsf{core}}))\neq\emptyset$. 
            But, as $Y'\subseteq\calh(\zeta^{\mathsf{core}})$, this vertex lies in $S'\setminus Y'\subseteq S$, contradicting $V(H')\cap S=\emptyset$.
        \end{itemize} 
        Both cases yield a contradiction, and so $G-S$ is chordal bipartite.
        Finally, we verify $|S|\leq k$: since $Y$ has minimum size in $\caly(\zeta^{\mathsf{core}})$ and $Y'\in\caly(\zeta^{\mathsf{core}})$, we have $|Y|\leq|Y'|$, so $|S|\leq|S'|-|Y'|+|Y|\leq|S'|\leq k$, making $S$ a solution. 
        Since $Y=Y_\zeta\in\hat{\caly}$ and $Y\subseteq S$, the conclusion holds.
    \end{claimproof}
    
    Finally, the marking scheme runs in $n^{O(1)}$ time by Sections~\ref{sec:marking_scheme}. 
    Computing $\hat{Z}$ is a straightforward union of vertex sets and thus runs in $n^{O(1)}$. 
    Since $|\caly| \leq O(n^2)$ by Proposition~\ref{prop:cb_find_min_sep}, we can enumerate and iterate over its elements to check if they satisfy the requirements to be added to $\hat{\caly}$.
    Hence computing $\hat{\caly}$ also takes $n^{O(1)}$ time, which implies that the overall running time is $n^{O(1)}$.
    This concludes the proof of the lemma.
\end{proof}

\begin{theorem}\label{lem:main_lem_cbn}
    There exists an algorithm that takes as input an instance $(G,M,k)$ of \cbvdc, and returns $\mathsf{yes}$ if $(G,M,k)$ has a solution and $\mathsf{no}$ otherwise, in $|M|^{O(|M|)} \cdot n^{O(1)}$ time.
\end{theorem}
\begin{proof}
    Define $\kappa := |M|$ and assume that $\kappa > k$ since otherwise we may simply return $M$.
    If $G$ is chordal bipartite, return $\mathsf{yes}$.
    Otherwise, if $k=0$, return $\mathsf{no}$.
    Now, if $k > 0$, we run the algorithm of Lemma~\ref{lem:main_lem_cb} to obtain a pair $(\hat{Z}, \hat{\caly})$ with $|\hat Z|\leq 101000\kappa^3$ and $|\hat{\caly}| \leq 100000\kappa^3$ in $n^{O(1)}$ time.
    For each $v \in \hat{Z}$ we run the algorithm recursively on $(G-v, M\setminus\{v\}, k-1)$, and for each $Y \in \hat{\caly}$ with $|Y|\leq k$ we run the algorithm recursively on $(G-Y, M\setminus Y, k-|Y|)$.
    We return $\mathsf{yes}$ if any of the above recursive calls do and $\mathsf{no}$ otherwise.
    Correctness follows immediately from the guarantee of Lemma~\ref{lem:main_lem_cb}, which states that if $(G,M,k)$ has a solution then there exists a solution $S$ that satisfies $S \cap \hat{Z} \neq \emptyset$ or $Y \subseteq S$ for some $Y \in \hat{\caly}$.
     
    For the runtime, let $T_n(k)$ denotes the maximum time taken by the algorithm on an instance $(G,M,k)$ with $|G| = n$.
    Since checking whether an $n$-vertex graph is chordal bipartite takes $O(n^{2}\log n)$ time~\cite{recognition}, there exists a constant $c_0$ such that $T_n(0) \leq n^{c_0}$.
    For $k \geq 1$, since $\hat Z$ and $\hat{\caly}$ are computed in $n^{O(1)}$ time and satisfy $|\hat Z|\leq 101000\kappa^3$ and $|\hat{\caly}| \leq 100000\kappa^3$, and each of the at most $|\hat Z| + |\hat{\caly}|$ recursive calls is made on an instance with parameter at most $k-1$ and at most $n$ vertices, there exists a constant $c_1 \geq c_0$ such that
    $$
        T_n(k) \quad \leq\quad 201000\kappa^3\cdot T_n(k-1) \,+\, n^{c_1} \qquad \text{for every } k \geq 1.
    $$
    We claim that $T_n(k) \leq 2^k\cdot\bigl(201000\kappa^3\bigr)^k \cdot n^{c_1}$ for every $k \geq 0$, which gives $T_n(k) \leq \kappa^{O(\kappa)}\cdot n^{O(1)}$ and so completes the proof of the theorem.
    We prove the claim by induction on $k$.
    Since the base case $k=0$ follows directly, fix an arbitrary positive integer $k$ and assume the claim holds for all smaller positive integers. 
    Then,
    \begin{align*}
        T_n(k) \quad &\leq\quad 201000\kappa^3 \cdot T_n(k-1)\; +\; n^{c_1} \\
        &\leq\quad 201000\kappa^3 \cdot 2^{k-1}\cdot\bigl(201000\kappa^3\bigr)^{k-1}\cdot n^{c_1}\; +\; n^{c_1} \\
        &\leq\quad 2^{k-1}\cdot\bigl(201000\kappa^3\bigr)^{k}\cdot n^{c_1}\; +\; n^{c_1} \\
        &\leq\quad 2^{k}\cdot\bigl(201000\kappa^3\bigr)^{k}\cdot n^{c_1}.
    \end{align*}
    This concludes the proof of the claim by induction, and consequently of the theorem.
\end{proof}


Combining Theorem~\ref{lem:main_lem_cbn} with Theorem~\ref{thm:iterative_compression} immediately yields the main theorem of this paper, which we restate below for convenience.

\mainthm*

\section{Conclusion}\label{sec:conclusion}
We have shown that \textsc{Chordal Bipartite Vertex Deletion} is fixed-parameter tractable with respect to the size of the deleted set $k$. We note that our algorithm can be naturally adapted to give the same bound for \textsc{Strongly Chordal Vertex Deletion}, which we will add in the full version of the paper. We also remark that finding a polynomial kernel for \textsc{Chordal Bipartite Vertex Deletion} remains an open problem. 

\paragraph{Acknowledgments.} We thank Maria Chudnovsky, Daniel Lokshtanov, Saket Saurabh, and Vaishali Surianarayanan for helpful discussions during the early stages of this work.

\paragraph{AI Disclosure: }This work was done in November of 2025. During the preparation of this paper, the authors used AI strictly for small edits and refinements in the writing, such as tightening and improving language throughout the paper. AI was not used to generate or prove any mathematical ideas, proofs, or statements. 

In particular according to the categories proposed by the Simons Institute AI and TCS Working Group~\cite{simons-ai}, AI was used in the following capacity:
\begin{itemize}[nosep]
\item Asking the research question: no.
\item Coming up with the approach: no.
\item Proof development: no.
\item Writing and exposition: yes.
\item Checking for bugs: no.
\item Other supporting tasks: yes.
\end{itemize}
The authors of course take full responsibility for the entire manuscript.

\newpage
\bibliographystyle{plainurl}
\bibliography{ref}


\end{document}